\pdfoutput=1
\documentclass{article}
\usepackage[preprint]{neurips_2026}
\usepackage[T1]{fontenc}
\usepackage{amsmath,amssymb}
\usepackage{microtype}
\usepackage{graphicx}
\usepackage{booktabs}
\usepackage{array}
\newcolumntype{P}[1]{>{\raggedright\arraybackslash}p{#1\linewidth}}
\usepackage{enumitem}
\usepackage{placeins}
\usepackage{xcolor}
\usepackage[font=small,labelfont=bf]{caption}
\usepackage{xurl}  
\usepackage[colorlinks=true,linkcolor=blue!55!black,citecolor=blue!55!black,urlcolor=blue!55!black]{hyperref}
\setcitestyle{authoryear,round}

\newcommand{\MathSctwoAcc}{80.0}
\newcommand{\MathSctwoCI}{[71,88]}
\newcommand{\MathSctwoTok}{1104}
\newcommand{\MathSctwoOut}{907}
\newcommand{\MathScfourAcc}{82.5}
\newcommand{\MathScfourCI}{[73,91]}
\newcommand{\MathScfourTok}{2220}
\newcommand{\MathScfourOut}{1825}

\newcommand{\MathOutFrontierSentence}{On MATH under output-only costing, debate (3{,}100 output tokens, 79.2\%) is off the point-estimate frontier: SC $k{=}2$ (907 output tokens, 80.0\%) and SC $k{=}4$ (1{,}825 output tokens, 82.5\%) use fewer output tokens at equal or higher point accuracy.}
\newcommand{\MathRerunCompareSentence}{SC $k{=}2$ and $k{=}4$ at the 1024 cap are each cheaper than debate, GE and HIER in total tokens, with accuracy not distinguishable in any of the six pairings (hierarchical bootstrap; from SC $k{=}2$ minus debate, $+0.8$, $[-8.3,+10.0]$, to SC $k{=}4$ minus HIER, $+9.2$, $[-0.8,+19.2]$).}
\newcommand{\XfLlamaSaAcc}{84.0}
\newcommand{\XfLlamaSaCI}{[74,94]}
\newcommand{\XfLlamaSaTok}{318}

\newcommand{\XfLlamaSctwoAcc}{75.0}
\newcommand{\XfLlamaSctwoCI}{[65,85]}
\newcommand{\XfLlamaSctwoTok}{642}

\newcommand{\XfLlamaScfourAcc}{78.0}
\newcommand{\XfLlamaScfourCI}{[68,88]}
\newcommand{\XfLlamaScfourTok}{1292}

\newcommand{\XfLlamaSceightAcc}{85.0}
\newcommand{\XfLlamaSceightCI}{[76,94]}
\newcommand{\XfLlamaSceightTok}{2557}

\newcommand{\XfLlamaDebAcc}{61.0}
\newcommand{\XfLlamaDebCI}{[50,72]}
\newcommand{\XfLlamaDebTok}{4324}

\newcommand{\XfLlamaGeAcc}{42.0}
\newcommand{\XfLlamaGeCI}{[32,52]}
\newcommand{\XfLlamaGeTok}{3013}

\newcommand{\XfLlamaHierAcc}{56.0}
\newcommand{\XfLlamaHierCI}{[45,68]}
\newcommand{\XfLlamaHierTok}{1655}

\newcommand{\XfLlamaPfMax}{0}
\newcommand{\XfLlamaBestCoord}{debate}
\newcommand{\XfLlamaScVsBest}{$+24.0$, $[+12.0,+37.0]$}
\newcommand{\XfLlamaScVsSa}{$+1.0$, $[-9.0,+11.0]$}
\newcommand{\XfLlamaSaVsBest}{$+23.0$, $[+12.0,+35.0]$}

\newcommand{\XfJulLlamaSaAcc}{70}

\newcommand{\XfJulLlamaSceightAcc}{82}
\newcommand{\XfJulLlamaDebAcc}{58}
\newcommand{\XfJulLlamaGeAcc}{44}
\newcommand{\XfJulLlamaHierAcc}{58}
\newcommand{\XfDriftLlamaMatch}{37}
\newcommand{\XfDriftLlamaJulCorrect}{35}
\newcommand{\XfDriftLlamaNovCorrect}{42}
\newcommand{\XfGemmaSaAcc}{56.0}
\newcommand{\XfGemmaSaCI}{[42,70]}
\newcommand{\XfGemmaSaTok}{284}

\newcommand{\XfGemmaSctwoAcc}{56.0}
\newcommand{\XfGemmaSctwoCI}{[44,68]}
\newcommand{\XfGemmaSctwoTok}{569}

\newcommand{\XfGemmaScfourAcc}{57.0}
\newcommand{\XfGemmaScfourCI}{[45,69]}
\newcommand{\XfGemmaScfourTok}{1127}

\newcommand{\XfGemmaSceightAcc}{61.0}
\newcommand{\XfGemmaSceightCI}{[48,74]}
\newcommand{\XfGemmaSceightTok}{2253}

\newcommand{\XfGemmaDebAcc}{52.0}
\newcommand{\XfGemmaDebCI}{[40,64]}
\newcommand{\XfGemmaDebTok}{3247}

\newcommand{\XfGemmaGeAcc}{55.0}
\newcommand{\XfGemmaGeCI}{[43,67]}
\newcommand{\XfGemmaGeTok}{2318}

\newcommand{\XfGemmaHierAcc}{57.0}
\newcommand{\XfGemmaHierCI}{[46,68]}
\newcommand{\XfGemmaHierTok}{1678}

\newcommand{\XfGemmaPfMax}{0}
\newcommand{\XfGemmaBestCoord}{HIER}
\newcommand{\XfGemmaScVsBest}{$+4.0$, $[-10.0,+18.0]$}

\newcommand{\XfJulGemmaSaAcc}{56}

\newcommand{\XfJulGemmaSceightAcc}{62}
\newcommand{\XfJulGemmaDebAcc}{54}
\newcommand{\XfJulGemmaGeAcc}{56}
\newcommand{\XfJulGemmaHierAcc}{38}
\newcommand{\XfDriftGemmaMatch}{34}

\newcommand{\XfDriftGemmaNovCorrect}{28}

\newcommand{\accDebate}{78.1}

\newcommand{\accGe}{80.0}

\newcommand{\accHier}{68.8}

\newcommand{\routerNTest}{26}

\newcommand{\routerAccGsm}{86.5}
\newcommand{\routerTokGsm}{796}

\newcommand{\routerAccMmlu}{51.6}
\newcommand{\routerTokMmlu}{739}

\newcommand{\routerAccMath}{83.3}
\newcommand{\routerTokMath}{1306}

\newcommand{\evGsmScDeb}{{+8.1}}
\newcommand{\evGsmScDebLo}{{+1.2}}
\newcommand{\evGsmScDebHi}{{+15.0}}

\newcommand{\evGsmScSa}{{+7.5}}
\newcommand{\evGsmScSaLo}{{+1.9}}
\newcommand{\evGsmScSaHi}{{+13.8}}

\newcommand{\evMathScSaLo}{{0.0}}
\newcommand{\evMathScSaHi}{{+17.5}}

\newcommand{\evMmluScSa}{{+1.2}}
\newcommand{\evMmluScSaLo}{{-4.4}}
\newcommand{\evMmluScSaHi}{{+6.9}}

\newcommand{\evGsmSctwSc}{{-0.6}}
\newcommand{\evGsmSctwScLo}{{-4.4}}
\newcommand{\evGsmSctwScHi}{{+3.1}}

\newcommand{\evDivScDiv}{{+9.4}}
\newcommand{\evDivScDivLo}{{+3.1}}
\newcommand{\evDivScDivHi}{{+16.2}}

\newcommand{\evDivScHet}{{+13.1}}
\newcommand{\evDivScHetLo}{{+5.0}}
\newcommand{\evDivScHetHi}{{+21.2}}

\newcommand{\evDivDivDeb}{{-1.2}}
\newcommand{\evDivDivDebLo}{{-9.4}}
\newcommand{\evDivDivDebHi}{{+6.2}}

\newcommand{\evDivHetDeb}{{-5.0}}
\newcommand{\evDivHetDebLo}{{-14.4}}
\newcommand{\evDivHetDebHi}{{+3.8}}

\newcommand{\mixFrontierProEng}{SA, SC $k{=}2$, SC $k{=}4$, SC $k{=}8$}
\newcommand{\hierMixGapProEng}{2.8}
\newcommand{\flowN}{80}

\newcommand{\flowGeFinalPct}{77.5}
\newcommand{\flowDebFinalPct}{77.5}

\newcommand{\nItemsProEng}{150}

\newcommand{\nCallsProEng}{9150}
\newcommand{\capProEng}{1024}
\newcommand{\chanceProEng}{11.1}

\newcommand{\accSAProEng}{26.7}

\newcommand{\accSCEightProEng}{34.3}

\newcommand{\tokSCEightProEng}{6592}

\newcommand{\tokDebateProEng}{7909}

\newcommand{\scDeltaProEng}{+7.7}

\newcommand{\ciLoScSaProEng}{+1.3}
\newcommand{\ciHiScSaProEng}{+14.3}

\newcommand{\unparsedMaxProEng}{1.0}

\newcommand{\truncSAProEng}{14.7}
\newcommand{\truncPilotProEng}{37.3}
\newcommand{\truncPilotNProEng}{56}

\newcommand{\nAbortsProEng}{3}

\newcommand{\tokRatioSCSAProEng}{7.9}

\newcommand{\frontierProEng}{SA, SC $k{=}2$, SC $k{=}4$, HIER, SC $k{=}8$}

\newcommand{\deltaDebateProEng}{+8.7}
\newcommand{\ciLoDebateProEng}{+2.0}
\newcommand{\ciHiDebateProEng}{+15.3}

\newcommand{\deltaGeProEng}{+4.7}

\newcommand{\deltaHierProEng}{+3.3}

\newcommand{\nItemsCode}{164}
\newcommand{\nRecordsCode}{2{,}132}
\newcommand{\nCallsCode}{10{,}004}
\newcommand{\capCode}{1{,}024}

\newcommand{\callsAtCapPctCode}{0.6}

\newcommand{\idleStartCode}{52.5}
\newcommand{\idleEndCode}{53.3}
\newcommand{\powerGenCode}{105}

\newcommand{\regIcptCode}{-7.5}

\newcommand{\accSACode}{68.9}

\newcommand{\enSACode}{300}
\newcommand{\enNetSACode}{151}

\newcommand{\unparsedSACode}{0.6}

\newcommand{\accSCEightCode}{64.9}

\newcommand{\enSCEightCode}{2{,}456}

\newcommand{\unparsedGeCode}{9.5}

\newcommand{\unparsedHierCode}{7.3}

\newcommand{\enDebateCode}{2{,}681}

\newcommand{\unparsedDebateCode}{9.5}

\newcommand{\jptSampLoCode}{0.64}
\newcommand{\jptSampHiCode}{0.65}
\newcommand{\jptCoordLoCode}{0.34}
\newcommand{\jptCoordHiCode}{0.46}

\newcommand{\tauCode}{0.81}
\newcommand{\nDiscordantCode}{2}

\newcommand{\memberTokSACode}{100}

\newcommand{\memberMaxOtherCode}{5}
\newcommand{\deltaDebateCode}{+16.2}

\newcommand{\deltaGeCode}{+6.7}

\newcommand{\deltaHierCode}{+11.0}

\newcommand{\saDeltaDebateCode}{+20.1}

\newcommand{\saDeltaGeCode}{+10.7}

\newcommand{\saDeltaHierCode}{+14.9}

\newcommand{\scDeltaCode}{-4.0}

\newcommand{\ciLoScSaCode}{-8.8}
\newcommand{\ciHiScSaCode}{+0.9}

\newcommand{\nExamplesCode}{76}
\newcommand{\rescoreNCode}{1{,}258}
\newcommand{\rescoreAgreeCode}{1{,}258}

\newcommand{\changedSCFourCode}{38}

\newcommand{\accTwoSCEightCode}{66.5}

\newcommand{\changedSCEightCode}{63}
\newcommand{\perSampleSCEightCode}{63.0}
\newcommand{\anySampleSCEightCode}{89.0}
\newcommand{\allDistinctSCEightCode}{47}

\newcommand{\changedDebateCode}{11}

\newcommand{\twoDeltaScSaCode}{-2.4}
\newcommand{\twoCiLoScSaCode}{-7.6}
\newcommand{\twoCiHiScSaCode}{+2.7}

\newcommand{\qphgsmMScEight}{46}

\newcommand{\qphgsmMDeb}{55}

\newcommand{\thrSpeedLo}{2.7}
\newcommand{\thrSpeedHi}{3.4}
\newcommand{\thrMatchedN}{80}

\newcommand{\cpM}{30}
\newcommand{\cpNsplits}{200}
\newcommand{\cpNcells}{9}
\newcommand{\cpNitems}{860}
\newcommand{\cpAccRone}{66.4}

\newcommand{\cpAccRtwo}{82.8}

\newcommand{\cpAccRthree}{87.7}

\newcommand{\cpAccNever}{74.9}

\newcommand{\cpMaeRone}{6.3}

\newcommand{\cpMaeZero}{3.9}

\newcommand{\cpCorrRone}{{-0.03}}

\newcommand{\cpNhighA}{7}
\newcommand{\cpNhighANeg}{6}

\newcommand{\cpNewAccRone}{54.5}

\newcommand{\cpNewAccNever}{63.6}

\newcommand{\cpMathGeDelta}{{+1.2}}

\newcommand{\cpEngDebDelta}{{+1.3}}
\newcommand{\cpEngDebFix}{18}

\newcommand{\cpEngDebCor}{16}

\newcommand{\cpEngGeDelta}{{+2.7}}

\newcommand{\cpPoolAllDelta}{{-1.6}}
\newcommand{\cpPoolAllDeltaLo}{{-4.2}}
\newcommand{\cpPoolAllDeltaHi}{{+0.9}}

\newcommand{\cpSensAccRoneTen}{63.3}

\newcommand{\cpSensAccRoneForty}{67.2}

\newcommand{\cpMathDebAgree}{77}

\newcommand{\cpMathGeAgree}{72}

\newcommand{\cpEngDebAgree}{36}

\newcommand{\cpEngDebTrFinal}{33.3}
\newcommand{\cpEngDebMxSone}{22.0}
\newcommand{\cpEngDebMxStwo}{29.3}
\newcommand{\cpEngGeAgree}{35}

\newcommand{\cpMathGeDeltaLo}{{-7.5}}
\newcommand{\cpMathGeDeltaHi}{{+8.8}}

\newcommand{\cpGapLo}{0.32}
\newcommand{\cpGapHi}{0.62}

\newcommand{\cpHighADelta}{{-3.6}}
\newcommand{\cpHighADeltaLo}{{-6.6}}
\newcommand{\cpHighADeltaHi}{{-0.5}}

\newcommand{\cpHighABlindCells}{4}

\newcommand{\cpHighABlindDelta}{{-4.1}}
\newcommand{\cpHighABlindDeltaLo}{{-8.4}}
\newcommand{\cpHighABlindDeltaHi}{{+0.3}}

\newcommand{\cpEngDebRunSpread}{11.3}

\newcommand{\sevN}{80}
\newcommand{\sevCalls}{1{,}520}
\newcommand{\sevSpendUsd}{0.105}

\newcommand{\sevNProviders}{4}

\newcommand{\sevAccSa}{91.2}

\newcommand{\sevTokSa}{262}
\newcommand{\sevPmSa}{100}
\newcommand{\sevAccScfour}{91.2}

\newcommand{\sevTokScfour}{1{,}028}
\newcommand{\sevPmScfour}{0}
\newcommand{\sevAccSceight}{91.2}

\newcommand{\sevTokSceight}{2{,}061}
\newcommand{\sevPmSceight}{0}
\newcommand{\sevAccDeb}{90.0}

\newcommand{\sevTokDeb}{2{,}812}
\newcommand{\sevPmDeb}{0}

\newcommand{\sevDeltaEight}{{+1.2}}
\newcommand{\sevCiLoEight}{{+0.0}}
\newcommand{\sevCiHiEight}{{+3.8}}
\newcommand{\sevPEight}{p{=}0.727}

\newcommand{\sevDeltaFour}{{+1.2}}
\newcommand{\sevCiLoFour}{{+0.0}}
\newcommand{\sevCiHiFour}{{+3.8}}
\newcommand{\sevPFour}{p{=}0.727}

\newcommand{\sevCritAfrac}{0.912}
\newcommand{\sevCritInitRight}{73}
\newcommand{\sevCritInitWrong}{7}
\newcommand{\sevCritFix}{0}
\newcommand{\sevCritCor}{1}

\newcommand{\RvHolmMGsm}{12}

\newcommand{\RvHolmMMath}{12}

\newcommand{\RvHwGsmtwo}{4.5}

\newcommand{\RvMdeGsmtwo}{6}

\newcommand{\RvHolmMEng}{10}

\newcommand{\RvNR}{10}

\newcommand{\RvNRstandWide}{6}
\newcommand{\RvNRchangeDeclaredWord}{one}

\newcommand{\RvMathRtot}{five}

\newcommand{\RvMathRweaken}{four}

\newcommand{\RvHolmWideFails}{debate on GSM8K, GE on GSM8K, GE on MATH and debate on MMLU-Pro engineering}

\newcommand{\EqMargin}{5}

\newcommand{\EqMainMathDebUp}{$-0.8$}

\newcommand{\EqNMainExclHolm}{four}
\newcommand{\EqMainExclHolmList}{GSM8K HIER, MATH HIER, HumanEval debate and HumanEval HIER}

\newcommand{\EqNMainUpperHolm}{fourteen}

\newcommand{\EqMainNotUpperHolmList}{MMLU debate and MMLU-Pro eng. HIER}
\newcommand{\EqAccSaGsm}{78.8}

\newcommand{\EqAccSaEng}{26.7}

\newcommand{\EqCpBlindAllCells}{six}
\newcommand{\EqCpBlindAllDelta}{$-1.1$, $[-4.4,+2.1]$}
\newcommand{\EqMathScEightMinusDeb}{$+7.5$, $[-0.8,+15.8]$}

\newcommand{\EqTwoOutDeb}{1,970}
\newcommand{\EqTwoOutSa}{272}
\newcommand{\EqTwoOutSc}{2,196}
\newcommand{\EqTwoDebMinusSa}{$+5.5$, $[+0.5,+10.8]$}

\newcommand{\EqNrowsWord}{sixteen}

\newcommand{\AuNitems}{100}
\newcommand{\AuAccSa}{73.0}

\newcommand{\AuAccDeb}{78.7}
\newcommand{\AuHandDeb}{79.7}

\newcommand{\AuAccGe}{79.0}
\newcommand{\AuHandGe}{79.3}

\newcommand{\AuAccHier}{57.3}
\newcommand{\AuHandHier}{57.7}

\newcommand{\AuTwoTokSc}{2{,}956}
\newcommand{\AuTwoOutSc}{1{,}919}

\newcommand{\AuTwoTokDeb}{4{,}583}
\newcommand{\AuTwoOutDeb}{1{,}828}
\newcommand{\AuTScDeb}{$+6.0$, $[+1.3,+10.7]$}
\newcommand{\AuTScDebP}{p{=}0.006}
\newcommand{\AuTHandScDeb}{$+5.0$, $[+0.7,+9.7]$}
\newcommand{\AuTHandScDebP}{p{=}0.017}
\newcommand{\AuTScGe}{$+5.7$, $[+1.3,+10.3]$}

\newcommand{\AuTHandScGe}{$+5.3$, $[+1.0,+9.7]$}

\newcommand{\AuTScHier}{$+27.3$, $[+19.7,+35.3]$}

\newcommand{\AuTHandScHier}{$+27.0$, $[+19.3,+35.0]$}

\newcommand{\AuTDebSa}{$+5.7$, $[-1.3,+13.0]$}

\newcommand{\AuTGeSa}{$+6.0$, $[-0.3,+12.3]$}

\newcommand{\AuTHierSa}{$-15.7$, $[-24.0,-7.3]$}

\newcommand{\AuTEightyScHier}{$+28.3$, $[+19.2,+37.5]$}

\newcommand{\AuTTwoScDeb}{$+5.3$, $[+0.3,+10.3]$}
\newcommand{\AuTTwoScDebP}{p{=}0.033}
\newcommand{\AuTCapDeb}{$+1.0$, $[-4.0,+6.0]$}

\newcommand{\AuTCapSc}{$+0.3$, $[-2.0,+3.0]$}

\newcommand{\AuUpDeb}{$-2.3$}

\newcommand{\AuUpGe}{$-2.0$}

\newcommand{\AuUpHier}{$-21.0$}

\newcommand{\AuCapLoDebFinalHit}{38}
\newcommand{\AuCapLoDebFinalCalls}{900}
\newcommand{\AuCapLoDebFinalRecs}{26}
\newcommand{\AuCapLoScHit}{14}
\newcommand{\AuCapLoScCalls}{2{,}400}

\newcommand{\AuCapHiDebFinalHit}{0}

\newcommand{\AuCapHiScHit}{2}

\newcommand{\AuCalls}{4{,}496}
\newcommand{\AuCallsGpu}{4{,}000}
\newcommand{\AuCallsMac}{496}
\newcommand{\AuNflagged}{239}
\newcommand{\AuNA}{163}
\newcommand{\AuNB}{21}
\newcommand{\AuNBagainst}{14}
\newcommand{\AuNBfor}{0}
\newcommand{\AuNBeither}{7}
\newcommand{\AuNC}{55}
\newcommand{\AuNCtrunc}{51}
\newcommand{\AuNCluck}{8}
\newcommand{\AuFirstMatch}{3}
\newcommand{\AuFirstMatchCalls}{900}
\newcommand{\AuMacScRecs}{12}
\newcommand{\AuHierPcNoAns}{71}
\newcommand{\AuHierPcRecs}{300}
\newcommand{\AuHierPcNoAnsPct}{23.7}

\newcommand{\AuHierPcAccAns}{75.1}
\newcommand{\AuHierMacNoAns}{15}
\newcommand{\AuHierMacRecs}{80}
\newcommand{\AuHierMacNoAnsPct}{18.8}
\newcommand{\AuHierMacAcc}{57.5}
\newcommand{\AuHierMacAccAns}{70.8}
\newcommand{\AuHierJulNoAns}{8}
\newcommand{\AuHierJulRecs}{160}
\newcommand{\AuHierJulNoAnsPct}{5.0}

\newcommand{\AuHierJulAccAns}{72.4}
\newcommand{\AuHierMmluNoAns}{16}
\newcommand{\AuHierMmluRecs}{160}

\newcommand{\AuHierPcSaSameAns}{75.5}
\newcommand{\AuHierPcLossNoAns}{$-15.3$}
\newcommand{\AuHierPcLossAns}{$-0.3$}
\newcommand{\AuHierMacJulSaSameAns}{80.0}

\newcommand{\AuDriftMatSa}{78.8}
\newcommand{\AuDriftReSa}{71.2}

\newcommand{\AuDriftMatSc}{86.2}
\newcommand{\AuDriftReSc}{84.6}

\newcommand{\AuDriftGapMatDeb}{$+8.1$}

\newcommand{\AuDriftGapMatGe}{$+6.2$}

\newcommand{\AuDriftMatHier}{68.8}
\newcommand{\AuDriftReHier}{56.2}

\newcommand{\AuDriftGapMatHier}{$+17.5$}
\newcommand{\AuDriftMaxAbsSamePts}{1.7}
\newcommand{\AuReproSc}{80}

\newcommand{\AuReproDeb}{60}

\newcommand{\AuMacDeb}{77.5}

\newcommand{\AuReproGe}{67}

\newcommand{\AuMacGe}{76.2}

\newcommand{\AuReproHier}{69}

\newcommand{\AuMacHier}{57.5}

\newcommand{\AuMacHandDeb}{78.8}
\newcommand{\AuMacHandGe}{77.5}
\newcommand{\AuMacHandHier}{57.5}

\newcommand{\CtxWindow}{4{,}096}
\newcommand{\CtxMaxGsm}{2{,}176}
\newcommand{\CtxMaxMath}{3{,}976}
\newcommand{\CtxMaxMmlu}{2{,}133}
\newcommand{\CtxMaxEng}{4{,}644}
\newcommand{\CtxMaxCode}{3{,}714}
\newcommand{\CtxEngOver}{3}
\newcommand{\CtxEngCalls}{1{,}655}

\newcommand{\CtxEngMaxIn}{3{,}792}
\newcommand{\CtxEngMaxOut}{852}

\newcommand{\HeStubSa}{0}

\newcommand{\HeStubDeb}{17}

\newcommand{\HeStubGe}{12}

\newcommand{\HeStubHier}{6}

\newcommand{\HeUnpTot}{87}
\newcommand{\HeUnpCoord}{86}
\newcommand{\HeCapCoord}{2}

\newcommand{\HeUnpNotCap}{84}
\newcommand{\HePsScUnp}{18}
\newcommand{\HePsScN}{4{,}592}
\newcommand{\HePsScPct}{0.4}
\newcommand{\HePsDebUnp}{252}
\newcommand{\HePsDebN}{984}
\newcommand{\HePsDebPct}{25.6}
\newcommand{\HeStubScRange}{8 to 9}
\newcommand{\HeRescored}{926}

\newcommand{\HeGapSaDebUp}{$+10.7$}

\newcommand{\HeGapSaGeUp}{$+1.2$}

\newcommand{\HeGapSaHierUp}{$+8.2$}

\newcommand{\HeGapScGeUp}{$-2.7$}

\newcommand{\XwAccSc}{84.7}
\newcommand{\XwTokSc}{2{,}935}

\newcommand{\XwNoAnsHier}{23.7}
\newcommand{\XwAccDu}{84.0}

\newcommand{\XwAccDuH}{81.3}

\newcommand{\XwAccFix}{70.3}
\newcommand{\XwTokFix}{1{,}891}
\newcommand{\XwNoAnsFix}{1.3}
\newcommand{\XwDDuSc}{$-0.7$}
\newcommand{\XwIDuSc}{$[-5.0,+3.7]$}
\newcommand{\XwPDuSc}{p=0.75}

\newcommand{\XwDFixSc}{$-14.3$}
\newcommand{\XwIFixSc}{$[-21.3,-7.3]$}

\newcommand{\XwDDuDeb}{$+5.3$}
\newcommand{\XwIDuDeb}{$[0.0,+11.0]$}
\newcommand{\XwPDuDeb}{p=0.047}

\newcommand{\XwIFixHier}{$[+5.3,+20.7]$}
\newcommand{\XwPFixHier}{p=0.001}
\newcommand{\XwDDuSa}{$+11.0$}
\newcommand{\XwIDuSa}{$[+4.7,+18.0]$}
\newcommand{\XwPDuSa}{p{<}0.001}
\newcommand{\XwDFixSa}{$-2.7$}
\newcommand{\XwIFixSa}{$[-10.7,+5.3]$}
\newcommand{\XwPFixSa}{p=0.49}
\newcommand{\XwDFixPref}{$-13.3$}
\newcommand{\XwIFixPref}{$[-20.7,-6.3]$}

\newcommand{\XwUpDuSc}{$+3.0$}
\newcommand{\XwRatio}{1.7}
\newcommand{\XwKmatch}{5}
\newcommand{\XwAccPref}{83.7}
\newcommand{\XwTokPref}{1{,}830}
\newcommand{\XwLitFix}{47}
\newcommand{\XwLitHier}{51}
\newcommand{\XwDuCapPct}{0.6}
\newcommand{\XwDuMaxCtx}{2{,}833}
\newcommand{\XwDuDisagree}{10}

\newcommand{\XwFixHierAbs}{13.0}

\newcommand{\MaCalls}{780}
\newcommand{\MaAuto}{690}
\newcommand{\MaManual}{90}
\newcommand{\MaSpot}{30}
\newcommand{\MaSpotAgree}{30}
\newcommand{\MaRecords}{240}
\newcommand{\MaItems}{60}
\newcommand{\MaMisSc}{2}
\newcommand{\MaCallsSc}{480}
\newcommand{\MaMisCoord}{1}
\newcommand{\MaCallsCoord}{300}
\newcommand{\MaFlips}{0}
\newcommand{\MaAccSc}{88.3}
\newcommand{\MaAccDeb}{81.7}
\newcommand{\MaAccGe}{76.7}
\newcommand{\MaAccHier}{78.3}
\newcommand{\MaScorerRecords}{2}

\newcommand{\HmAccSa}{45.4}

\newcommand{\HmAccSaLfour}{60.2}
\newcommand{\HmAccSaLfive}{31.3}
\newcommand{\HmNoAnsSa}{3.8}

\newcommand{\HmAccSceightLfour}{66.7}
\newcommand{\HmAccSceightLfive}{39.5}

\newcommand{\HmAccDebLfour}{55.7}
\newcommand{\HmAccDebLfive}{33.6}
\newcommand{\HmNoAnsDeb}{0.4}

\newcommand{\HmNoAnsGe}{1.5}

\newcommand{\HmNoAnsHier}{2.0}

\newcommand{\HmDOutDeb}{$-6.0$}
\newcommand{\HmIOutDeb}{$[-9.9,-2.0]$}

\newcommand{\HmUpSaDeb}{$+2.5$}
\newcommand{\HmDIxDeb}{$+5.0$}
\newcommand{\HmIIxDeb}{$[-2.9,+12.9]$}
\newcommand{\HmPIxDeb}{p=0.22}
\newcommand{\HmDSfDeb}{$-8.1$}
\newcommand{\HmDEightDeb}{$-8.4$}

\newcommand{\HmDOutGe}{$-0.6$}
\newcommand{\HmIOutGe}{$[-4.7,+3.4]$}

\newcommand{\HmUpSaGe}{$+3.8$}
\newcommand{\HmDIxGe}{$+2.4$}
\newcommand{\HmIIxGe}{$[-5.6,+10.7]$}

\newcommand{\HmDSfGe}{$-6.9$}
\newcommand{\HmDEightGe}{$-7.4$}

\newcommand{\HmDOutHier}{$-3.9$}
\newcommand{\HmIOutHier}{$[-8.1,+0.3]$}

\newcommand{\HmUpSaHier}{$+0.6$}
\newcommand{\HmDIxHier}{$+6.6$}
\newcommand{\HmIIxHier}{$[-1.7,+15.2]$}

\newcommand{\HmDSfHier}{$-10.1$}
\newcommand{\HmDEightHier}{$-10.7$}
\newcommand{\HmDScSafour}{$+5.0$}
\newcommand{\HmPScSafour}{p=0.037}
\newcommand{\HmDScSaeight}{$+7.4$}
\newcommand{\HmPScSaeight}{p=0.003}
\newcommand{\HmDScSatwelve}{$+8.9$}
\newcommand{\HmPScSatwelve}{p{<}0.001}
\newcommand{\HmDDuSc}{$-5.6$}

\newcommand{\HmPDuSc}{p=0.003}
\newcommand{\HmDDuDeb}{$+2.8$}
\newcommand{\HmIDuDeb}{$[-1.0,+6.7]$}
\newcommand{\HmPDuDeb}{p=0.15}

\newcommand{\HmDuCalls}{4{,}716}
\newcommand{\HmDuGeCtx}{1}
\newcommand{\HmDuMaxCtx}{8{,}342}

\newcommand{\HmRangeLo}{5}
\newcommand{\HmRangeHi}{8}
\newcommand{\HmNLfour}{128}
\newcommand{\HmNLfive}{134}
\newcommand{\HmDeciding}{13{,}624}
\newcommand{\HmFlagged}{472}
\newcommand{\HmDiffer}{15}
\newcommand{\HmFlips}{0}
\newcommand{\HmScorerForms}{17}
\newcommand{\HmScorerItems}{13}

\newcommand{\MiNEasy}{238}
\newcommand{\MiNHard}{262}
\newcommand{\MiCapEasy}{1{,}024}
\newcommand{\MiCapHard}{2{,}048}

\newcommand{\MiDDeb}{$-4.3$}
\newcommand{\MiIDeb}{$[-9.5,+0.7]$}
\newcommand{\MiPDeb}{p=0.095}
\newcommand{\MiDEasyDeb}{$-4.1$}
\newcommand{\MiIEasyDeb}{$[-7.3,-1.0]$}

\newcommand{\MiDGe}{$-3.5$}
\newcommand{\MiIGe}{$[-8.6,+1.7]$}
\newcommand{\MiPGe}{p=0.19}
\newcommand{\MiDEasyGe}{$-3.9$}
\newcommand{\MiIEasyGe}{$[-7.1,-0.7]$}

\newcommand{\MiDHier}{$-1.7$}
\newcommand{\MiIHier}{$[-7.3,+3.8]$}
\newcommand{\MiPHier}{p=0.56}
\newcommand{\MiDEasyHier}{$-9.0$}
\newcommand{\MiIEasyHier}{$[-12.6,-5.5]$}

\newcommand{\RthPGsmDeb}{0.018}

\newcommand{\RthPGsmGe}{0.046}

\newcommand{\RthPGsmHier}{{<}0.001}

\newcommand{\RthPMathDeb}{0.096}

\newcommand{\RthPMathGe}{0.026}

\newcommand{\RthPMathHier}{0.005}

\newcommand{\RthPEngDeb}{0.015}

\newcommand{\RthPEngGe}{0.20}

\newcommand{\RthPEngHier}{0.46}

\newcommand{\RthPrCodeDeb}{{<}0.001}
\newcommand{\RthPCodeGe}{0.054}

\newcommand{\RthPrCodeHier}{{=}0.002}

\newcommand{\RthPrSaCodeDeb}{{<}0.001}

\newcommand{\RthPrSaCodeGe}{{=}0.003}

\newcommand{\RthPrSaCodeHier}{{<}0.001}

\newcommand{\RthPMmluMin}{0.14}
\newcommand{\RthCrossMath}{5.27}
\newcommand{\RthCrossRoundMath}{5.3}
\newcommand{\RthCrossGsm}{7.97}

\newcommand{\RthCrossMathSixty}{5.68}

\newcommand{\RthMemSa}{100}
\newcommand{\RthMemSceight}{91}
\newcommand{\RthMemScfour}{84}
\newcommand{\RthMemBestCoord}{6}

\newcommand{\RthHmPOutDeb}{p=0.002}

\newcommand{\RthEasyUpDeb}{$-1.4$}
\newcommand{\RthEasyUpGe}{$-1.3$}
\newcommand{\RthEasyUpHier}{$-6.0$}
\newcommand{\RthSevCISa}{[85,98]}
\newcommand{\RthSevCIScfour}{[85,98]}
\newcommand{\RthSevCISceight}{[85,98]}
\newcommand{\RthSevCIDeb}{[84,96]}

\newcommand{\MeN}{238}
\newcommand{\MeSaAcc}{79.0}

\newcommand{\MeSaTok}{566}

\newcommand{\MeSceightAcc}{84.7}

\newcommand{\MeSceightTok}{4{,}518}

\newcommand{\MeSctwelveAcc}{86.0}

\newcommand{\MeSctwelveTok}{6{,}789}

\newcommand{\MeDebAcc}{80.7}

\newcommand{\MeDebTok}{6{,}922}

\newcommand{\MeGeAcc}{80.8}

\newcommand{\MeGeTok}{4{,}474}

\newcommand{\MeHierAcc}{75.8}

\newcommand{\MeHierTok}{3{,}515}

\newcommand{\MeDSaMinusDeb}{$-1.7$}
\newcommand{\MeISaMinusDeb}{$[-5.3,+2.0]$}

\newcommand{\MeDSaMinusGe}{$-1.8$}
\newcommand{\MeISaMinusGe}{$[-5.5,+1.8]$}

\newcommand{\MeDSaMinusHier}{$+3.2$}
\newcommand{\MeISaMinusHier}{$[-0.8,+7.3]$}

\newcommand{\MeDScfourMinusDeb}{$+2.7$}
\newcommand{\MeIScfourMinusDeb}{$[-0.4,+5.9]$}

\newcommand{\MeDScfourMinusGe}{$+2.5$}
\newcommand{\MeIScfourMinusGe}{$[-0.7,+5.7]$}

\newcommand{\MeDSceightMinusDeb}{$+4.1$}
\newcommand{\MeISceightMinusDeb}{$[+1.0,+7.3]$}
\newcommand{\MePSceightMinusDeb}{p=0.011}

\newcommand{\MeDSceightMinusGe}{$+3.9$}
\newcommand{\MeISceightMinusGe}{$[+0.7,+7.1]$}
\newcommand{\MePSceightMinusGe}{p=0.014}

\newcommand{\MeDSceightMinusHier}{$+9.0$}
\newcommand{\MeISceightMinusHier}{$[+5.5,+12.6]$}
\newcommand{\MePSceightMinusHier}{p{<}0.001}

\newcommand{\MeDSceightMinusSa}{$+5.7$}
\newcommand{\MeISceightMinusSa}{$[+2.2,+9.4]$}

\newcommand{\RrGsmSaAcc}{80.4}

\newcommand{\RrGsmSaOut}{230}
\newcommand{\RrGsmSctwoAcc}{80.0}

\newcommand{\RrGsmScfourOut}{948}
\newcommand{\RrGsmSceightAcc}{86.8}

\newcommand{\RrGsmSceightOut}{1{,}904}

\newcommand{\RrGsmDebTok}{4{,}489}
\newcommand{\RrGsmDebOut}{1{,}791}
\newcommand{\RrGsmGeAcc}{81.0}

\newcommand{\RrGsmGeOut}{879}

\newcommand{\RrGsmHierOut}{582}
\newcommand{\RrDGsmSaMinusDeb}{$-0.6$}
\newcommand{\RrIGsmSaMinusDeb}{$[-3.4,+2.2]$}

\newcommand{\RrIGsmScfourMinusDeb}{$[+2.1,+6.2]$}

\newcommand{\RrDtGsmScfourMinusDeb}{3{,}028}
\newcommand{\RrAGsmScfourMinusDeb}{4.2}
\newcommand{\RrDGsmSceightMinusDeb}{$+5.8$}
\newcommand{\RrIGsmSceightMinusDeb}{$[+3.8,+7.9]$}
\newcommand{\RrPGsmSceightMinusDeb}{p{<}0.001}

\newcommand{\RrUGsmSceightMinusDeb}{$-4.1$}
\newcommand{\RrDtGsmSceightMinusDeb}{1{,}559}
\newcommand{\RrAGsmSceightMinusDeb}{5.8}
\newcommand{\RrDGsmSaMinusGe}{$-0.6$}
\newcommand{\RrIGsmSaMinusGe}{$[-3.1,+2.0]$}

\newcommand{\RrDGsmScfourMinusGe}{$+4.2$}

\newcommand{\RrDtGsmScfourMinusGe}{1{,}200}

\newcommand{\RrDGsmSceightMinusGe}{$+5.8$}
\newcommand{\RrIGsmSceightMinusGe}{$[+3.7,+8.0]$}
\newcommand{\RrPGsmSceightMinusGe}{p{<}0.001}

\newcommand{\RrUGsmSceightMinusGe}{$-4.1$}

\newcommand{\RrDGsmSaMinusHier}{$+5.1$}
\newcommand{\RrIGsmSaMinusHier}{$[+2.3,+8.1]$}

\newcommand{\RrDtGsmSaMinusHier}{1{,}520}

\newcommand{\RrDGsmSceightMinusHier}{$+11.5$}
\newcommand{\RrIGsmSceightMinusHier}{$[+8.9,+14.2]$}
\newcommand{\RrPGsmSceightMinusHier}{p{<}0.001}

\newcommand{\RrUGsmSceightMinusHier}{$-9.3$}

\newcommand{\RrMmluHierAcc}{56.2}

\newcommand{\RrDMmluSceightMinusHier}{$+10.0$}
\newcommand{\RrIMmluSceightMinusHier}{$[0.0,+20.0]$}

\newcommand{\RrEngScfourAcc}{30.7}

\newcommand{\RrEngScfourTok}{3{,}269}

\newcommand{\RrEngHierAcc}{30.3}

\newcommand{\RrEngHierTok}{6{,}067}

\newcommand{\RrDEngSceightMinusHier}{$+4.0$}

\newcommand{\RrPEngSceightMinusHier}{p=0.32}

\newcommand{\RrCodeSaAcc}{67.7}

\newcommand{\RrCodeSaTok}{476}

\newcommand{\RrIGsmFixMinusOrig}{$[+10.7,+17.4]$}

\newcommand{\RrAGsmFixMinusOrig}{14.0}

\newcommand{\RrIGsmSceightMinusSa}{$[+3.9,+8.9]$}

\newcommand{\RrAGsmSceightMinusSa}{6.4}

\newcommand{\RrDMmluFixMinusOrig}{$-1.9$}
\newcommand{\RrIMmluFixMinusOrig}{$[-11.2,+7.5]$}

\newcommand{\RrDEngFixMinusOrig}{$-0.7$}
\newcommand{\RrIEngFixMinusOrig}{$[-8.0,+7.0]$}

\newcommand{\RrNGsm}{500}

\newcommand{\RrCOneD}{$-9.9$}

\newcommand{\RrCOneAbs}{9.9}

\newcommand{\RrCTwoD}{$-6.7$}
\newcommand{\RrCTwoI}{$[-12.8,-0.9]$}
\newcommand{\RrCTwoP}{p=0.027}

\newcommand{\RrCTwoDvOne}{$-13.4$}

\newcommand{\RrCTwoPvOne}{p{<}0.001}

\newcommand{\RrCThreeD}{$-0.3$}
\newcommand{\RrCThreeI}{$[-5.8,+4.9]$}

\newcommand{\RrCThreeDvOne}{$-7.3$}

\newcommand{\RrCThreePvOne}{p=0.037}

\newcommand{\RrCFourD}{$-4.6$}
\newcommand{\RrCFourI}{$[-11.9,+2.4]$}

\newcommand{\RrCFourDvOne}{$-8.2$}

\newcommand{\RrCFourPvOne}{p=0.038}

\newcommand{\RrCOneSensD}{$-9.2$}
\newcommand{\RrCOneSensI}{$[-12.1,-6.3]$}

\newif\ifRrRfive
\newcommand{\RrCFiveD}{$-4.2$}
\newcommand{\RrCFiveI}{$[-9.2,+0.7]$}
\newcommand{\RrCFiveP}{p=0.094}
\newcommand{\RrCOneHolm}{{<}0.001}
\newcommand{\RrCTwoHolm}{0.11}

\newcommand{\RrCFiveHolm}{0.28}

\newcommand{\RrFvDebAcc}{81.1}
\newcommand{\RrFvDebCI}{[77,85]}
\newcommand{\RrFvDebTok}{7{,}082}
\newcommand{\RrFvGeAcc}{79.4}
\newcommand{\RrFvGeCI}{[75,84]}
\newcommand{\RrFvGeTok}{4{,}426}
\newcommand{\RrFvHierAcc}{76.8}
\newcommand{\RrFvHierCI}{[72,81]}
\newcommand{\RrFvHierTok}{3{,}608}
\newcommand{\RrFvSaAcc}{79.8}
\newcommand{\RrFvSaCI}{[75,85]}
\newcommand{\RrFvSaTok}{582}

\newcommand{\RrFvSceightAcc}{85.3}
\newcommand{\RrFvSceightCI}{[81,89]}
\newcommand{\RrFvSceightTok}{4{,}611}
\newcommand{\RrFvSctwelveAcc}{85.7}
\newcommand{\RrFvSctwelveCI}{[81,90]}
\newcommand{\RrFvSctwelveTok}{6{,}938}
\newcommand{\RrFvDDebMinusSceight}{$-4.2$}
\newcommand{\RrFvIDebMinusSceight}{$[-7.1,-1.3]$}

\newcommand{\RrFvDGeMinusSceight}{$-5.9$}
\newcommand{\RrFvIGeMinusSceight}{$[-9.1,-2.7]$}

\newcommand{\RrFvDHierMinusSceight}{$-8.5$}
\newcommand{\RrFvIHierMinusSceight}{$[-12.3,-4.9]$}

\newcommand{\RrFvDDebMinusSa}{$+1.3$}

\newcommand{\RrFvDGeMinusSa}{$-0.4$}

\newcommand{\RrFvDHierMinusSa}{$-3.1$}

\newcommand{\RrFvIxGeD}{$-1.5$}
\newcommand{\RrFvIxGeI}{$[-6.6,+3.8]$}
\newcommand{\RrFvIxGeP}{p=0.57}
\newcommand{\RrFvIxHierD}{$-2.1$}
\newcommand{\RrFvIxHierI}{$[-7.9,+3.5]$}
\newcommand{\RrFvIxHierP}{p=0.46}
\newcommand{\RrFvCapDebD}{$+0.4$}
\newcommand{\RrFvCapDebI}{$[-2.9,+3.9]$}
\newcommand{\RrFvCapGeD}{$-1.4$}
\newcommand{\RrFvCapGeI}{$[-5.0,+2.2]$}
\newcommand{\RrFvCapHierD}{$+1.0$}
\newcommand{\RrFvCapHierI}{$[-2.9,+4.8]$}
\newcommand{\RrFvCapSaD}{$+0.8$}
\newcommand{\RrFvCapSaI}{$[-2.9,+4.6]$}
\newcommand{\RrFvCapSceightD}{$+0.6$}
\newcommand{\RrFvCapSceightI}{$[-1.7,+2.7]$}
\newcommand{\RrFvCapSctwelveD}{$-0.3$}
\newcommand{\RrFvCapSctwelveI}{$[-2.1,+1.5]$}

\newcommand{\RrFvCtxMax}{6{,}555}
\newcommand{\RrFvCalls}{20{,}230}
\RrRfivetrue
\newcommand{\RrMemSa}{100}
\newcommand{\RrMemSceight}{98.5}

\newcommand{\RrMemBestCoord}{0}

\newcommand{\RrMemNConfigs}{seven}
\newcommand{\RrMemOrigHier}{0}
\newcommand{\RrCrossGsm}{14.79}
\newcommand{\RrCrossRoundGsm}{14.8}
\newcommand{\RrGsmSceightIn}{1{,}025}
\newcommand{\RrGsmDebIn}{2{,}698}
\newcommand{\RrNoAnsGsmFix}{0.8}
\newcommand{\RrTplGsmFix}{41.2}
\newcommand{\RrNoAnsGsmOrig}{22.6}
\newcommand{\RrTplGsmOrig}{56.5}
\newcommand{\RrNoAnsMmluFix}{5.6}

\newcommand{\RrNoAnsMmluOrig}{10.0}

\newcommand{\RrHeSampNoProgOne}{0.9}
\newcommand{\RrHeSampNoProgTwo}{0.3}
\newcommand{\RrHeCoordNoProgOne}{17.6}
\newcommand{\RrHeCoordNoProgTwo}{0.2}
\newcommand{\RrHeFinalOutputs}{4{,}428}
\newcommand{\RrHeParsedNew}{301}
\newcommand{\RrHeProgChanged}{410}

\newcommand{\RrHeSceightNoProgOne}{0.9}
\newcommand{\RrHeSceightNoProgTwo}{0.3}

\newcommand{\RrHeSceightChanges}{6}

\newcommand{\RrHeDebNoProgOne}{23.8}
\newcommand{\RrHeDebNoProgTwo}{0.2}
\newcommand{\RrHeDebCap}{1.5}
\newcommand{\RrHeDebChanges}{30}

\newcommand{\RrHeGeChanges}{28}

\newcommand{\RrHeHierChanges}{18}

\newcommand{\RrCtxMaxAll}{4{,}068}

\newcommand{\RrHeCtxMax}{3{,}660}

\newcommand{\RrHeVdiffSceight}{$-1.8$}
\newcommand{\RrHeVdiffDeb}{$-8.5$}
\newcommand{\RrHeVdiffGe}{$-8.5$}
\newcommand{\RrHeVdiffHier}{$-5.5$}
\newcommand{\RrHeOldMinusNewSa}{$+1.2$}

\newcommand{\RrHeOldMinusNewDeb}{$-3.4$}

\newcommand{\RrHwGsm}{2.5}
\newcommand{\RrMdeGsm}{4}
\newcommand{\RrHwCode}{6.1}
\newcommand{\RrMdeCode}{9}
\newcommand{\RrHwMmlu}{9.4}
\newcommand{\RrMdeMmlu}{13}
\newcommand{\RrHwEng}{7.2}
\newcommand{\RrMdeEng}{10}

\newcommand{\RrEngGeMinusSa}{+3.0}
\newcommand{\RrEngHierMinusSa}{+3.7}

\newcommand{\RrCOneHolmMin}{{<}0.001}
\newcommand{\RrCOneHolmMax}{{<}0.001}
\newcommand{\RrCTwoHolmMin}{0.081}
\newcommand{\RrCTwoHolmMax}{0.11}
\newcommand{\RrCThreeHolmMin}{0.94}
\newcommand{\RrCThreeHolmMax}{1.00}
\newcommand{\RrCFourHolmMin}{0.45}
\newcommand{\RrCFourHolmMax}{0.67}

\newcommand{\RrGsmFrontTot}{$\{$SA, SC $k{=}4$, SC $k{=}8$$\}$}
\newcommand{\RrGsmFrontOut}{$\{$SA, GE, SC $k{=}4$, SC $k{=}8$$\}$}

\newcommand{\RrMathRtot}{five}
\newcommand{\RrMathRweaken}{three}

\newcommand{\RrMathRstayList}{debate on GSM8K and HIER on GSM8K}
\newcommand{\RrMathRweakenList}{GE on GSM8K, debate on MATH and HIER on MATH}

\newcommand{\RrHwMath}{3.6}
\newcommand{\RrMdeMath}{5}
\newcommand{\RrHwGsmStrongDeb}{2.0}
\newcommand{\RrStrongGsmDeb}{SC $k{=}8$}
\newcommand{\RrHwGsmStrongGe}{2.0}
\newcommand{\RrStrongGsmGe}{SC $k{=}4$}
\newcommand{\RrHwGsmStrongHier}{2.6}
\newcommand{\RrStrongGsmHier}{SC $k{=}4$}
\newcommand{\RrEqNrows}{sixteen}
\newcommand{\RrEqNExcl}{ten}
\newcommand{\RrEqNUpper}{fifteen}
\newcommand{\RrEqMaxUpMmlu}{$+5.0$}
\newcommand{\RrEqMaxUpEng}{$+2.3$}

\newcommand{\RrEqMaxUpCode}{$+4.0$}
\newcommand{\RrEqBelowMarginList}{GSM8K HIER and MATH HIER}

\newcommand{\RrEqNEquiv}{one}
\newcommand{\RrEqEquivList}{HumanEval GE}
\newcommand{\RrEqBestMaxUp}{$+6.0$}
\newcommand{\RrEqBestMaxUpWhere}{MMLU-Pro engineering (HIER against SC $k{=}4$)}
\newcommand{\RrNCmpSentence}{4, 3 and 3 on GSM8K, 5, 3 and 3 on MATH, 4, 3 and 4 on MMLU, 4, 3 and 3 on MMLU-Pro engineering, 4, 3 and 4 on HumanEval, for debate, GE and HIER, and 2 for debate in the 200-item run}
\newcommand{\RrPMmluMin}{0.054}
\newcommand{\RrEnNRtot}{seven}
\newcommand{\RrEnNRen}{three}
\newcommand{\RrEnChanges}{GE on GSM8K (R to C), debate on MATH (R to C), HIER on MATH (R to C) and debate on MMLU-Pro engineering (R to C)}
\newcommand{\RrEnNChanges}{four}

\newcommand{\RrEnRatio}{29.0}
\newcommand{\RrEnOut}{1.09}
\newcommand{\RrEnIn}{0.038}
\newcommand{\RrEnRsq}{0.996}
\newcommand{\RrEnRatioRound}{29}

\newcommand{\RrEnRmseOls}{11.9}
\newcommand{\RrEnCvOls}{11.9}
\newcommand{\RrEnRsqOls}{0.9965}
\newcommand{\RrEnRmseNn}{12.5}
\newcommand{\RrEnCvNn}{12.5}
\newcommand{\RrEnRsqNn}{0.9961}

\newcommand{\RrEnCvCtx}{11.7}
\newcommand{\RrEnRsqCtx}{0.9967}
\newcommand{\RrEnCtxOut}{1.09}
\newcommand{\RrEnCtxIn}{0.025}

\newcommand{\RrEnCtxInOut}{$4.0{\times}10^{-5}$}
\newcommand{\RrEnCtxGain}{7}

\newcommand{\RrEnGsmScfour}{1{,}056}
\newcommand{\RrEnGsmSceight}{2{,}120}
\newcommand{\RrEnGsmDeb}{2{,}059}

\newcommand{\RrCrossCIGsm}{$[12.2,18.7]$}
\newcommand{\RrCrossCIMath}{$[4.7,6.0]$}
\newcommand{\TmGsmDeb}{3.1}

\newcommand{\TmGsmGe}{1.8}

\newcommand{\TmGsmHier}{2.6}

\newcommand{\TmMathDeb}{3.1}

\newcommand{\TmMathGe}{2.0}

\newcommand{\TmMathHier}{3.1}

\newcommand{\TmDeb}{3.1}
\newcommand{\GsmParetoKey}{1~debate $N{=}2$, 2~debate, 3~debate $R{=}2$, 4~GE $R{=}1$, 5~GES, 6~GE, 7~HIER $M{=}2$, 8~HIER, 9~HIERC}
\newcommand{\WrDriftSame}{3.4}

\newcommand{\WrDriftCross}{12.5}
\newcommand{\WrDriftSameWhere}{debate on HumanEval}
\newcommand{\WrDriftCrossWhere}{HIER (original) on GSM8K}
\newcommand{\WrDriftSampCross}{7.5}
\newcommand{\WrHierfixDrift}{$+1.0$}

\newcommand{\WrGsmDriftMax}{1.5}

\newcommand{\WrGsmOutMargin}{2.3}

\newcommand{\WrGsmWeakUnits}{output tokens, price ratios 3 to 5 and modeled energy}
\newcommand{\WrGsmKeepUnits}{total tokens and price ratio 2}

\newcommand{\WrMmluUp}{$-1.9$}
\newcommand{\WrMmluUpWithin}{$+0.6$}
\newcommand{\WrEngUp}{$+2.3$}
\newcommand{\WrEngUpWithin}{$+3.7$}
\newcommand{\WrDuMargin}{1.9}
\newcommand{\WrCFiveWithinD}{$+5.0$}
\newcommand{\WrCFiveWithinI}{$[-2.9,+12.9]$}

\newcommand{\XmNmodels}{four}
\newcommand{\XmModels}{Qwen3-4B, Qwen3-8B, Phi-4-mini and Qwen2.5-3B fp16}

\newcommand{\XmThinkingModels}{Qwen3-4B and Qwen3-8B}

\newcommand{\XmQwEightMathTHierSa}{+1.1, [$-$1.1, 3.1]}
\newcommand{\XmQwEightMathTHierScTwo}{+1.3, [$-$0.6, 3.1]}

\newcommand{\XmQwThreeGsmAccSa}{83.2}

\newcommand{\XmQwThreeGsmBe}{13.07}

\newcommand{\XmQwThreeMathAccSa}{82.4}

\newcommand{\XmQwThreeMathBe}{5.06}

\newcommand{\XmHeadTot}{under total-token cost, no coordination workflow was detectably more accurate than every sampling configuration of lower cost, in any of the 24 workflow, model and task combinations (verdicts: 12 R, 12 C)}

\newcommand{\XmVerdictsOut}{6 R, 18 C}

\newcommand{\XmBeatsText}{Coordination workflows were detectably more accurate than some cheaper sampling configurations (than SA in six and SC $k{=}2$ in four of the 24 combinations), but never than all of them under total tokens}

\newcommand{\XmThinkShareSc}{89 to 97}
\newcommand{\XmThinkShareDeb}{76 to 79}
\newcommand{\XmThinkBe}{0.18 to 0.32}
\newcommand{\XmThinkDebOverSc}{0.71 to 0.74}
\newcommand{\XmThinkAcc}{91.2 to 94.5}
\newcommand{\XmThinkMaxGap}{1.1}
\newcommand{\XmThinkCap}{1.1 to 4.3}
\newcommand{\XmThinkScFourCheaper}{four}
\newcommand{\XmThinkNcells}{four}
\newcommand{\XmThinkScFourMatch}{four}
\newcommand{\XmThinkTmDebNA}{two}
\newcommand{\XmThinkTmDeb}{1.4 to 1.5}

\newcommand{\XmThinkNWcells}{twelve}

\newcommand{\XmThinkNCTot}{twelve}

\newcommand{\XmNtModels}{Phi-4-mini and Qwen2.5-3B fp16}
\newcommand{\XmNtShareSc}{67 to 82}
\newcommand{\XmNtShareDeb}{40 to 44}
\newcommand{\XmNtBe}{2.25 to 13.07}
\newcommand{\XmNtDebOverSc}{1.31 to 1.54}
\newcommand{\XmNtAcc}{78.9 to 92.4}

\newcommand{\XmNtCap}{0.1 to 4.0}
\newcommand{\XmNtScFourCheaper}{four}
\newcommand{\XmNtNcells}{four}

\newcommand{\XmNtTmDeb}{2.6 to 6.1}
\newcommand{\XmNtScBeatsDeb}{four}
\newcommand{\XmNtScFourBeatsDeb}{two}
\newcommand{\XmNtNWcells}{twelve}
\newcommand{\XmNtNRTot}{twelve}

\newcommand{\XmNtNROut}{six}
\newcommand{\XmNtNCOut}{six}

\newcommand{\XmRefShareSc}{65 to 81}
\newcommand{\XmRefShareDeb}{40 to 45}
\newcommand{\HtN}{100}
\newcommand{\HtNall}{262}
\newcommand{\HtNany}{144}
\newcommand{\HtLfour}{58}
\newcommand{\HtLfive}{42}
\newcommand{\HtPosMax}{133}
\newcommand{\HtFirstHundredWhole}{86}
\newcommand{\HtWholeBeyond}{14}
\newcommand{\HtNextN}{33}
\newcommand{\HtLfourFirstHundred}{51}
\newcommand{\HtLfourAll}{128}
\newcommand{\HtLfiveAll}{134}
\newcommand{\HtSelSaWhole}{80.0}
\newcommand{\HtSelSaOther}{63.6}
\newcommand{\HtSelSaOtherN}{44}
\newcommand{\HtSelSaOutWhole}{4{,}301}
\newcommand{\HtSelSaOutOther}{5{,}846}
\newcommand{\HtSelDebWhole}{87.0}
\newcommand{\HtSelDebOther}{85.2}
\newcommand{\HtSelDebOtherN}{27}
\newcommand{\HtSelGeWhole}{88.0}
\newcommand{\HtSelGeOther}{82.1}
\newcommand{\HtSelGeOtherN}{39}
\newcommand{\HtSelHierWhole}{86.0}
\newcommand{\HtSelHierOther}{80.6}
\newcommand{\HtSelHierOtherN}{36}
\newcommand{\HtRecords}{646}
\newcommand{\HtCalls}{3{,}081}
\newcommand{\HtNoAnsSa}{16.0}
\newcommand{\HtThinkOpenSa}{14.0}
\newcommand{\HtAccSa}{80.0}

\newcommand{\HtAccScFour}{86.0}

\newcommand{\HtAccSc}{89.0}
\newcommand{\HtTokSc}{34{,}072}
\newcommand{\HtOutSc}{33{,}202}

\newcommand{\HtAccDeb}{87.0}
\newcommand{\HtTokDeb}{23{,}458}
\newcommand{\HtOutDeb}{19{,}394}

\newcommand{\HtAccGe}{88.0}

\newcommand{\HtAccHier}{86.0}

\newcommand{\HtTmDeb}{0.7}

\newcommand{\HtDTotDeb}{+1.0}
\newcommand{\HtITotDeb}{[0.0, 3.0]}
\newcommand{\HtDiscTotDeb}{1 against 0}

\newcommand{\HtDOutDeb}{+1.0}
\newcommand{\HtIOutDeb}{[0.0, 3.0]}

\newcommand{\HtTDebSa}{+7.0, [2.0, 13.0]}
\newcommand{\HtTDebScTwo}{+2.0, [0.0, 5.0]}
\newcommand{\HtTDebScFour}{+1.0, [0.0, 3.0]}
\newcommand{\HtTDebSc}{$-$2.0, [$-$6.0, 2.0]}

\newcommand{\HtTmGe}{0.5}

\newcommand{\HtDTotGe}{+2.0}
\newcommand{\HtITotGe}{[0.0, 5.0]}
\newcommand{\HtDiscTotGe}{2 against 0}

\newcommand{\HtDOutGe}{+3.0}
\newcommand{\HtIOutGe}{[0.0, 7.0]}
\newcommand{\HtDiscOutGe}{3 against 0}
\newcommand{\HtTGeSa}{+8.0, [2.0, 14.0]}
\newcommand{\HtTGeScTwo}{+3.0, [0.0, 7.0]}
\newcommand{\HtTGeScFour}{+2.0, [0.0, 5.0]}
\newcommand{\HtTGeSc}{$-$1.0, [$-$3.0, 0.0]}

\newcommand{\HtTmHier}{1.1}

\newcommand{\HtDTotHier}{0.0}
\newcommand{\HtITotHier}{[$-$4.0, 4.0]}

\newcommand{\HtDOutHier}{+1.0}
\newcommand{\HtIOutHier}{[$-$2.0, 4.0]}

\newcommand{\HtTHierSa}{+6.0, [0.0, 12.0]}
\newcommand{\HtTHierScTwo}{+1.0, [$-$2.0, 4.0]}
\newcommand{\HtTHierScFour}{0.0, [$-$4.0, 4.0]}
\newcommand{\HtTHierSc}{$-$3.0, [$-$8.0, 1.0]}
\newcommand{\HtBe}{0.23}
\newcommand{\HtBeCI}{[0.20, 0.26]}

\newcommand{\HtCapMax}{16.0}
\newcommand{\HtCapMin}{10.8}

\newcommand{\HtCapSc}{14.6}

\newcommand{\HtFbDDeb}{$-$8.3}
\newcommand{\HtFbIDeb}{[$-$15.0, $-$2.0]}
\newcommand{\HtFbCmpDeb}{SC $k{=}8$}
\newcommand{\HtFbDGe}{$-$2.3}
\newcommand{\HtFbIGe}{[$-$8.7, 3.7]}
\newcommand{\HtFbCmpGe}{SC $k{=}4$}
\newcommand{\HtFbDHier}{$-$6.7}
\newcommand{\HtFbIHier}{[$-$13.7, 0.3]}
\newcommand{\HtFbCmpHier}{SC $k{=}4$}
\newcommand{\HtFbSa}{52.0}

\newcommand{\HtCapDebOne}{13.7}
\newcommand{\HtCapDebTwo}{8.0}
\newcommand{\HtCapGeDraft}{16.0}
\newcommand{\HtCapGeCrit}{11.0}
\newcommand{\HtCapGeFinal}{7.0}
\newcommand{\HtCapHierPlan}{12.0}
\newcommand{\HtCapHierExec}{11.7}
\newcommand{\HtCapHierAgg}{8.0}
\newcommand{\HtItemsCutSa}{16.0}

\newcommand{\HtImpGainSa}{+16.0}

\newcommand{\HtItemsCutScFour}{23.0}
\newcommand{\HtWrongCutScFour}{11.0}

\newcommand{\HtImpGainScFour}{+10.0}
\newcommand{\HtItemsCutSc}{26.0}
\newcommand{\HtWrongCutSc}{8.0}

\newcommand{\HtImpGainSc}{+8.0}
\newcommand{\HtItemsCutDeb}{19.0}
\newcommand{\HtWrongCutDeb}{10.0}

\newcommand{\HtImpGainDeb}{+8.0}
\newcommand{\HtItemsCutGe}{17.0}
\newcommand{\HtWrongCutGe}{9.0}

\newcommand{\HtImpGainGe}{+7.0}
\newcommand{\HtItemsCutHier}{18.0}
\newcommand{\HtWrongCutHier}{10.0}

\newcommand{\HtImpGainHier}{+8.0}
\newcommand{\HtCutCalls}{239}

\newcommand{\HtCutSc}{117}
\newcommand{\HtCutDeb}{65}

\newcommand{\HtCleanDDeb}{0.0}
\newcommand{\HtCleanIDeb}{[0.0, 0.0]}
\newcommand{\HtCleanScDeb}{0.0, [0.0, 0.0]}

\newcommand{\HtCleanDGe}{0.0}
\newcommand{\HtCleanIGe}{[0.0, 0.0]}
\newcommand{\HtCleanScGe}{0.0, [0.0, 0.0]}

\newcommand{\HtCleanDHier}{$-$1.4}
\newcommand{\HtCleanIHier}{[$-$4.0, 0.0]}
\newcommand{\HtCleanScHier}{$-$1.4, [$-$4.2, 0.0]}

\newcommand{\HtCleanVerdicts}{every verdict C}
\newcommand{\HtImpDDeb}{$-$1.0}
\newcommand{\HtImpIDeb}{[$-$3.0, 0.0]}

\newcommand{\HtImpDGe}{$-$1.0}
\newcommand{\HtImpIGe}{[$-$3.0, 0.0]}

\newcommand{\HtImpDHier}{$-$2.0}
\newcommand{\HtImpIHier}{[$-$5.0, 0.0]}

\newcommand{\HtImpVerdicts}{every verdict C}
\newcommand{\HtCleanMaxAbs}{1.4}
\newcommand{\HtImpGainScFourInt}{10}
\newcommand{\HtImpWfRange}{7 to 8}
\newcommand{\HtCleanScN}{72 to 74}
\newcommand{\HtCleanRange}{74 to 76}
\newcommand{\TcCutCalls}{1{,}515}
\newcommand{\TcCutAnswer}{85}
\newcommand{\TcCutCorrect}{19}
\newcommand{\TcRuns}{four}

\newcommand{\TcChangedText}{changed none, two and five of the 24 verdicts, each from C to R}
\newcommand{\TcMaxShift}{1.5}
\newcommand{\TcImpGainMax}{3.6}
\newcommand{\TcImpGainSc}{2.1}
\newcommand{\TcImpGainDeb}{1.1}
\newcommand{\MgN}{130}
\newcommand{\MgNcalls}{3{,}250}
\newcommand{\MgHours}{2.3}
\newcommand{\MgIdleStart}{50.0}
\newcommand{\MgIdleEnd}{50.6}
\newcommand{\MgOut}{1.06}
\newcommand{\MgIn}{0.027}

\newcommand{\MgRsq}{0.999}
\newcommand{\MgRatio}{39}
\newcommand{\MgRatioCI}{[37, 40]}
\newcommand{\MgOlsIcpt}{$-$6.5}
\newcommand{\MgNetOut}{0.57}
\newcommand{\MgNetIn}{0.016}

\newcommand{\MgNetRatio}{35}
\newcommand{\MgNetRatioCI}{[34, 37]}

\newcommand{\MgJScfour}{1{,}005}

\newcommand{\MgAccScfour}{88.5}

\newcommand{\MgJDeb}{1{,}990}

\newcommand{\MgAccDeb}{82.3}

\newcommand{\MgJGe}{969}

\newcommand{\MgJHier}{665}

\newcommand{\MgErrRange}{4 to 7}
\newcommand{\MgVMeasDeb}{R {\scriptsize SC $k{=}4$}}
\newcommand{\MgVMeasGe}{C}
\newcommand{\MgVMeasHier}{C}
\newcommand{\MgVNetDeb}{R {\scriptsize SC $k{=}4$}}
\newcommand{\MgVNetGe}{C}
\newcommand{\MgVNetHier}{C}
\newcommand{\MgVModDeb}{R {\scriptsize SC $k{=}4$}}
\newcommand{\MgVModGe}{C}
\newcommand{\MgVModHier}{C}
\newcommand{\MgVTokDeb}{R {\scriptsize SC $k{=}4$}}
\newcommand{\MgVTokGe}{R {\scriptsize SC $k{=}4$}}
\newcommand{\MgVTokHier}{R {\scriptsize SC $k{=}4$}}
\renewcommand{\MathScfourOut}{1{,}825}
\renewcommand{\MathScfourTok}{2{,}220}
\renewcommand{\MathSctwoTok}{1{,}104}
\renewcommand{\XfGemmaDebTok}{3{,}247}
\renewcommand{\XfGemmaGeTok}{2{,}318}
\renewcommand{\XfGemmaHierTok}{1{,}678}
\renewcommand{\XfGemmaSceightTok}{2{,}253}
\renewcommand{\XfGemmaScfourTok}{1{,}127}
\renewcommand{\XfLlamaDebTok}{4{,}324}
\renewcommand{\XfLlamaGeTok}{3{,}013}
\renewcommand{\XfLlamaHierTok}{1{,}655}
\renewcommand{\XfLlamaSceightTok}{2{,}557}
\renewcommand{\XfLlamaScfourTok}{1{,}292}
\renewcommand{\capProEng}{1{,}024}
\renewcommand{\nCallsProEng}{9{,}150}

\renewcommand{\routerTokMath}{1{,}306}

\renewcommand{\tokDebateProEng}{7{,}909}

\renewcommand{\tokSCEightProEng}{6{,}592}

\renewcommand{\MathRerunCompareSentence}{SC $k{=}2$ and $k{=}4$ at the 1{,}024 cap are each cheaper than debate, GE and HIER in total tokens, with accuracy not distinguishable in any of the six pairings (hierarchical bootstrap; from SC $k{=}2$ minus debate, $+0.8$, $[-8.3,+10.0]$, to SC $k{=}4$ minus HIER, $+9.2$, $[-0.8,+19.2]$).}
\renewcommand{\HmAccSceightLfive}{39.6}

\renewcommand{\MathOutFrontierSentence}{On MATH$_{60}$ under output-only costing, debate (3{,}100 output tokens, 79.2\%) is off the point-estimate frontier: SC $k{=}2$ (907 output tokens, 80.0\%) and SC $k{=}4$ (1{,}825 output tokens, 82.5\%) use fewer output tokens at equal or higher point accuracy.}


\newcommand{\CodeURL}{\url{https://github.com/Abelo9996/sampling-or-coordination}}

\newcommand{\hiermark}{\textsuperscript{h}}
\newcommand{\hiernote}{\hiermark{}Original HIER, unrepaired aggregator line (Section~\ref{par:hier}).}

\usepackage{flafter}  
\hypersetup{pdftitle={Sampling or Coordination? Cost-Accuracy Frontiers for Homogeneous Small-Model LLM Agent Workflows},pdfauthor={Abel Yagubyan}}

\title{Sampling or Coordination? Cost-Accuracy Frontiers for Homogeneous Small-Model LLM Agent Workflows}
\author{Abel Yagubyan\\ Independent Researcher}

\begin{document}
\maketitle

\begin{abstract}
Multi-agent workflows such as debate often beat a single LLM call but spend
several times the tokens. At the same budget, does coordinating calls beat
sampling repeatedly with a majority vote (self-consistency, SC)? For a
small language model (Qwen2.5-3B-Instruct, 4-bit, run locally) on GSM8K, MATH,
MMLU, MMLU-Pro engineering and HumanEval, it did not: at equal or lower total-token
cost, no debate, generator-evaluator or planner-executor workflow was detectably
more accurate than the best SC or single-call configuration on any task, and on GSM8K and MATH debate
used \TmDeb{} times the tokens of the cheapest SC configuration at least as
accurate. On the hardest MATH problems (levels 4 and 5), under a protocol fixed
before any SC or coordination accuracy was computed, every workflow scored \HmRangeLo{} to
\HmRangeHi{} points below SC of no greater cost. Four more models on GSM8K and
MATH (two Qwen3 thinking models, Phi-4-mini, and Qwen2.5-3B unquantized) gave the
same verdict under total and output tokens; the thinking models' long private
reasoning made debate cheaper than eight SC samples, though four stayed cheaper.
A generated token used
\RrEnRatioRound{} to \MgRatio{} times the measured GPU energy of a prompt token (code,
GSM8K), so token
totals overstate the energy of workflows that resend transcripts. We release a
cost-matched dominance test for any cost unit, give the price ratio at which SC
stops being cheaper than debate, and show that identical reruns can move beyond
their within-run intervals. Code and logs: \CodeURL.

\end{abstract}

\section{Introduction}
\label{sec:intro}

Multi-agent workflows built from large language models (LLMs), such as
debate~\citep{du2023debate,smit2024mad}, mixture-of-agents~\citep{wang2024moa},
reflection loops~\citep{shinn2023reflexion} and orchestration
frameworks~\citep{wu2023autogen,hong2024metagpt}, often report higher accuracy
than a single model call. They usually also spend more tokens: more agents, more
rounds, longer contexts. A head-to-head win then mixes a better method with a
bigger budget, and agent evaluations rarely control for the
budget~\citep{kapoor2024agents,wang2024tokeneconomies}. The simplest way to spend
a budget is independent sampling with a majority vote
(self-consistency, SC;~\citealp{wang2023selfconsistency}), a known way to turn
test-time compute into accuracy~\citep{snell2024scaling,li2024moreagents}. We ask,
for one small open model on tasks with checkable answers, which use of a fixed
token budget wins: sampling or coordination.

\begin{figure}[t]\centering
\includegraphics{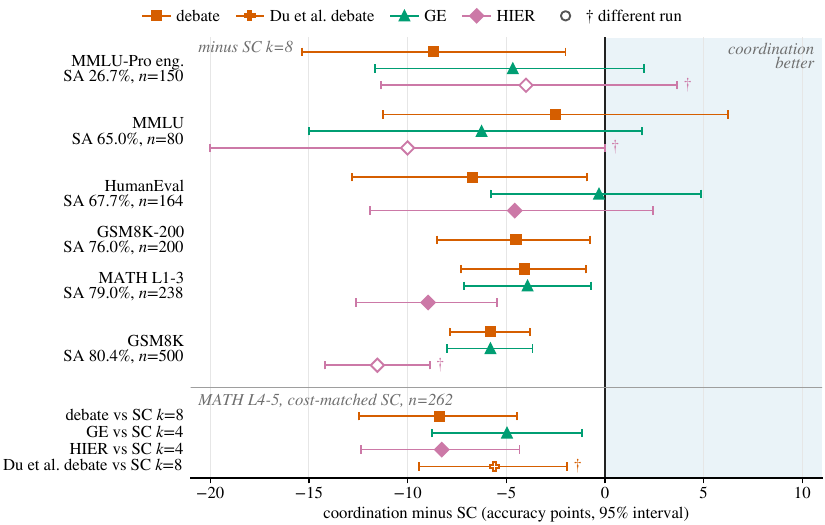}
\caption{Each coordination workflow minus SC $k{=}8$, the comparator fixed for
every task without reference to accuracy (accuracy points, 95\% hierarchical
intervals, unadjusted). Upper block: the runs of Table~\ref{tab:crosstask}
(GSM8K-200: the 200-item run); lower block: MATH levels 4 to 5, each workflow
against its cost-matched SC configuration (Table~\ref{tab:hard}). Open markers
and $\dagger$: workflow and comparator come from different runs
(Table~\ref{tab:overview}). No interval lies wholly in the shaded region, where
coordination would be better.}
\label{fig:overview}
\end{figure}

Sampling wins. With Qwen2.5-3B-Instruct quantized to 4 bits and served on a
laptop and a desktop GPU, no coordination workflow (multi-agent debate, a
generator-evaluator GE or a planner-executor HIER) was detectably more accurate
than the best sampling configuration of equal or lower total-token cost, on any
of five tasks (Figure~\ref{fig:overview}). One-sided 95\% bounds (unadjusted)
exclude any gain over SC $k{=}8$ for every workflow on GSM8K and MATH levels 1
to 3 and for debate on MMLU-Pro engineering and HumanEval, and
cap the gain at \RrEqMaxUpMmlu{} points on MMLU, \RrEqMaxUpEng{} on MMLU-Pro
engineering (\WrEngUpWithin{} when HIER is taken from the run that holds the
sampling configurations) and \RrEqMaxUpCode{} on HumanEval (Table~\ref{tab:equiv}). The
result extends to hard problems: on MATH levels 4 to 5, under a protocol
committed before any SC or coordination accuracy of that run was computed, each
workflow was \HmRangeLo{} to \HmRangeHi{} points below SC of no greater cost
(Section~\ref{sec:hard}). We call the \emph{token multiple} of a workflow its mean
total tokens divided by those of the cheapest SC configuration that is at least as
accurate on point estimates. On GSM8K and MATH levels 1 to 3 it is \TmGsmDeb{} and
\TmMathDeb{} for debate, \TmGsmGe{} and \TmMathGe{} for GE, and \TmGsmHier{} and
\TmMathHier{} for HIER (Table~\ref{tab:crosstask}).

\paragraph{Contributions.}
\begin{enumerate}[leftmargin=1.6em,itemsep=0.15em,topsep=0.2em]
\item \emph{Verdicts under several cost units.} The cost-matched dominance test
  (Section~\ref{sec:setup}; R robustly dominated, C cheaper with accuracy not
  distinguishable, N not dominated) for each workflow
  under total tokens, output tokens, price-weighted tokens, serial time, GPU
  energy measured on code and on GSM8K, and energy modeled from the code
  measurement on every task (Sections~\ref{sec:results} and~\ref{sec:cost}). On GSM8K (\RrNGsm{}
  items, three seeds) the single call and SC $k{=}4$ are each non-dominated in
  \RrMemSa\% of seed-aware resamples and SC $k{=}8$ in \RrMemSceight\%, against
  \RrMemBestCoord\% for every coordination workflow. Under output tokens only,
  \RrMathRweaken{} of the \RrMathRtot{} robust dominations on the mathematics
  tasks weaken to differences within noise.
\item \emph{Price ratio and energy split.} SC $k{=}4$ is cheaper and more
  accurate than debate on GSM8K at every output:input price ratio; SC $k{=}8$ is
  cheaper below a break-even price ratio of \RrCrossRoundGsm{} on GSM8K and
  \RthCrossRoundMath{} on MATH. A prompt token cost about $1/\RrEnRatioRound$ of the measured GPU energy
  of a generated one on code and $1/\MgRatio$ on GSM8K, so total tokens overstate the energy of workflows that
  resend transcripts (Section~\ref{sec:cost}).
\item \emph{Tests fixed before the reruns.} A family of five tests, fixed in a
  protocol committed before any rerun record existed and Holm-adjusted together:
  the repaired HIER against its cost-matched SC configuration on GSM8K (C1);
  debate, GE and HIER against theirs on HumanEval (C2 to C4); and whether debate
  gains on harder problems~\citep{yang2025revisiting}, with MATH levels 4 to 5
  against levels 1 to 3 at equal token caps (C5). HIER stays below SC after
  adjustment (C1, \RrCOneD{} points, Holm $p{\RrCOneHolm}$), no code test has a
  Holm-adjusted $p$ below 0.05, and C5 is \RrCFiveD{} points (\RrCFiveI): no
  gain on harder problems was detected, and the sign of the estimate is not robust,
  since within the hard run level 5 against level 4 points the predicted way
  (Sections~\ref{sec:extra}, \ref{sec:hard} and~\ref{sec:robust}).
\item \emph{Mechanism.} Item counts of what discussion and critique fix and
  break. Relative to its own round-0 vote, debate's discussion round broke more
  items than it fixed on GSM8K, MATH and MMLU (point estimates; on MMLU-Pro
  engineering it fixed \cpEngDebFix{} and broke \cpEngDebCor), and the GE critic
  is close to non-discriminating. An accounting identity shows why such a step
  loses accuracy once base accuracy exceeds one half; in a held-out test of the
  identity as a decision rule, only its base-accuracy screen is supported
  (Section~\ref{sec:loss} and Appendix~\ref{sec:mechanism}).
\item \emph{Measurement reliability.} Run-to-run drift of identical
  configurations, larger than within-run intervals for two of them (identical
  agent configurations also act differently across runs in tool-calling
  pipelines;~\citealp{yagubyan2026consistency}); extraction
  audits; and a rerun, under a protocol fixed before its records existed, that
  repairs the planner-executor's answer line and the code extractor; and a
  within-run check of every comparison that crosses runs
  (Sections~\ref{sec:extra} and~\ref{sec:robust}, Appendices~\ref{app:audit},
  \ref{app:limits} and~\ref{supp:withinrun}).
\item The harness, prompts, analysis code and per-record logs (\CodeURL), from
  which every table and figure regenerates without a model call, and the
  cost-matched dominance test and break-even price ratio as two functions.
\end{enumerate}
The main results are:
\begin{itemize}[leftmargin=1.4em,itemsep=0.1em,topsep=0.2em]
\item At equal or lower total-token cost, no coordination workflow was detectably
  more accurate than self-consistency or a single call on any of five tasks;
  debate spent \TmDeb{} times the tokens of the cheapest SC configuration that was
  at least as accurate.
\item With its answer line repaired, the planner-executor still scored
  \RrCOneAbs{} points below its cost-matched comparator SC $k{=}4$ on GSM8K (C1,
  Holm $p{\RrCOneHolm}$).
\item SC $k{=}8$ is cheaper than debate below a break-even price ratio of
  \RrCrossRoundGsm{} on GSM8K (\RthCrossRoundMath{} on MATH), and SC $k{=}4$ is
  cheaper at every ratio.
\item A generated token cost \RrEnRatioRound{} (code) to \MgRatio{} (GSM8K) times the
  measured GPU energy of a prompt token, so total tokens overstate the energy of workflows that
  resend transcripts.
\item Four more models on GSM8K and MATH (two Qwen3 thinking models,
  Phi-4-mini, and Qwen2.5-3B unquantized) gave the same verdict under total and
  output tokens. Without thinking, SC $k{=}8$ was detectably more accurate than
  debate in every run; with thinking, the private reasoning made debate cheaper
  than SC $k{=}8$ above a price ratio of \XmThinkBe{}. SC
  $k{=}4$ stayed cheaper than debate at every ratio in all eight runs.
\item No gain for debate on harder problems was detected: its gap to SC $k{=}8$
  moved by \RrCFiveD{} points from MATH levels 1 to 3 to levels 4 to 5 at equal
  token caps (C5, interval includes zero); the sign is not robust, since within
  the hard run level 5 against level 4 points the predicted way.
\end{itemize}

\paragraph{Relation to prior work.} The direction of the main result agrees with
prior work. For larger models, chain-of-thought self-consistency often beats
debate and Reflexion at comparable compute~\citep{wang2024tokeneconomies};
majority voting accounts for most of the gains credited to multi-agent
debate~\citep{choi2025debate}; debate variants often do not beat
self-consistency at comparable cost~\citep{smit2024mad,zhang2025stopmad}; models
do not reliably correct their own reasoning without external
feedback~\citep{huang2024selfcorrect}; and strong single-agent baselines match
many multi-agent workflows~\citep{rethinkingmas2026,tran2026single}. Three 2026
studies reach the same direction for small open models: with Qwen2.5 models from
1.5B to 7B, including the 3B model used here at 8 bits, and repeated sampling at
equal generated-token cost~\citep{mirzaei2026sample}, across 23 open models with
generation-matched voting~\citep{ferreira2026beyond}, and under a shared context
window~\citep{nguyen2026think} (Section~\ref{sec:related}).
\citet{yang2025revisiting} qualify the picture by model capability: with the
number of generations matched, self-consistency is best on MATH500 at every
Qwen2.5 scale from 1.5B to 32B, but debate is relatively more effective on the
hardest problems (AIME), where smaller models (1.5B to 7B) gain more from it than
larger ones. This paper adds the measurement around the comparison: verdicts
under several cost units including measured energy, the break-even price
ratio below which sampling is cheaper, a test of the difficulty prediction fixed before
its rerun, and the run-to-run drift of identical configurations. The
mathematics tasks are at the easy end for this model (single call
\RrGsmSaAcc\% on GSM8K and \MeSaAcc\% on MATH levels 1 to 3), so we add MATH
levels 4 to 5 (single call \HmAccSa\%); AIME-level problems were not run. Probes
at 7B and 70B and with two other small model families agree in direction or
detect no difference (Section~\ref{sec:robust}). A replication on the two
mathematics tasks with two Qwen3 thinking models, Phi-4-mini and Qwen2.5-3B
unquantized found no coordination workflow detectably more accurate than every
cheaper sampling configuration, under total or output tokens
(Section~\ref{sec:xmodel}).

\paragraph{What a practitioner decides differently.} The closest study,
\citet{mirzaei2026sample}, reaches the same direction with the same 3B model,
counting generated tokens only. Five decisions need the measurements added here.
(i)~\emph{API pricing.} Debate reads more prompt tokens than SC $k{=}8$ and
generates fewer, so generated tokens alone cannot say which is cheaper under a
given price list; the break-even price ratio says that SC $k{=}8$ is cheaper below
an output:input price ratio of \RrCrossRoundGsm{} on GSM8K (\RthCrossRoundMath{} on
MATH), and SC $k{=}4$ at every ratio. (ii)~\emph{Any cost unit.} The cost-matched
dominance test takes per-query cost in whatever unit a deployment pays (tokens,
price or joules) and returns R, C or N; Table~\ref{tab:costverdict} shows which
verdicts change with the unit. (iii)~\emph{Energy.} A prompt token cost about
$1/\RrEnRatioRound$ (code) and $1/\MgRatio$ (GSM8K) of the measured GPU energy of a
generated one, so total tokens
are the wrong energy budget for workflows that resend transcripts:
\RrEnNChanges{} of the \RrEnNRtot{} total-token dominations weaken under modeled
energy. (iv)~\emph{Hard problems.} At 3B, under a protocol fixed before any
SC or coordination accuracy was computed, every workflow was \HmRangeLo{} to \HmRangeHi{} points below
SC of no greater cost on MATH levels 4 to 5, so harder problems are no reason to
switch to debate at this scale; \citet{mirzaei2026sample} split by level only in an
exploratory analysis at 1.5B. (v)~\emph{Single-run comparisons.} They run each
stochastic method once; here identical configurations moved by more than their
within-run intervals between runs, so a comparison whose arms come from two runs
needs a same-run check (Section~\ref{sec:robust}).

\section{Related work}
\label{sec:related}

\paragraph{Multi-agent LLM workflows.} Debate~\citep{du2023debate,liang2024encouraging},
critique and revision~\citep{shinn2023reflexion}, planner-executor
decomposition~\citep{hong2024metagpt,wu2023autogen},
mixture-of-agents~\citep{wang2024moa} and sampling many
agents~\citep{li2024moreagents} report accuracy gains, usually without holding
inference compute fixed or comparing with a single model given the same compute.
M3MAD-Bench~\citep{li2026m3mad} benchmarks debate variants across domains and
modalities with token and time costs reported beside accuracy; our comparison
instead fixes the cost axis and asks which configuration is not dominated.

\paragraph{Matched-budget comparisons of debate and voting.} \citet{wang2024tokeneconomies}
evaluate reasoning strategies under token, query and dollar budgets and find
that chain-of-thought self-consistency at comparable compute frequently beats
strategies from the literature, and that multi-agent debate and Reflexion,
unlike self-consistency, can get worse as the budget grows. \citet{choi2025debate}
separate multi-agent debate into majority voting and inter-agent debate, find on
seven benchmarks that voting alone accounts for most of the gains attributed to
debate, and show that debate modeled as a stochastic process forms a martingale
over the agents' beliefs, so debate alone does not raise expected correctness.
\citet{zhang2025stopmad} report that five debate methods often fail to beat
chain-of-thought and self-consistency across nine benchmarks and four models
while using more compute, and that mixing different models in the debate helps.
\citet{yang2025revisiting} match the number of generations rather than tokens
(Section~\ref{sec:intro}). \citet{smit2024mad} benchmark debate protocols against
self-consistency and ensembling on API models and find that debate does not
reliably beat them. \citet{kapoor2024agents} plot accuracy against dollar cost
and find that simple baselines match complex agents.
\citet{rethinkingmas2026} and \citet{whynotboth2025} report strong single-agent
baselines, \citet{tran2026single} find that single agents match or beat
multi-agent systems on multi-hop reasoning when reasoning tokens are held equal,
and automatically designed multi-agent systems trail chain-of-thought
self-consistency at up to ten times the cost with frontier
models~\citep{jwalapuram2026illusion}. On one shared stack (loader, tool access,
answer contract, usage accounting and trajectory logging), \citet{fu2026moreagents}
find that one of six multi-agent workflows beats a single-agent controller with
GPT-4.1 and the other five trail it.
One result points the other way: \citet{wunderlich2026multiagent} compare
self-consistency, self-refinement, debate and mixture-of-agents on MMLU-Pro and
BBH, mainly with Llama-3.1-70B and compute estimated from runtime, and find that
at equal compute debate beats self-consistency by 1.3 points because
self-consistency saturates earlier. Our engineering slice of MMLU-Pro is the
closest setting in this paper, at 3B parameters and with token cost; there the
self-consistency advantage over debate held in the matrix run, but a debate
rerun came close to self-consistency (Appendix~\ref{sec:proeng}), so we do not
read our engineering result as evidence against theirs.

\paragraph{Small open models, 2026.} Three recent studies overlap closely with
the direction of our main result. \citet{mirzaei2026sample}
compare seven methods, among them Self-Refine, Reflexion and the debate of
\citet{du2023debate}, with repeated sampling interpolated at each method's
generated-token cost, using Qwen2.5-1.5B-Instruct and Qwen2.5-3B-Instruct at 8 bits
on a CPU (llama.cpp; four methods, not debate, also at 7B), on 150 GSM8K and 150
MATH-500 items; no method is reliably better than sampling. They count generated
tokens only (input tokens were not recorded) and run each stochastic method once.
An exploratory, uncorrected split by MATH level at 1.5B puts debate 7.1 points
behind the cost-matched baseline on levels 4 to 5, against $+0.9$ on levels 1 to
2, with forced Reflexion further behind on levels 4 to 5.
\citet{ferreira2026beyond} find across 23 open-weight models that debate ties or
trails generation-matched majority voting; we hold total and output tokens
rather than generation count fixed, add generator-evaluator and planner-executor
workflows and code, and report verdicts under price-weighted tokens, serial time
and measured energy. \citet{nguyen2026think} derive when reading peers costs more
reasoning than it returns under a shared window and find self-consistency
matching or beating debate at 93\% of matched settings; our setting gives each
call its own window, holds total or output tokens fixed, and reports the price
ratio at which the cheapest SC configuration stops dominating debate.
\citet{hu2026scouting} match a generated-token ceiling rather than realized cost
and study per-item routing between greedy, voting and debate at 8B; we match
realized cost and ask whether any coordination workflow beats the cheapest
adequate sampling configuration. Relative to \citet{mirzaei2026sample} in
particular, this paper records input as well as output tokens, which yields the
break-even price ratio and the verdicts under price and energy; repeats seeds and
runs, which exposes run-to-run drift; and tests the hard-problem split at 3B under
a protocol fixed in advance. Relative to all three, it adds cost units
beyond tokens (price-weighted tokens, serial time, and GPU energy measured on code
and GSM8K and modeled elsewhere), the break-even price ratio, two coordination workflows
besides debate (a planner-executor, and a generator-evaluator close to the
Self-Refine that \citet{mirzaei2026sample} test) and a code task scored by unit
tests, together with a difficulty test fixed before its rerun and the run-to-run
drift of identical configurations. Table~\ref{tab:positioning} compares nine earlier
studies with this one, as each reports itself.

\paragraph{Voting and the one-half threshold.} \citet{chen2024morecalls} show that
voting accuracy can first rise and then fall as the number of calls grows,
because more calls help easy queries and hurt hard ones, where a query is hard
when some wrong answer is more likely than the correct one. The accounting
identity in Appendix~\ref{sec:identity} has the same one-half break-even for a
step whose error signal is at chance, applied to a coordination step at task
level rather than to a vote per item. \citet{nilayam2026detection} decompose
multi-stage pipelines into a detection rate and a conditional miscorrection rate,
with a threshold conditional on revising a wrong input rather than a
net-accuracy break-even.

\paragraph{Self-correction.} Models are unreliable at correcting their own
reasoning~\citep{huang2024selfcorrect}; self-repair often does not beat
independent resampling at matched cost~\citep{olausson2024selfrepair}; and
multi-agent failures have their own taxonomy~\citep{cemri2025whyfail}.
\citet{bertalanic2026cost} show that homogeneous 7B to 8B debate reaches equal or
lower accuracy than isolated self-correction at 2.1 to 3.4 times the tokens and decompose its failures into
conformity, fragility and consensus collapse, and \citet{hao2026flips} separate
peer-driven answer changes from those that occur without peers. We count the same
right-to-wrong and wrong-to-right transitions against a cost-matched
self-consistency baseline.

\paragraph{Test-time compute, scale and energy.} Self-consistency samples
several chains and votes~\citep{wang2023selfconsistency}; tree search over
reasoning states~\citep{yao2023tot}, compute-optimal inference for one
model~\citep{wu2024inference,snell2024scaling} and repeated
sampling~\citep{brown2024monkeys} give other ways to spend test-time compute.
Adaptive self-consistency stops sampling once answers
agree~\citep{aggarwal2023adaptive,li2024esc}, and cascades and
routers~\citep{chen2023frugalgpt,ong2024routellm} escalate only hard queries; we
use this idea only as a diagnostic (Appendix~\ref{app:router}).
\citet{kim2025scaling} report that coordination helps less once the single agent
is strong, a capability moderator rather than an item-difficulty one, and
\citet{yang2026dualcontrol} test that rule under a pre-registered protocol on an
agentic benchmark. Prefill and decode differ in energy per
token~\citep{krupp2026context,wu2026prefilldecode}, and small-model agent
deployments report energy per token~\citep{wang2026rethinkingscale}; we apply a
measured per-token split to the workflow verdict.

\section{Experimental setup}
\label{sec:setup}

\begin{figure}[t]\centering
\includegraphics{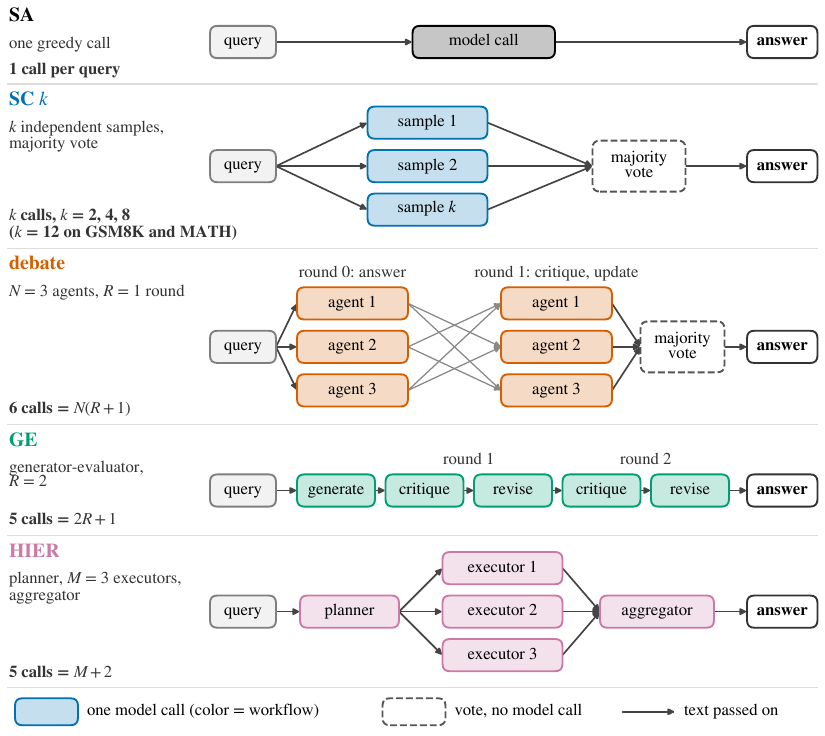}
\caption{The five workflows as implemented: colored boxes are model calls,
dashed boxes majority votes (no model call), arrows the text passed between calls.
In round 1 each debate agent sees the other agents' round-0 solutions; HIER
executors see only the problem and the plan, and a greedy aggregator composes the
answer.}
\label{fig:workflows}
\end{figure}

\paragraph{Workflows.} All agents in a configuration are the same model, so the
measured effect is the workflow (Figure~\ref{fig:workflows}). \textbf{SA}: one
greedy call. \textbf{SC} $k$: $k$ calls at temperature $T{=}0.7$ and a majority
vote ($k\in\{2,4,8,12\}$; $k{=}12$ was added after the first results were seen,
to give the costliest coordination workflows a sampling comparator of similar
cost). \textbf{debate} ($N{=}3$, $R{=}1$): three independent
answers (round~0), then each agent revises after seeing the others' answers, and
the round-1 answers are voted (6 calls). \textbf{GE} ($R{=}2$): a draft, then
two rounds of critique and unconditional revision (5 calls). \textbf{HIER}
($M{=}3$): a planner, three executors that each see the problem and the plan,
and a greedy aggregator (5 calls). Table~\ref{tab:protocols} maps each workflow
to its calls, what each call receives, and which variant the main text reports;
the swept and repaired variants of the original 80-item GSM8K run are in
Section~\ref{sec:sweeps}. Votes drop unparseable answers
and compare answers as strings; among tied answers the first one seen in sample
order wins. For SC $k{=}2$ with two different answers this is sample~0, so SC
$k{=}2$ is in effect one sampled answer, which is why it can score below the
greedy call (\RrGsmSctwoAcc{} vs \RrGsmSaAcc\% on GSM8K).

\begin{table}[t]\centering\footnotesize
\caption{Protocol map. Calls: model calls per item. Receives: the text a call is
given (task prompt: the question with the task's answer instructions; question:
the raw question). The headline results use the configurations of the fourth
column; the others appear in Section~\ref{sec:sweeps}, Table~\ref{tab:hard} or
the appendix.}
\label{tab:protocols}
\setlength{\tabcolsep}{3pt}
\begin{tabular*}{\linewidth}{@{\extracolsep{\fill}}l c >{\raggedright\arraybackslash}p{0.4\linewidth} >{\raggedright\arraybackslash}p{0.15\linewidth} >{\raggedright\arraybackslash}p{0.2\linewidth}@{}}
\toprule
Workflow & Calls & Receives (what is resent) & Headline & Also reported \\
\midrule
SA & 1 & task prompt; greedy & SA & -- \\
SC $k$ & $k$ & task prompt, $k$ independent samples; nothing resent; majority vote & $k{=}2,4,8$ ($12$ on MATH) & $k{=}12$ on GSM8K \\
debate & 6 & round 0: task prompt; round 1: task prompt with the other two agents' round-0 solutions; vote over round 1 & $N{=}3$, $R{=}1$ & $N{=}2$; $R{=}2$; Du et al.\ debate (also Table~\ref{tab:hard}) \\
GE & 5 & critic: question and current solution; reviser: task prompt, solution and critique; two rounds & $R{=}2$ & $R{=}1$; gated GES \\
HIER & 5 & planner: question; three executors: question and plan; greedy aggregator: task prompt and the three executor results & repaired answer line (HIERFIX) & original line; $M{=}2$; chained HIERC \\
\bottomrule
\end{tabular*}
\par\smallskip\raggedright\footnotesize HIERFIX exists because the original
aggregator prompt ended with the template ``The answer is N.'', which the model
sometimes copied without a number (\RrNoAnsGsmOrig\% of GSM8K records had no
answer); one rule, fixed before the reruns, defines N in that line
(Section~\ref{par:hier}).
\end{table}

\paragraph{Prompts.} The task prompt is identical for SA, every SC sample, debate
round~0 and the GE draft, and is the prefix of the debate revision, GE reviser
and HIER aggregator prompts; the GE critic and the HIER planner and executors
receive the raw question. No system prompt is set. Task prompts are in
\texttt{harness/tasks.py} and workflow prompts in \texttt{harness/topologies.py}.

\paragraph{Implementation choices.} The workflows are our own implementations of
standard patterns, not tuned production frameworks. The prompts were written once
and not tuned; no system prompt is set; every call except SA and the HIER
aggregator uses $T{=}0.7$, which was not tuned for any task; GE revises after
every critique, whether or not the critic found an error; and HIER executors see
only the problem and the plan. The GSM8K sweeps and the three repaired variants
address the unconditional revision, the isolated executors and the single debate
round; none was detectably more accurate than a cheaper sampling configuration
(Section~\ref{sec:sweeps}). The published debate of
\citet{du2023debate} is in Appendix~\ref{app:extra}; HIER is reported with its
aggregator line repaired (next paragraph).

\paragraph{HIER aggregator line.}\label{par:hier} HIER's last call is a greedy
aggregator. As first run, its prompt on GSM8K ended ``End with exactly one line:
`The answer is N.'\,'' (on the multiple-choice tasks, X), and it sometimes
returned that template line with no answer, which is scored wrong
(\RrNoAnsGsmOrig\% of records in the \RrNGsm-item GSM8K run;
Appendices~\ref{app:hierorig} and~\ref{app:audit}). Every HIER result in the main text is the repaired
HIER (HIERFIX in \texttt{protocols/REV3\_RERUN\_PROTOCOL.md}): the line gains
``with N replaced by'' the definition that the task's own prompt gives for N or
X, by one rule fixed before the reruns. On MATH and HumanEval the aggregator
prompt has no placeholder, so the repaired and the original HIER are the same
prompt and the MATH records are reused. The original HIER is reported beside
the repaired one in Appendix~\ref{app:hierorig}; tables of the original runs
mark it \hiermark.

\paragraph{Tasks.} Five tasks, each scored deterministically without an LLM judge,
whose pairwise verdicts flip in 13.6\% of repeated identical trials on
average~\citep{yagubyan2026coinflip}:
GSM8K~\citep{cobbe2021gsm8k} (the first \RrNGsm{} test items in the harness
order, exact numeric match),
MMLU~\citep{hendrycks2021mmlu} ($n{=}80$, 14 subjects, exact letter match), MATH
levels 1 to 3~\citep{hendrycks2021math} (all \MeN{} items of those levels in
MATH-500, normalized answer match), the engineering category of
MMLU-Pro~\citep{wang2024mmlupro} ($n{=}\nItemsProEng$, sampled once with a fixed
seed, up to ten options, chance accuracy $\chanceProEng\%$), and
HumanEval~\citep{chen2021humaneval} (all $\nItemsCode$ problems, scored by
running the hidden unit tests in a network-isolated container). The four
closed-form tasks have a votable answer; on HumanEval SC and debate vote over
exact programs after syntax-tree normalization (Appendix~\ref{sec:code}). The
80-item GSM8K matrix, the MMLU matrix and a 60-item MATH matrix were the
original exploratory run (Appendix~\ref{app:orig}); the MMLU matrix also supplies
every MMLU cell of Table~\ref{tab:crosstask} except HIER.

\paragraph{Models and hardware.} Qwen2.5-3B-Instruct~\citep{qwen2025}, 4-bit,
served by Ollama. The original 80-item GSM8K matrix, MMLU and the 60-item MATH
run ran on an Apple M4 laptop with 16\,GB of memory (Ollama 0.30.10). The
\RrNGsm-item and 200-item GSM8K runs, the \MeN-item MATH run, the engineering
task and HumanEval ran on a desktop RTX~4060 GPU with 8\,GB (Ollama 0.40.1, with
flash attention and an 8-bit key-value cache), with the same model digest. The
\RrNGsm-item GSM8K run (after its first 100 items), the repaired HIER on every
task and the HumanEval rerun used a server with six parallel request slots; the
MMLU and engineering comparators of the repaired HIER ran earlier, on the M4 and
on a one-slot server. The 200-item run (SA, SC $k{=}8$ and debate) was added
after the 80-item results were seen, to narrow the intervals of those
comparisons. Probes use Qwen2.5-7B, Llama-3.2-3B, Gemma-2-2B and Llama-3.3-70B
(Appendix~\ref{supp:robust}). Context windows and key-value cache settings per
run are in Appendix~\ref{app:overview}.

\paragraph{Generation caps and seeds.} The cap is 640 tokens on GSM8K and MMLU,
and 1{,}024 tokens on MATH levels 1 to 3, MMLU-Pro engineering and HumanEval
(2{,}048 on MATH levels 4 to 5, Section~\ref{sec:hard}). On MMLU-Pro engineering
a single-call pilot at 640 reached the cap on $\truncPilotProEng\%$ of calls, so
by a rule fixed before the run every configuration ran at 1{,}024. SA uses one seed;
the matrices and the HumanEval rerun use two seeds per stochastic configuration,
the \RrNGsm-item GSM8K run, the \MeN-item MATH run and the runs of Appendices~\ref{app:audit} and~\ref{app:extra} and
Section~\ref{sec:hard} use three. Cap and seed choices made after seeing results
are listed in Appendix~\ref{app:posthoc}.

\paragraph{Cost.} Each call logs the input and output token counts reported by
the runtime. Total tokens and output tokens per query are co-primary. Total
tokens are what an API bills without caching; output tokens are what generation
time and measured energy follow on this hardware, and the cost that prefix
caching or message compression would approach. The tables of
Section~\ref{sec:results} and Appendix~\ref{supp:extra} use total tokens;
Table~\ref{tab:costverdict} gives every verdict under both units and under
price-weighted tokens, and under energy modeled from the first HumanEval run's
measurement; the original run's verdicts under wall-clock time and, on
HumanEval, under measured GPU energy are in Table~\ref{tab:orig-dom}
(Section~\ref{sec:cost} and Appendix~\ref{sec:code-orig}). Energy was measured
in that first HumanEval run and, as a check of the model, on \MgN{} GSM8K items
(Section~\ref{sec:cost}); every other energy figure is modeled. Token counts
describe model-call volume within one model; they are not FLOPs and are not
comparable across tokenizers.

\paragraph{Statistics.} We average correctness and cost over seeds within an
item and report item means with 95\% item-bootstrap intervals (10{,}000
resamples). In tables, accuracy intervals are printed to whole points, and
differences and their intervals to one decimal. Differences use a seed-aware hierarchical paired bootstrap (items,
then seeds within item; 10{,}000 replicates, seed~0). Several analyses were
fixed in written protocols before their data were seen (Section~\ref{sec:hard}
and Appendices~\ref{sec:identity}, \ref{sec:code} and~\ref{app:extra}). The
rerun protocol (\texttt{protocols/REV3\_RERUN\_PROTOCOL.md}, committed before
any rerun record existed) fixes a confirmatory family of five tests, Holm-adjusted
over the five: HIER minus its cost-fixed SC comparator on GSM8K (C1); debate, GE
and HIER minus theirs on HumanEval (C2 to C4); and debate's difficulty
interaction with equal token caps (C5), which needs a run of MATH levels 1 to 3
at the 2{,}048 cap\ifRrRfive. The five are reported with unadjusted and
Holm-adjusted $p$ in Table~\ref{tab:confirm}; that protocol makes them the
single primary family of this paper. The earlier MATH levels 4 to 5 protocol
(\texttt{protocols/HARD\_MATH\_PROTOCOL.md}) named two analyses primary: each of
the three coordination workflows against its cost-matched SC configuration with
Holm correction over the three, and a difficulty interaction for debate whose
strata differ in token cap. That protocol was committed before any SC or
coordination accuracy of its run was computed; here both analyses are outside the
primary Holm family, and we print the unadjusted $p$ and, where it differs, the
Holm value that protocol specifies.\fi{} Each cost-fixed comparator is the SC configuration with
the largest $k$ whose mean total tokens do not exceed the workflow's.
Every other test is exploratory and is reported with unadjusted 95\% intervals
and unadjusted $p$ values, including the further comparisons the protocols list
(gain bounds, comparisons with the single call, output-token comparators, the
secondary interactions, the equal-cap comparisons on levels 1 to 3) and the
families of the other protocols. An item-level paired
bootstrap is secondary and labeled where used. Verdicts and price comparisons use
the two procedures defined in the box below, which the release provides as
functions (\texttt{soc/dominance.py}).

\smallskip\noindent\fbox{\begin{minipage}{\dimexpr\linewidth-2\fboxsep-2\fboxrule\relax}
\small\textbf{Cost-matched dominance test.} For a coordination workflow and a cost
unit (total tokens unless stated), take every sampling configuration (SA or SC
$k$) of lower mean cost and the 95\% hierarchical interval of its accuracy
advantage over the workflow. The workflow is \emph{robustly dominated} (R) if one
of these intervals lies above zero; \emph{not dominated} (N) if there is no
cheaper configuration or every interval lies below zero; and \emph{cheaper,
accuracy not distinguishable} (C) otherwise.\\[0.3em]
\textbf{Break-even price ratio.} With price-weighted cost input $+\,r\times$ output
tokens per query, the break-even price ratio of configuration $A$ against $B$ is
$r^{*}=(\mathrm{in}_B-\mathrm{in}_A)/(\mathrm{out}_A-\mathrm{out}_B)$. When $A$
reads fewer input tokens but generates more output tokens than $B$, $A$ is
cheaper if and only if the output:input price ratio is below $r^{*}$; when $A$
reads fewer and generates no more, it is cheaper at every ratio.
\end{minipage}}\smallskip

\noindent R needs one cheaper comparator whose interval excludes zero, while N needs
every cheaper comparator to be detectably less accurate, so the test leans toward
finding domination. A symmetric summary is the share of seed-aware resamples in which a
configuration is on the point-estimate frontier, which we report for GSM8K.
Under total tokens the number of cheaper sampling comparators is
\RrNCmpSentence. Debate costs \RrGsmDebTok{} tokens per query in the
\RrNGsm-item GSM8K run, 4{,}873 in the 80-item matrix and 4{,}866 in the
200-item run; we quote each with its $n$.

\section{Results on GSM8K, MATH and MMLU}
\label{sec:results}

\begin{figure}[t]
  \centering
  \includegraphics{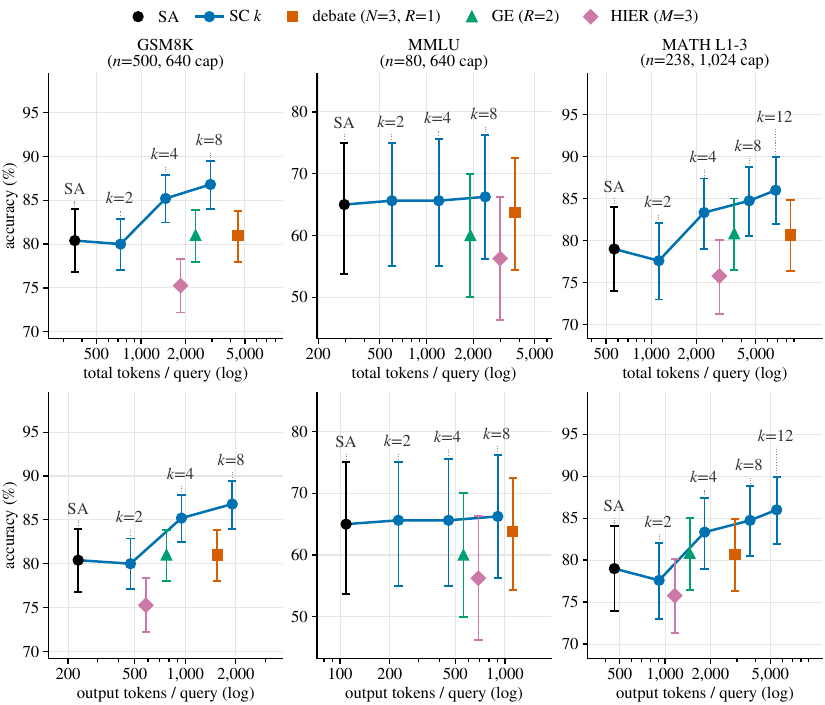}
  \caption{Accuracy against total tokens (top) and output tokens (bottom) per
  query, log scale, on the runs of Table~\ref{tab:crosstask} (MMLU-Pro engineering
  and HumanEval: Figure~\ref{fig:frontier-extra}). The line joins SA and the SC
  points (labels give $k$); error bars are 95\% item-bootstrap intervals. They
  overlap even where the paired differences of Table~\ref{tab:domination} exclude
  zero, because both configurations are scored on the same items. A workflow
  marker that would sit on another interval is shifted sideways by at most 7~pt,
  keeping the order along the axis (mean total tokens: Table~\ref{tab:crosstask}).}
  \label{fig:frontier}
\end{figure}

\begin{table}[t]\centering\footnotesize
\caption{Accuracy (\%, 95\% item-bootstrap interval) and mean total tokens per
query of every headline configuration, with $n$ items, seeds and token cap per
task (runs: Section~\ref{sec:results}). HIER is the repaired HIER.
$^\dagger$Different run: the HIER rerun against sampling from an earlier run.}
\label{tab:crosstask}
\setlength{\tabcolsep}{2.2pt}
\begin{tabular}{@{}l rr rr rr rr rr@{}}
\toprule
& \multicolumn{2}{c}{GSM8K} & \multicolumn{2}{c}{MMLU} & \multicolumn{2}{c}{MATH L1-3} & \multicolumn{2}{c}{MMLU-Pro eng.} & \multicolumn{2}{c}{HumanEval} \\
& \multicolumn{2}{c}{\scriptsize $n{=}\RrNGsm$, 3 seeds, 640} & \multicolumn{2}{c}{\scriptsize $n{=}80$, 2 seeds, 640} & \multicolumn{2}{c}{\scriptsize $n{=}\MeN$, 3 seeds, 1{,}024} & \multicolumn{2}{c}{\scriptsize $n{=}150$, 2 seeds, 1{,}024} & \multicolumn{2}{c}{\scriptsize $n{=}164$, 2 seeds, 1{,}024} \\
\cmidrule(lr){2-3}\cmidrule(lr){4-5}\cmidrule(lr){6-7}\cmidrule(lr){8-9}\cmidrule(lr){10-11}
Config & Acc. & Tok. & Acc. & Tok. & Acc. & Tok. & Acc. & Tok. & Acc. & Tok. \\
\midrule
%
SA & 80.4 {\footnotesize[77,84]} & 358 & 65.0 {\footnotesize[54,75]} & 295 & 79.0 {\footnotesize[74,84]} & 566 & 26.7 {\footnotesize[20,34]} & 832 & 67.7 {\footnotesize[60,74]} & 476 \\
SC $k{=}2$ & 80.0 {\footnotesize[77,83]} & 727 & 65.6 {\footnotesize[55,75]} & 598 & 77.6 {\footnotesize[73,82]} & 1{,}125 & 28.7 {\footnotesize[23,34]} & 1{,}679 & 66.5 {\footnotesize[60,73]} & 957 \\
SC $k{=}4$ & 85.2 {\footnotesize[82,88]} & 1{,}461 & 65.6 {\footnotesize[55,76]} & 1{,}199 & 83.3 {\footnotesize[79,87]} & 2{,}257 & 30.7 {\footnotesize[24,37]} & 3{,}269 & 67.4 {\footnotesize[61,74]} & 1{,}918 \\
SC $k{=}8$ & 86.8 {\footnotesize[84,89]} & 2{,}930 & 66.2 {\footnotesize[56,76]} & 2{,}394 & 84.7 {\footnotesize[81,89]} & 4{,}518 & 34.3 {\footnotesize[28,41]} & 6{,}592 & 67.4 {\footnotesize[61,74]} & 3{,}853 \\
SC $k{=}12$ & -- & -- & -- & -- & 86.0 {\footnotesize[82,90]} & 6{,}789 & -- & -- & -- & -- \\
\midrule
debate & 81.0 {\footnotesize[78,84]} & 4{,}489 & 63.7 {\footnotesize[54,72]} & 3{,}189 & 80.7 {\footnotesize[76,85]} & 6{,}922 & 25.7 {\footnotesize[20,32]} & 7{,}909 & 60.7 {\footnotesize[54,67]} & 6{,}023 \\
GE & 81.0 {\footnotesize[78,84]} & 2{,}661 & 60.0 {\footnotesize[50,70]} & 2{,}075 & 80.8 {\footnotesize[76,85]} & 4{,}474 & 29.7 {\footnotesize[24,36]} & 5{,}314 & 67.1 {\footnotesize[61,73]} & 3{,}203 \\
HIER & 75.3$^\dagger$ {\footnotesize[72,78]} & 1{,}878 & 56.2$^\dagger$ {\footnotesize[46,66]} & 2{,}469 & 75.8 {\footnotesize[71,80]} & 3{,}515 & 30.3$^\dagger$ {\footnotesize[24,37]} & 6{,}067 & 62.8 {\footnotesize[56,69]} & 4{,}393 \\%

\bottomrule
\end{tabular}
\end{table}

Figure~\ref{fig:frontier} and Table~\ref{tab:crosstask} give accuracy and cost
for every headline configuration (Table~\ref{tab:overview} lists the runs). GSM8K
is the first \RrNGsm{} items, three seeds, on the RTX~4060, with SC $k{=}2,4$ the
first $k$ samples of each SC $k{=}8$ record; MATH levels 1 to 3 is all \MeN{}
items, three seeds, with SC $k{=}2,4,8$ the first $k$ samples of each SC $k{=}12$
record; MMLU and MMLU-Pro engineering are the matrix runs; HumanEval is the rerun,
scored with the entry-block extractor (both extractors: Table~\ref{tab:extra-acc}b).
On GSM8K, MMLU and MMLU-Pro engineering the repaired HIER is a later rerun, so
its comparison with sampling crosses runs (marked $\dagger$; GSM8K: same GPU and
items; MMLU: the July matrix on the M4; MMLU-Pro engineering: the matrix on a
one-slot server; Table~\ref{tab:withinrun} repeats these comparisons within one
run). Subscripts give the number of items (GSM8K$_{500}$,
GSM8K$_{200}$, MATH$_{238}$, MATH$_{60}$). On every task each coordination point lies
below the sampling curve on point estimates; on MMLU, MMLU-Pro engineering and
HumanEval the intervals overlap widely.

\paragraph{Frontier membership on GSM8K.} Over 10{,}000 seed-aware resamples of
the \RrMemNConfigs{} GSM8K configurations of the \RrNGsm-item run (SA, SC
$k{=}2,4,8$, debate, GE, HIER), SA and SC $k{=}4$ are non-dominated in
\RrMemSa\% of resamples and SC $k{=}8$ in \RrMemSceight\%, against
\RrMemBestCoord\% for every coordination workflow (also with the original HIER
added). In the original 80-item run, with the swept configurations, the shares
were \RthMemSa\%, \RthMemSceight\% and \RthMemScfour\% for SA, SC $k{=}8$ and SC
$k{=}4$, against \RthMemBestCoord\% for the best coordination configuration (a
swept GE; Section~\ref{sec:sweeps}).

\paragraph{Accuracy at higher cost.} SC $k{=}8$ is \RrAGsmSceightMinusSa{}
points above the greedy call on GSM8K (\RrGsmSceightAcc{} vs \RrGsmSaAcc\%;
hierarchical interval \RrIGsmSceightMinusSa) and \MeDSceightMinusSa{} points on
MATH levels 1 to 3 (\MeSceightAcc{} vs \MeSaAcc\%; \MeISceightMinusSa). On GSM8K
it is more accurate than debate, GE and HIER by \RrDGsmSceightMinusDeb,
\RrDGsmSceightMinusGe{} and \RrDGsmSceightMinusHier{} points (hierarchical
bootstrap; \RrIGsmSceightMinusDeb, \RrIGsmSceightMinusGe,
\RrIGsmSceightMinusHier; unadjusted \RrPGsmSceightMinusDeb, \RrPGsmSceightMinusGe,
\RrPGsmSceightMinusHier). On MATH levels 1 to 3 the gaps are \MeDSceightMinusDeb{}
(\MeISceightMinusDeb, \MePSceightMinusDeb), \MeDSceightMinusGe{}
(\MeISceightMinusGe, \MePSceightMinusGe) and \MeDSceightMinusHier{}
(\MeISceightMinusHier, \MePSceightMinusHier); every interval excludes zero.
One-sided 95\% bounds (unadjusted) on the gain of debate, GE and HIER over SC
$k{=}8$ are \RrUGsmSceightMinusDeb, \RrUGsmSceightMinusGe{} and
\RrUGsmSceightMinusHier{} points on GSM8K and \RthEasyUpDeb, \RthEasyUpGe{} and
\RthEasyUpHier{} on MATH.
Debate and GE are not detectably different from the single call there (SA minus
debate \MeDSaMinusDeb, \MeISaMinusDeb; SA minus GE \MeDSaMinusGe,
\MeISaMinusGe), and HIER is below it on point estimates (SA minus HIER
\MeDSaMinusHier, \MeISaMinusHier). The original 80-item GSM8K run gave SC
$k{=}8$ minus debate, GE and the original HIER gaps of $+8.1$, $+6.2$ and
$+17.5$, and the 60-item MATH run $+7.5$, $+9.2$ and $+13.3$
(Appendix~\ref{app:orig}).

\begin{table}[t]\centering\small
\caption{Cost-matched dominance test under total tokens. $\Delta$Acc: sampling
minus coordination accuracy (points, 95\% hierarchical interval, unadjusted);
$\Delta$Tok: total tokens per query (item-bootstrap interval). Rows: the cheapest
robust dominator, and SC $k{=}8$ where it is cheaper (otherwise the costliest
cheaper configuration). V: R robustly dominated, C cheaper with accuracy not
distinguishable, N not dominated; $^\dagger$token interval contains zero.}
\label{tab:domination}
\setlength{\tabcolsep}{5pt}
\begin{tabular}{lllllc}
\toprule
Task & Coord. & vs & $\Delta$Acc & $\Delta$Tok & V \\
\midrule
%
GSM8K$_{500}$ & debate & SC $k{=}4$ & $+4.2$ {\footnotesize$[+2.1,+6.2]$} & $-3{,}028$ {\footnotesize$[-3{,}086,-2{,}969]$} & R \\
 &  & SC $k{=}8$ & $+5.8$ {\footnotesize$[+3.8,+7.9]$} & $-1{,}559$ {\footnotesize$[-1{,}596,-1{,}523]$} & R \\
 & GE & SC $k{=}4$ & $+4.2$ {\footnotesize$[+2.2,+6.2]$} & $-1{,}200$ {\footnotesize$[-1{,}245,-1{,}155]$} & R \\
 & HIER & SA & $+5.1$ {\footnotesize$[+2.3,+8.1]$} & $-1{,}520$ {\footnotesize$[-1{,}556,-1{,}485]$} & R \\%

\midrule
%
GSM8K$_{200}$ & debate & SC $k{=}8$ & $+4.5$ {\footnotesize$[+0.8,+8.5]$} & $-1{,}641$ {\footnotesize$[-1{,}703,-1{,}583]$} & R \\
 &  & SA & $-5.5$ {\footnotesize$[-10.8,-0.5]$} & $-4{,}465$ {\footnotesize$[-4{,}597,-4{,}336]$} & N \\%

\midrule
%
MATH$_{238}$ & debate & SC $k{=}8$ & $+4.1$ {\footnotesize$[+1.0,+7.3]$} & $-2{,}404$ {\footnotesize$[-2{,}507,-2{,}305]$} & R \\
 & GE & SC $k{=}4$ & $+2.5$ {\footnotesize$[-0.7,+5.7]$} & $-2{,}217$ {\footnotesize$[-2{,}358,-2{,}078]$} & C \\
 & HIER & SC $k{=}4$ & $+7.6$ {\footnotesize$[+4.1,+11.2]$} & $-1{,}258$ {\footnotesize$[-1{,}414,-1{,}109]$} & R \\%

\bottomrule
\end{tabular}
\end{table}

\paragraph{Cost-matched dominance test.} Table~\ref{tab:domination} lists, for
each coordination workflow, the cheaper sampling configurations with the accuracy
difference and the token difference. On GSM8K (\RrNGsm{} items), debate is
robustly dominated by SC $k{=}4$, which costs \RrDtGsmScfourMinusDeb{} fewer
tokens per query and is \RrAGsmScfourMinusDeb{} points more accurate, and by SC
$k{=}8$ (\RrDGsmSceightMinusDeb, \RrDtGsmSceightMinusDeb{} fewer tokens). The
single call is cheaper still, but its accuracy is not distinguishable from
debate's (\RrDGsmSaMinusDeb, \RrIGsmSaMinusDeb). GE is robustly dominated by SC
$k{=}4$ (\RrDGsmScfourMinusGe, \RrDtGsmScfourMinusGe{} fewer tokens) and HIER by
the single call (\RrDGsmSaMinusHier, \RrDtGsmSaMinusHier{} fewer tokens). In
the original 80-item run the same three verdicts were R, with SC $k{=}8$ and the
single call as dominators (Appendix~\ref{app:orig}). The 200-item run confirms
the SC $k{=}8$ verdict ($+4.5$, $[+0.8,+8.5]$, 1{,}641 fewer tokens), and there
debate is 5.5 points more accurate than the single call ($[+0.5,+10.8]$), so
debate is not dominated by the single call. Inside that run, on the 80 matrix
items alone, SC $k{=}8$ minus debate is $+3.1$ ($[-3.1,+10.0]$), so part of the
80-item gap is run-to-run variation. On MATH levels 1 to 3 (\MeN{} items)
debate is robustly dominated by SC $k{=}8$, which is cheaper (\MeSceightTok{}
against \MeDebTok{} tokens per query), and HIER by SC $k{=}4$, while GE is
matched within noise by the cheaper SC $k{=}4$ (\MeDScfourMinusGe,
\MeIScfourMinusGe; Table~\ref{tab:domination}).
The verdicts of the original 80-item GSM8K and 60-item MATH runs are in
Appendix~\ref{app:orig}.

In the 200-item run the accuracies are 86.0\% for SC $k{=}8$ (item-bootstrap
interval $[81.2,90.0]$), 81.5\% for debate ($[76.5,86.0]$) and 76.0\% for the
single call ($[70.0,81.5]$), at 3{,}224, 4{,}866 and 401 tokens per query.

\paragraph{Knowledge sample.} On the 80-item MMLU sample no difference is
detectable: every interval in Table~\ref{tab:crosstask} is about 20 points
wide, every SC $k{=}8$ versus coordination gap has unadjusted
$p\ge\RrPMmluMin$ (HIER: \RrDMmluSceightMinusHier, \RrIMmluSceightMinusHier),
and each coordination workflow is matched within noise by a cheaper sampling
configuration. SC $k{=}8$ is $\evMmluScSa$ points above the single call
($[\evMmluScSaLo,\evMmluScSaHi]$), and the macro average over the 14 subjects
tracks the micro average (SC $k{=}8$: 65.1 vs 66.2\%; SA: 63.9 vs 65.0\%). The
repaired HIER (\RrMmluHierAcc\%) and its comparators ran on different machines
and months (Appendix~\ref{app:hierorig}).

\subsection{Sweeps, repairs and returns to sampling on GSM8K}
\label{sec:sweeps}

\begin{figure}[t]\centering
\includegraphics{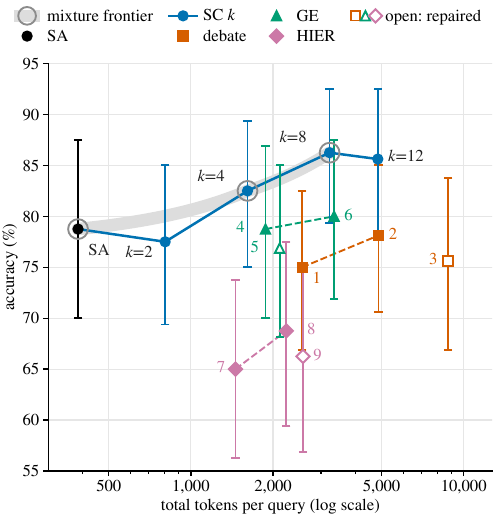}
\caption{GSM8K, original run ($n{=}80$, two seeds; HIER unrepaired): accuracy
(95\% item-bootstrap intervals) against total tokens of all fourteen logged
configurations. The solid line joins SA and SC (labels give $k$), numbers mark the
coordination configurations (\GsmParetoKey), dashed lines join the two settings
of each swept workflow, and open markers are the repaired variants. Grey band: the
upper concave hull, which a randomized mix of configurations can reach.}
\label{fig:gsm8k}
\end{figure}

\begin{table}[t]\centering\small
\caption{Cost-matched dominance test of the swept and repaired GSM8K workflows of
the original run ($n{=}80$, two seeds), each against its strongest cheaper
sampling comparator (columns and V as in Table~\ref{tab:domination}). R$^{i}$:
only the item-level interval excludes zero. \hiernote}
\label{tab:robust}
\setlength{\tabcolsep}{5pt}
\begin{tabular}{lrrllrl}
\toprule
Workflow & Acc. & Tok. & vs & $\Delta$Acc & $\Delta$Tok & V \\
\midrule
%
\multicolumn{7}{l}{\emph{Swept}} \\
debate $N{=}2$ & 75.0 & 2{,}557 & SC $k{=}4$ & $+7.5$ {\footnotesize$[+0.0,+15.6]$} & $-945$ & R$^{i}$ \\
GE $R{=}1$ & 78.8 & 1{,}877 & SC $k{=}4$ & $+3.8$ {\footnotesize$[-1.9,+9.4]$} & $-265$ & C \\
HIER\hiermark{} $M{=}2$ & 65.0 & 1{,}457 & SA & $+13.8$ {\footnotesize$[+4.4,+23.1]$} & $-1{,}072$ & R \\
\multicolumn{7}{l}{\emph{Repaired}} \\
gated GE & 76.9 & 2{,}116 & SC $k{=}4$ & $+5.6$ {\footnotesize$[+0.0,+11.2]$} & $-503$ & R$^{i}$ \\
chained HIER & 66.2 & 2{,}577 & SA & $+12.5$ {\footnotesize$[+4.4,+21.2]$} & $-2{,}191$ & R \\
debate $R{=}2$ & 75.6 & 8{,}759 & SC $k{=}8$ & $+10.6$ {\footnotesize$[+3.8,+18.1]$} & $-5{,}534$ & R \\%

\bottomrule
\end{tabular}
\end{table}

Figure~\ref{fig:gsm8k} shows every configuration of the original 80-item GSM8K
run and Table~\ref{tab:robust} the verdicts for the swept and repaired
workflows. They
are robustly dominated (four of six), dominated under the item-level bootstrap
only (two), or matched within noise by a cheaper sampling configuration (GE
$R{=}1$). The gated GE is 37\% cheaper than GE $R{=}2$ because many items stop
after one accepted critique. Chaining the HIER executors and adding a second
debate round (which almost doubles debate's cost) both left accuracy
below the unrepaired workflow's (point estimates, no interval computed for these
two comparisons; Table~\ref{tab:orig} and Table~\ref{tab:robust}).

Returns to sampling diminish. In that run SC $k{=}12$ (85.6\% at 4{,}844
tokens) is not
distinguishable from SC $k{=}8$ ($\evGsmSctwSc$ points,
$[\evGsmSctwScLo,\evGsmSctwScHi]$) and costs 1{,}620 more tokens per query, so
it is off the point-estimate frontier.

\subsection{Where the loss comes from}
\label{sec:loss}

\begin{table}[t]\centering\small
\caption{Initial against final answer on the \flowN{} GSM8K items of a separate
trace run (Qwen2.5-3B, seed 1; final accuracy \flowDebFinalPct\% for debate and
\flowGeFinalPct\% for GE, against \accDebate\% and \accGe\% in the matrix run of
Table~\ref{tab:orig}). Debate: round-0 majority against the vote after
discussion; GE: first draft against the final answer, counted per item. The
off-diagonal cells are the corrupted (right to wrong) and fixed (wrong to right)
items.}
\label{tab:flow}
\setlength{\tabcolsep}{5pt}
\begin{tabular}{l rrr rrr}
\toprule
& \multicolumn{3}{c}{debate} & \multicolumn{3}{c}{GE} \\
\cmidrule(lr){2-4}\cmidrule(lr){5-7}
& Finally right & Finally wrong & Total & Finally right & Finally wrong & Total \\
\midrule
%
Initially right & 57 & 8 & 65 & 61 & 4 & 65 \\
Initially wrong & 5 & 10 & 15 & 1 & 14 & 15 \\
\midrule
Total & 62 & 18 & 80 & 62 & 18 & 80 \\%

\bottomrule
\end{tabular}
\end{table}

A separate run of debate and GE on the 80 GSM8K items logged each item's initial
and final answer (Table~\ref{tab:flow}). With round-0 accuracy 81.2\%, debate
fixes 5 of 15 initially wrong items (33\%) and corrupts 8 of 65 initially correct
ones (12\%): its error signal favors wrong answers, but there are four times as
many correct answers to break. The three agents went from disagreement at round~0 to agreement after the discussion on 16 of the 80 items. The GE critic is close to
non-discriminating: it flags errors in 58\% of wrong solutions and in 43\% of
correct ones, and unconditional revision fixes 1 of 31 wrong-solution
opportunities while corrupting 4 of 129 correct ones, counted over both rounds.
For any step that flips answers, with base accuracy $a$ and flip rates
$p_{\mathrm{fix}}$ and $p_{\mathrm{cor}}$, the change in accuracy is
$(1-a)\,p_{\mathrm{fix}} - a\,p_{\mathrm{cor}}$, so a step whose error signal is
near chance loses accuracy when $a>\tfrac12$. Appendix~\ref{sec:mechanism} gives
the flip accounting on every task and the held-out test of this identity as a
decision rule: only the base-accuracy screen was supported, and only in one
direction.

\section{Cost models}
\label{sec:cost}

\begin{table}[t]\centering\small
\caption{Verdict of the cost-matched dominance test for each workflow under each
cost model, on the runs of Table~\ref{tab:crosstask} (R robustly dominated, with
the cheapest robust dominator; C cheaper sampling with accuracy not
distinguishable; N not dominated; unadjusted hierarchical intervals). Price: input
$+\,r\times$ output tokens, one cell when the verdict is the same for $r{=}2$ to
$5$. Modeled energy comes from the first HumanEval run's per-token fit and is not a
measurement.}
\label{tab:costverdict}
\setlength{\tabcolsep}{5pt}
\begin{tabular}{llllll}
\toprule
Task & Coord. & Total tok. & Output tok. & Price $r{=}2$ to $5$ & Modeled energy \\
\midrule
%
GSM8K$_{500}$ & debate & R {\scriptsize SC $k{=}4$} & R {\scriptsize SC $k{=}4$} & R {\scriptsize SC $k{=}4$} & R {\scriptsize SC $k{=}4$} \\
 & GE & R {\scriptsize SC $k{=}4$} & C & R {\scriptsize SC $k{=}4$} & C \\
 & HIER & R {\scriptsize SA} & R {\scriptsize SA} & R {\scriptsize SA} & R {\scriptsize SA} \\
\midrule
MATH$_{238}$ & debate & R {\scriptsize SC $k{=}8$} & C & R {\scriptsize SC $k{=}8$} & C \\
 & GE & C & C & C & C \\
 & HIER & R {\scriptsize SC $k{=}4$} & C & R {\scriptsize SC $k{=}4$} ($r{=}2$ to $4$), C ($r{=}5$) & C \\
\midrule
HumanEval & debate & R {\scriptsize SA} & R {\scriptsize SA} & R {\scriptsize SA} & R {\scriptsize SA} \\
 & GE & C & C & C & C \\
 & HIER & C & C & C & C \\%

\bottomrule
\end{tabular}
\end{table}

On GSM8K (\RrNGsm{} items) the point-estimate frontier over the
\RrMemNConfigs{} configurations is \RrGsmFrontTot{} under total tokens and under
price-weighted tokens with output:input price ratios from 2 to 5, and
\RrGsmFrontOut{} under output tokens only: GE generates fewer output tokens than
SC $k{=}4$ (\RrGsmGeOut{} vs \RrGsmScfourOut) at a point accuracy above the
single call's (\RrGsmGeAcc{} vs \RrGsmSaAcc\%; SA minus GE \RrDGsmSaMinusGe,
\RrIGsmSaMinusGe). SC $k{=}8$ generates more output tokens than debate
(\RrGsmSceightOut{} vs \RrGsmDebOut) but is \RrAGsmSceightMinusDeb{} points more
accurate; SC $k{=}4$ generates fewer (\RrGsmScfourOut) and is
\RrAGsmScfourMinusDeb{} points more accurate (\RrIGsmScfourMinusDeb), so debate
stays robustly dominated under output tokens. GE is then matched within noise by
the cheaper single call and SC $k{=}2$, and the single call, cheaper in output
tokens than HIER (\RrGsmSaOut{} vs \RrGsmHierOut), still robustly dominates it
(\RrDGsmSaMinusHier, \RrIGsmSaMinusHier). The runs of Table~\ref{tab:costverdict}
served six requests in parallel, so serial time and energy were not measured on
them; the original run's frontier and serial times are in Appendix~\ref{app:orig},
and its verdicts under serial time and measured energy in
Table~\ref{tab:orig-dom}.

\begin{figure}[t]
\centering
\begin{minipage}[t]{0.49\linewidth}\centering
\includegraphics{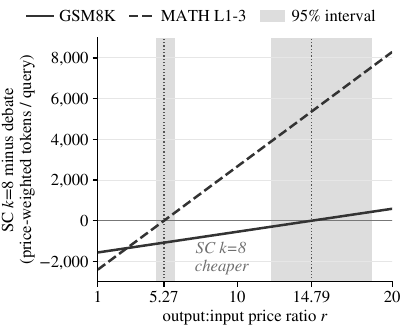}
\caption{SC $k{=}8$ minus debate in price-weighted tokens per query (input
$+\,r\times$ output) against the output:input price ratio $r$ (GSM8K, \RrNGsm{}
items; MATH levels 1 to 3, \MeN{} items). Below zero SC $k{=}8$ is cheaper. Dotted
lines mark the break-even price ratios, grey bands their 95\% bootstrap
intervals.}
\label{fig:crossover}
\end{minipage}\hfill
\begin{minipage}[t]{0.49\linewidth}\centering
\includegraphics{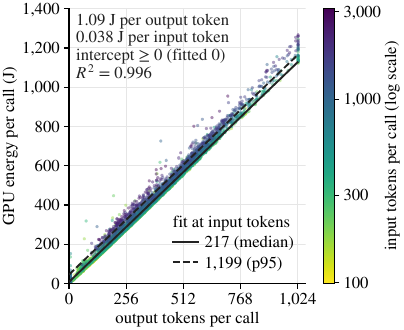}
\caption{GPU energy per call against output tokens per call for all
$\nCallsCode$ calls of the first HumanEval run (RTX~4060, gross board energy),
with the least-squares fit on output and input tokens (intercept constrained to
be non-negative, fitted as zero).}
\label{fig:energy}
\end{minipage}
\end{figure}

\paragraph{Break-even price ratio.} The break-even price ratio of SC $k{=}8$
against debate is \RrCrossGsm{} on GSM8K (\RrNGsm{} items) and \RthCrossMath{} on
MATH levels 1 to 3 (\MeN{} items; Figure~\ref{fig:crossover}): below it SC
$k{=}8$ is cheaper in price-weighted tokens. On the original runs it was
\RthCrossGsm{} (GSM8K, 80 items) and \RthCrossMathSixty{} (MATH, 60 items).
On GSM8K SC $k{=}8$ generates only \RrGsmSceightOut{} output tokens against
\RrGsmDebOut{} for debate, but reads \RrGsmSceightIn{} input tokens against
\RrGsmDebIn, so the break-even price ratio is high. Resampling items, then seeds within
item (10{,}000 replicates), gives 95\% intervals of \RrCrossCIGsm{} on GSM8K and
\RrCrossCIMath{} on MATH. These break-even price ratios concern SC $k{=}8$ only: SC
$k{=}4$ generates fewer output tokens and reads fewer input tokens than debate on
both tasks (in every replicate), so it is cheaper at every price ratio; on GSM8K
it is also \RrAGsmScfourMinusDeb{} points more accurate (\RrIGsmScfourMinusDeb), and
debate is robustly dominated by it under every cost model of
Table~\ref{tab:costverdict}, while on MATH its accuracy is not distinguishable
from debate's (\MeDScfourMinusDeb, \MeIScfourMinusDeb). Debate resends
the other agents' solutions as prompts, so it spends more input tokens and fewer
output tokens than SC $k{=}8$; the more an output token costs relative to an
input token, the smaller its total-token disadvantage.

\begin{table}[tp]\centering\footnotesize
\caption{Verdicts under output tokens (a) and under modeled energy (b), on every
run of Table~\ref{tab:crosstask} and the 200-item GSM8K run (rule of
Table~\ref{tab:domination} with that cost). Out, J: the workflow's output tokens
and modeled joules per query. Cheaper: every sampling configuration of lower
cost, with its cost; Nearest: the costliest of these, with $\Delta$Acc, its
accuracy minus the workflow's (95\% hierarchical interval, unadjusted). V as in
Table~\ref{tab:costverdict}; $^\dagger$the item-bootstrap interval of the energy
difference contains zero.}
\label{tab:outverdict}
\setlength{\tabcolsep}{3.5pt}
\begin{tabular*}{\linewidth}{@{\extracolsep{\fill}}llr>{\raggedright\arraybackslash}p{0.3\linewidth}lll@{}}
\multicolumn{7}{@{}l}{(a) Output tokens} \\
\toprule
Task & Coord. & Out & Cheaper (output tokens) & Nearest & $\Delta$Acc & V \\
\midrule
%
GSM8K$_{500}$ & debate & 1{,}791 & SA~230, SC $k{=}2$~471, SC $k{=}4$~948 & SC $k{=}4$ & $+4.2$ {\footnotesize $[+2.1,+6.2]$} & R {\scriptsize SC $k{=}4$} \\
 & GE & 879 & SA~230, SC $k{=}2$~471 & SC $k{=}2$ & $-1.0$ {\footnotesize $[-3.1,+1.1]$} & C \\
 & HIER & 582 & SA~230, SC $k{=}2$~471 & SC $k{=}2$ & $+4.7$ {\footnotesize $[+2.0,+7.5]$} & R {\scriptsize SA} \\
\midrule
MMLU & debate & 954 & SA~109, SC $k{=}2$~226, SC $k{=}4$~455, SC $k{=}8$~905 & SC $k{=}8$ & $+2.5$ {\footnotesize $[-6.2,+11.2]$} & C \\
 & GE & 514 & SA~109, SC $k{=}2$~226, SC $k{=}4$~455 & SC $k{=}4$ & $+5.6$ {\footnotesize $[-2.5,+14.4]$} & C \\
 & HIER & 690 & SA~109, SC $k{=}2$~226, SC $k{=}4$~455 & SC $k{=}4$ & $+9.4$ {\footnotesize $[-0.6,+19.4]$} & C \\
\midrule
MMLU-Pro eng. & debate & 2{,}731 & SA~460, SC $k{=}2$~935, SC $k{=}4$~1{,}781 & SC $k{=}4$ & $+5.0$ {\footnotesize $[-2.0,+12.0]$} & C \\
 & GE & 1{,}535 & SA~460, SC $k{=}2$~935 & SC $k{=}2$ & $-1.0$ {\footnotesize $[-8.3,+6.3]$} & C \\
 & HIER & 2{,}052 & SA~460, SC $k{=}2$~935, SC $k{=}4$~1{,}781 & SC $k{=}4$ & $+0.3$ {\footnotesize $[-7.3,+8.0]$} & C \\
\midrule
HumanEval & debate & 2{,}387 & SA~281, SC $k{=}2$~566, SC $k{=}4$~1{,}137, SC $k{=}8$~2{,}291 & SC $k{=}8$ & $+6.7$ {\footnotesize $[+0.9,+12.8]$} & R {\scriptsize SA} \\
 & GE & 947 & SA~281, SC $k{=}2$~566 & SC $k{=}2$ & $-0.6$ {\footnotesize $[-5.8,+4.9]$} & C \\
 & HIER & 1{,}712 & SA~281, SC $k{=}2$~566, SC $k{=}4$~1{,}137 & SC $k{=}4$ & $+4.6$ {\footnotesize $[-2.7,+11.9]$} & C \\
\midrule
GSM8K-200 & debate & 1{,}970 & SA~272 & SA & $-5.5$ {\footnotesize $[-10.8,-0.5]$} & N \\
\midrule
MATH$_{238}$ & debate & 3{,}106 & SA~460, SC $k{=}2$~913, SC $k{=}4$~1{,}833 & SC $k{=}4$ & $+2.7$ {\footnotesize $[-0.4,+5.9]$} & C \\
 & GE & 1{,}714 & SA~460, SC $k{=}2$~913 & SC $k{=}2$ & $-3.2$ {\footnotesize $[-6.9,+0.4]$} & C \\
 & HIER & 1{,}421 & SA~460, SC $k{=}2$~913 & SC $k{=}2$ & $+1.8$ {\footnotesize $[-2.2,+5.9]$} & C \\%

\bottomrule
\end{tabular*}

\medskip
\begin{tabular*}{\linewidth}{@{\extracolsep{\fill}}llr>{\raggedright\arraybackslash}p{0.55\linewidth}l@{}}
\multicolumn{5}{@{}l}{(b) Modeled energy} \\
\toprule
Task & Coord. & J & Cheaper (modeled J) & V \\
\midrule
%
GSM8K$_{500}$ & debate & 2{,}059 & SA~256, SC $k{=}2$~524, SC $k{=}4$~1{,}056 & R {\scriptsize SC $k{=}4$} \\
 & GE & 1{,}028 & SA~256, SC $k{=}2$~524 & C \\
 & HIER & 685 & SA~256, SC $k{=}2$~524 & R {\scriptsize SA} \\
\midrule
MMLU & debate & 1{,}126 & SA~126, SC $k{=}2$~261, SC $k{=}4$~525, SC $k{=}8$~1{,}045 & C \\
 & GE & 620 & SA~126, SC $k{=}2$~261, SC $k{=}4$~525 & C \\
 & HIER & 820 & SA~126, SC $k{=}2$~261, SC $k{=}4$~525 & C \\
\midrule
MATH$_{238}$ & debate & 3{,}538 & SA~507, SC $k{=}2$~1{,}006, SC $k{=}4$~2{,}019 & C \\
 & GE & 1{,}977 & SA~507, SC $k{=}2$~1{,}006 & C \\
 & HIER & 1{,}632 & SA~507, SC $k{=}2$~1{,}006 & C \\
\midrule
MMLU-Pro eng. & debate & 3{,}179 & SA~517, SC $k{=}2$~1{,}050, SC $k{=}4$~2{,}002 & C \\
 & GE & 1{,}819 & SA~517, SC $k{=}2$~1{,}050 & C \\
 & HIER & 2{,}393 & SA~517, SC $k{=}2$~1{,}050, SC $k{=}4$~2{,}002 & C \\
\midrule
HumanEval & debate & 2{,}746 & SA~314, SC $k{=}2$~633, SC $k{=}4$~1{,}272, SC $k{=}8$~2{,}563 & R {\scriptsize SA} \\
 & GE & 1{,}120 & SA~314, SC $k{=}2$~633 & C \\
 & HIER & 1{,}972 & SA~314, SC $k{=}2$~633, SC $k{=}4$~1{,}272 & C \\%

\bottomrule
\end{tabular*}
\end{table}

\paragraph{Output tokens as a co-primary cost.} Total tokens favor sampling:
the coordination workflows resend transcripts as prompts, and in the first
HumanEval run the measured energy priced a prompt token at about $1/\RrEnRatioRound$ of a generated
one (Figure~\ref{fig:energy}; $\RrEnOut$\,J per output token and
$\RrEnIn$\,J per input token, $R^2{=}\RrEnRsq$).
Table~\ref{tab:costverdict} therefore applies the cost-matched dominance test
under every cost model. Under output tokens only, \RrMathRweaken{} of the \RrMathRtot{} robust
dominations on GSM8K and MATH weaken to C (\RrMathRweakenList), so under output
tokens nothing on the MATH levels 1 to 3 run is dominated, while
\RrMathRstayList{} stay robustly dominated. No coordination workflow in
Table~\ref{tab:costverdict} is N under any cost model.
Table~\ref{tab:outverdict}a applies the output-token rule to the other tasks:
every workflow is C on MMLU and on MMLU-Pro engineering, and on HumanEval debate
stays R while GE and HIER are C. The one N is debate in the 200-item GSM8K run under output tokens: it generates
\EqTwoOutDeb{} output tokens per query against \EqTwoOutSc{} for SC $k{=}8$, so
the only cheaper sampling configuration run there is the single call
(\EqTwoOutSa), and debate is more accurate than it (\EqTwoDebMinusSa). Under
output-only cost a detectable sampling advantage remains for debate on GSM8K
and HumanEval, and for HIER on GSM8K only across runs, by a margin below the
run-to-run drift (Table~\ref{tab:withinrun}); elsewhere what survives is that no
coordination workflow was detectably more accurate than any cheaper sampling
configuration. Price ratios from 2 to 5 keep every GSM8K domination and the
HumanEval debate domination, keep debate on MATH robustly dominated, and keep
HIER on MATH robustly dominated up to $r{=}4$ (Table~\ref{tab:costverdict}).

\paragraph{Modeled energy.} Energy was measured in the first HumanEval run and,
as a check, on part of GSM8K (next paragraph). For the other runs we model it from that run's per-call fit, $\RrEnOut$\,J per
output token and $\RrEnIn$\,J per input token (Figure~\ref{fig:energy}). An
unconstrained least-squares fit gives a per-call intercept of $\regIcptCode$\,J,
which is not physical; with the intercept constrained to be non-negative it is
zero, at a small loss of fit ($R^2$ \RrEnRsqNn{} against \RrEnRsqOls, residual
error \RrEnRmseNn{} against \RrEnRmseOls\,J per call). A model with a context
term (output times input tokens) lowers the cross-validated error by
\RrEnCtxGain\% (Appendix~\ref{sec:code-orig}); we keep the two-term model, which
needs only per-query token counts. Modeled energy is therefore price-weighted
tokens at an output:input ratio of about \RrEnRatio, not a new measurement, and
it applies to this GPU, runtime and model only. Under it the
verdicts (last column of Table~\ref{tab:costverdict},
Table~\ref{tab:outverdict}b for all five runs) give \RrEnNRen{} robust
dominations against \RrEnNRtot{} under total tokens: \RrEnChanges{} weaken to C.
On GSM8K SC $k{=}8$ models slightly more energy than debate (\RrEnGsmSceight{}
against \RrEnGsmDeb\,J), so debate is dominated through SC $k{=}4$
(\RrEnGsmScfour\,J). \citet{wu2026prefilldecode} measured a decode token at
about 335 times a prefill token on a prefix-cached, batch-1 grid, and far less
with batching; our ratio of about \RrEnRatioRound{} comes from Ollama serving each
call without prefix caching and from gross board power, so the two ratios
describe different serving conditions.

\paragraph{Measured energy on GSM8K.} To check the model, GPU energy was measured
on the first \MgN{} items of the main GSM8K study (seed 1, \MgNcalls{} calls, every
configuration) with the HumanEval run's GPU, server, power sampler and per-call
integration, one request at a time; no other GPU process or game ran during any
record, and idle power was \MgIdleStart\,W before and \MgIdleEnd\,W after the
\MgHours\,h run. The same per-call fit gives \MgOut\,J per output token and
\MgIn\,J per input token ($R^2{=}\MgRsq$), a ratio of \MgRatio{} (95\% item
bootstrap interval \MgRatioCI) against \RrEnRatioRound{} on HumanEval: on GSM8K a
prompt token is cheaper still relative to a generated one, so the direction holds
and its size depends on the task. Because energy per query is dominated by output
tokens, the HumanEval fit still came close: it overestimated the measured GSM8K
energy per query by \MgErrRange\% for every configuration (Table~\ref{tab:gsmenergy}). With
measured energy as the cost, debate is robustly dominated by SC $k{=}4$
(\MgJScfour{} against \MgJDeb\,J per query, \MgAccScfour\% against \MgAccDeb\%),
and GE and HIER are C, since SC $k{=}4$, which dominates them under total tokens
on these items, uses more energy than either (\MgJGe{} and \MgJHier\,J); these
are the verdicts of modeled energy on the same items, and the same with
idle-subtracted energy.

Compressing the messages passed between agents or caching shared prefixes
removes input tokens; if each call still generates the same output, cost cannot
fall below the output-token count, so the output-only column bounds such schemes.
On the hardware used, total tokens overstate the serial time of the
input-heavy workflows, because prompt tokens are processed much faster than
output tokens are generated: on the M4 one sequential stream served
$\qphgsmMDeb$ debate queries per hour against $\qphgsmMScEight$ for SC $k{=}8$
(Table~\ref{tab:throughput}). Parallel execution would shorten SC's
critical path (an idealized 9.9\,s for SC $k{=}8$ against 22.0\,s for debate and
44.9\,s for GE on GSM8K; Table~\ref{tab:cost}b), but this is a
scheduling estimate, not a measurement.

\section{Two further tasks: engineering questions and code}
\label{sec:extra}

\begin{table}[tp]\centering\small
\caption{The confirmatory family of the rerun protocol: workflow minus its
cost-fixed SC comparator (the largest $k$ whose mean total tokens do not exceed
the workflow's), points, with the two-sided 95\% hierarchical interval, the
unadjusted $p$ and \ifRrRfive the Holm-adjusted $p$ over the five. C5: (debate
minus SC $k{=}8$ on MATH levels 4 to 5) minus (the same on levels 1 to 3), both at
the 2{,}048 cap; the protocol predicts a positive value.\fi{} 95\% upper bound: upper limit of the 90\% interval, a one-sided
bound on the gain (unadjusted).}
\label{tab:confirm}
\setlength{\tabcolsep}{4pt}
\begin{tabular}{lllllll}
\toprule
Test & Contrast & $\Delta$ & 95\% interval & $p$ & Holm & \begin{tabular}[b]{@{}c@{}}95\% upper\\bound\end{tabular} \\
\midrule
%
C1 GSM8K & HIER $-$ SC $k{=}4$ & $-9.9$ & $[-12.5,-7.3]$ & ${<}0.001$ & ${<}0.001$ & $-7.7$ \\
C2 HumanEval & debate $-$ SC $k{=}8$ & $-6.7$ & $[-12.8,-0.9]$ & $0.027$ & $0.11$ & $-1.8$ \\
C3 HumanEval & GE $-$ SC $k{=}4$ & $-0.3$ & $[-5.8,+4.9]$ & $0.94$ & $0.94$ & $+4.3$ \\
C4 HumanEval & HIER $-$ SC $k{=}8$ & $-4.6$ & $[-11.9,+2.4]$ & $0.22$ & $0.45$ & $+1.5$ \\
C5 MATH, difficulty & debate gap, L4-5 $-$ L1-3 & $-4.2$ & $[-9.2,+0.7]$ & $0.094$ & $0.28$ & -- \\%

\bottomrule
\end{tabular}
\end{table}

Appendix~\ref{supp:extra} reports the two tasks run on the RTX~4060 in full, with
their verdict table (Table~\ref{tab:extra}). The engineering category of MMLU-Pro
($n{=}\nItemsProEng$) is the lowest-accuracy task (single call \EqAccSaEng\%).
There no coordination workflow differs detectably from the single call (GE
\RrEngGeMinusSa{} and HIER \RrEngHierMinusSa{} points on point estimates), and
GE and the repaired HIER are matched within noise by the cheaper single call. SC
$k{=}8$ was more accurate than debate and cheaper in the matrix run; a
single-seed debate rerun on the same items came close to SC $k{=}8$, so we do not
count that gap as an established ordering (Appendix~\ref{sec:proeng}).

\paragraph{Code, rerun with a fixed extractor.} The first HumanEval run did not
log output text, and its coordination workflows had many outputs without a
parseable program (Appendix~\ref{sec:code-orig}). The rerun protocol therefore
reran HumanEval ($n{=}\nItemsCode$, two seeds) with every call's text logged and a
program extractor fixed before the rerun: the last code block that defines the
entry function, where the first run took the last code block. Both extractors
are scored on the same outputs (Table~\ref{tab:extra-acc}b). With the old extractor,
\RrHeCoordNoProgOne\% of final coordination outputs had no parseable program,
against \RrHeSampNoProgOne\% of the single call's and SC samples, as in the first
run; with the new one, \RrHeCoordNoProgTwo\% and \RrHeSampNoProgTwo\%. The new
extractor finds a program in \RrHeParsedNew{} of the \RrHeFinalOutputs{} final
outputs where the old one found none; the typical case is a solution block followed by a test or
usage block. One greedy call was again the cheapest configuration
(\RrCodeSaAcc\% at \RrCodeSaTok{} tokens), and no configuration was detectably
more accurate than it. In the confirmatory tests (Table~\ref{tab:confirm}),
debate was below its cost-fixed comparator SC $k{=}8$ (C2: \RrCTwoD,
\RrCTwoI, \RrCTwoP, unadjusted), while GE and HIER were not detectably different
from theirs (C3, GE minus SC $k{=}4$: \RrCThreeD, \RrCThreeI; C4, HIER minus SC
$k{=}8$: \RrCFourD, \RrCFourI). \ifRrRfive After Holm adjustment over the five,
C2's $p$ is \RrCTwoHolm\fi, so under the protocol's rule (a code workflow is called
dominated only if its Holm-adjusted test excludes zero) no coordination workflow
on code is called dominated. The code verdicts depend on the extractor: under the
old extractor on the same outputs, debate, GE and HIER are \RrCTwoDvOne,
\RrCThreeDvOne{} and \RrCFourDvOne{} points from the same comparators
(\RrCTwoPvOne, \RrCThreePvOne, \RrCFourPvOne), and every workflow is robustly
dominated by the single call (Appendix~\ref{sec:code}), as in the first run. The
first run's coordination losses on code thus came largely from outputs its
extractor could not read. In a related comparison at matched budget,
\citet{verma2026tryagain} report that blind resampling matches or beats self-repair
conditioned on the failed attempt for 1.5B to 7B code models on MBPP+.

\section{Hard regime: MATH levels 4 to 5}
\label{sec:hard}

\paragraph{Design.} \citet{yang2025revisiting} found debate relatively more
effective for small models on the hardest problems. We ran all 262 level 4 and 5
items of MATH-500 (\HmNLfour{} and \HmNLfive) with seeds 1 to 3 at a 2{,}048 cap
(a 30-item pilot put 30\% of sampled outputs above 1{,}024 tokens) on the
RTX~4060, with an 8{,}192-context alias of the same weights. The analysis
protocol, including comparators, tests, Holm families and the extraction audit,
was committed before any SC or coordination accuracy of the run was computed
(\texttt{protocols/HARD\_MATH\_PROTOCOL.md}), and the analysis script before the
run completed. That protocol names two primary analyses: the cost-matched
comparison of each of the three workflows, Holm-adjusted over the three, and a
difficulty interaction for debate. The later rerun protocol makes its own
five-test family the single primary family of this paper
(Section~\ref{sec:setup}), so both are outside the primary Holm family here; its fifth test (C5) is
debate's difficulty interaction with levels 1 to 3 rerun at this run's 2{,}048
cap (\MeN{} items, seeds 1 to 3, the same alias and server type). Everything else
below is exploratory and unadjusted. Each workflow's comparator is fixed by cost alone: the SC
configuration with the largest $k$ whose mean total tokens do not exceed the
workflow's (SC $k{=}2,4,8$ are the first $k$ samples of SC $k{=}12$). The Du et al.\ debate of
Appendix~\ref{app:extra} ran on the same items under that appendix's protocol
(comparator SC $k{=}8$, fixed in advance; it is not the cost-matched comparator of
this protocol, and the comparison is exploratory), with a marked MATH adaptation: the
words ``a single numerical number,'' are deleted from its prompt, and the last
boxed answer is read in place of its digits-only parser. On MATH the HIER
aggregator prompt has no answer placeholder, so the HIER of this run is the
repaired HIER of the other tasks (Section~\ref{par:hier}).

\begin{table}[tp]\centering\footnotesize
\caption{MATH-500 levels 4 and 5 (262 items, seeds 1 to 3, SA one greedy seed,
2{,}048 cap): accuracy (\%, 95\% item-bootstrap interval) and mean total tokens per
item; each workflow minus its comparator, the SC configuration with the largest
$k$ whose mean total tokens do not exceed the workflow's, and minus SA, in points
(95\% hierarchical intervals; $p$ unadjusted, and Holm over the three workflows
prints the same values). $^\dagger$Comparator fixed in advance by the protocol of
Appendix~\ref{app:extra}, not cost-matched.}
\label{tab:hard}
\setlength{\tabcolsep}{4pt}
\begin{tabular}{lrrllrl}
\toprule
Workflow & Acc.\ (\%) & Tokens & Comparator & Minus comparator & $p$ & Minus SA \\
\midrule
%
SA (greedy, 1 seed) & 45.4 {\footnotesize[39,51]} & 873 & -- & -- & -- & -- \\
SC $k{=}2$ & 46.1 {\footnotesize[41,51]} & 1{,}712 & -- & -- & -- & $+0.6$ $[-4.2,+5.6]$ \\
SC $k{=}4$ & 50.4 {\footnotesize[45,56]} & 3{,}422 & -- & -- & -- & $+5.0$ $[+0.4,+9.5]$ \\
SC $k{=}8$ & 52.8 {\footnotesize[47,58]} & 6{,}842 & -- & -- & -- & $+7.4$ $[+2.9,+12.0]$ \\
SC $k{=}12$ & 54.3 {\footnotesize[49,60]} & 10{,}261 & -- & -- & -- & $+8.9$ $[+4.3,+13.4]$ \\
\midrule
debate & 44.4 {\footnotesize[39,49]} & 9{,}919 & SC $k{=}8$ & $-8.4$ $[-12.5,-4.5]$ & ${<}0.001$ & $-1.0$ $[-5.3,+3.2]$ \\
GE ($R{=}2$) & 45.4 {\footnotesize[40,51]} & 6{,}600 & SC $k{=}4$ & $-5.0$ $[-8.8,-1.1]$ & $0.013$ & $0.0$ $[-4.6,+4.6]$ \\
HIER ($M{=}3$) & 42.1 {\footnotesize[37,47]} & 5{,}942 & SC $k{=}4$ & $-8.3$ $[-12.3,-4.3]$ & ${<}0.001$ & $-3.3$ $[-8.1,+1.4]$ \\
Du et al.\ debate & 47.2 {\footnotesize[42,53]} & 11{,}148 & SC $k{=}8$$^\dagger$ & $-5.6$ $[-9.4,-1.9]$ & $0.003$ & $+1.8$ $[-2.9,+6.6]$ \\%

\bottomrule
\end{tabular}
\end{table}

\begin{figure}[t]\centering
\includegraphics{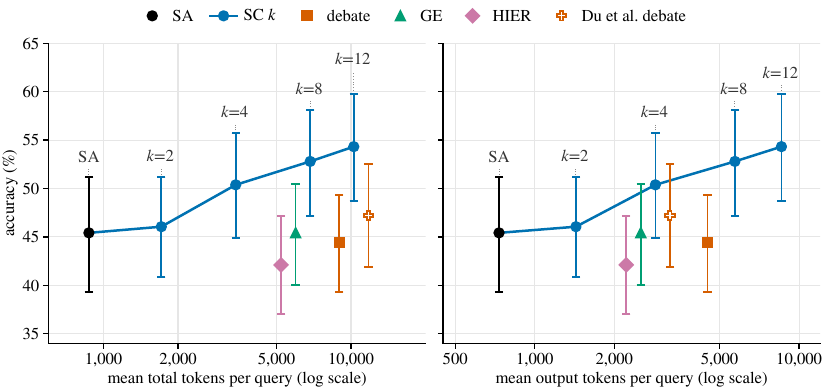}
\caption{MATH levels 4 to 5 (\MiNHard{} items, three seeds, 2{,}048 cap):
accuracy against mean total tokens (left) and output tokens (right) per query,
log scale. The line joins SA and SC $k{=}2$ to 12; error bars: 95\%
item-bootstrap intervals; a workflow marker that would sit on another interval is
shifted sideways by at most 8~pt, keeping the order along the axis. Paired
differences and mean total tokens are in Table~\ref{tab:hard}.}
\label{fig:hard}
\end{figure}

\paragraph{Results.} The single call scored \HmAccSa\% (\HmAccSaLfour\% on level 4,
\HmAccSaLfive\% on level 5), against \MeSaAcc\% on the \MeN{} items of levels 1 to
3. Each of the three coordination workflows was less accurate than its
cost-matched SC configuration, also after the Holm correction over the three that
its protocol specifies (outside the primary family; Table~\ref{tab:hard},
Figure~\ref{fig:hard}); Du et al.\ debate was also
below its fixed comparator SC $k{=}8$ (\HmDDuSc, \HmPDuSc, unadjusted;
exploratory), a comparison across runs whose margin is below the run-to-run drift
(Table~\ref{tab:withinrun}). With output tokens picking the comparator, debate stayed
below SC $k{=}4$ (\HmDOutDeb, \HmIOutDeb, \RthHmPOutDeb), while GE and HIER were
not detectably different from SC $k{=}2$ (\HmDOutGe, \HmIOutGe; \HmDOutHier,
\HmIOutHier). No workflow was detectably different from the single call, and a
gain of 5 points over it is excluded (unadjusted) for debate, GE and HIER (90\% upper limits
\HmUpSaDeb, \HmUpSaGe{} and \HmUpSaHier{} points) but not for Du et al.\ debate.
SC $k{=}4$, 8 and 12 were above the single call (\HmDScSafour, \HmPScSafour;
\HmDScSaeight, \HmPScSaeight; \HmDScSatwelve, \HmPScSatwelve). Du et al.\ debate
was not detectably different from our debate (\HmDDuDeb, \HmIDuDeb, \HmPDuDeb).

\paragraph{Difficulty, primary test (C5).} The rerun protocol's difficulty
test compares (debate minus SC $k{=}8$ on levels 4 to 5) with (the same on all
\MeN{} items of levels 1 to 3), both at the 2{,}048 cap, with items resampled
within each stratum independently. It predicts a positive value; the test is
two-sided. The estimate is \RrCFiveD{} points (\RrCFiveI, unadjusted
\RrCFiveP, Holm over the five \RrCFiveHolm): opposite in sign to the
prediction, with an interval that includes zero. The two strata come from
different runs; within the levels 4 to 5 run, the same contrast between level 5
and level 4 has the predicted sign (\WrCFiveWithinD, \WrCFiveWithinI;
Table~\ref{tab:withinrun}), so only the absence of a detected gain is robust. Debate was \RrFvDDebMinusSceight{}
points from SC $k{=}8$ on levels 1 to 3 at the 2{,}048 cap
(\RrFvIDebMinusSceight) and \HmDEightDeb{} on levels 4 to 5. The strata still
differ in difficulty level by design, and in run date and server load.
\citet{mirzaei2026sample} report the same direction on hard items in an
exploratory split at 1.5B. The earlier protocol's interaction, with levels 1 to
3 at the 1{,}024 cap, is in Appendix~\ref{app:trunc}, with its cap confound.

\paragraph{Difficulty, exploratory.} On level 4 debate scored \HmAccDebLfour\%
against \HmAccSceightLfour\% for SC $k{=}8$; on level 5, \HmAccDebLfive\% against
\HmAccSceightLfive\%. The protocol's secondary interaction (exploratory), (debate minus SC
$k{=}8$ on level 5) minus (the same on level 4), is \HmDIxDeb{} points
(\HmIIxDeb, \HmPIxDeb; GE \HmDIxGe, \HmIIxGe; HIER \HmDIxHier, \HmIIxHier). The
point estimates go in the direction \citet{yang2025revisiting} predict, and every
interval includes zero. At equal caps the interaction is \RrFvIxGeD{}
(\RrFvIxGeI, \RrFvIxGeP) for GE and \RrFvIxHierD{} (\RrFvIxHierI, \RrFvIxHierP)
for HIER (no prediction). On levels 1 to 3 at the 2{,}048 cap, GE and HIER minus
SC $k{=}8$ were \RrFvDGeMinusSceight{} \RrFvIGeMinusSceight{} and
\RrFvDHierMinusSceight{} \RrFvIHierMinusSceight{} points, and debate, GE and HIER
minus the single call \RrFvDDebMinusSa, \RrFvDGeMinusSa{} and \RrFvDHierMinusSa,
whose intervals each include zero. Raising the cap from 1{,}024 to 2{,}048 on the
same items and seeds changed no configuration's accuracy detectably (from
\RrFvCapGeD{} for GE to \RrFvCapHierD{} for HIER;
Appendix~\ref{app:trunc}).

\paragraph{Extraction.} The audit's flag rule (no complete boxed answer, call at
the cap, or a last boxed answer that differs from a stated final answer) flagged
\HmFlagged{} of \HmDeciding{} deciding calls, and each was read one by one and
compared with the harness reading (Appendix~\ref{app:audit}). The reading differs from the harness for \HmDiffer{} calls and
changes no record's correctness (\HmFlips{} flips), so the rescored accuracies
equal Table~\ref{tab:hard}. Records without an answer: single call
\HmNoAnsSa\%, debate \HmNoAnsDeb\%, GE \HmNoAnsGe\%, HIER \HmNoAnsHier\%. After
the audit, \HmScorerForms{} answer forms on \HmScorerItems{} items were found
equal to gold but scored wrong (for example ``5'' against ``$x{=}5$''); scoring
them as correct, without rerunning the votes, moves debate, GE and HIER minus SC
$k{=}8$ from \HmDEightDeb, \HmDEightGe{} and \HmDEightHier{} to \HmDSfDeb,
\HmDSfGe{} and \HmDSfHier{} points.

\section{Robustness and generality}
\label{sec:robust}

\begin{table}[tp]\centering\footnotesize
\caption{Within-run check of every claim whose arms come from different runs
($\dagger$ in Table~\ref{tab:crosstask} and Figure~\ref{fig:overview}, and C5).
Cross-run: the claim as reported. Within-run: the same contrast from records of
one run; for HIER, the original HIER, which ran beside the sampling
configurations (same items, seeds and machine) and differs only in the
aggregator's answer line; for C5, level 5 minus level 4 inside the MATH levels 4
to 5 run. Verdicts as in Table~\ref{tab:costverdict}, with the cheapest robust
dominator; $r$: output:input price ratio; gain bounds: upper limit of the 90\%
interval. Margin: distance of the deciding interval bound from zero (points). Drift: the largest run-to-run change of
an identical configuration on the same GPU, or across machines for MMLU, whose
cross-run arms ran on different machines
(Appendix~\ref{supp:withinrun}). Generated by \texttt{scripts/within\_run\_check.py}.}
\label{tab:withinrun}
\setlength{\tabcolsep}{3.4pt}
\begin{tabular*}{\linewidth}{@{\extracolsep{\fill}}lllrrl@{}}
\toprule
Claim & Cross-run & Within-run & Margin & Drift & Outcome \\
\midrule
%
\multicolumn{6}{@{}l}{\textit{GSM8K}} \\
HIER verdict, total tok., $r{=}2$ & R {\scriptsize SA} & R {\scriptsize SA} & 7.3 & 3.4 & survives \\
HIER verdict, output tok., $r{=}3$ to $5$, energy & R {\scriptsize SA} & R {\scriptsize SA} & 2.3 & 3.4 & weakens \\
C1, HIER $-$ SC $k{=}4$ & $-9.9$ {\scriptsize$[-12.5,-7.3]$} & $-23.9$ {\scriptsize$[-27.3,-20.5]$} & 7.3 & 3.4 & survives \\
HIER, any gain over SC $k{=}8$ & $\le$$-9.3$ & $\le$$-22.6$ & 9.3 & 3.4 & survives \\
\addlinespace[2pt]
\multicolumn{6}{@{}l}{\textit{MMLU}} \\
HIER verdict, every cost unit & C & C & -- & 12.5 & survives \\
HIER, any gain over SC $k{=}8$ & $\le$$-1.9$ & $\le$$+0.6$ & 1.9 & 12.5 & weakens \\
\addlinespace[2pt]
\multicolumn{6}{@{}l}{\textit{MMLU-Pro eng.}} \\
HIER verdict, every cost unit & C & C & -- & 3.4 & survives \\
HIER, gain cap vs SC $k{=}8$ & $\le$$+2.3$ & $\le$$+3.7$ & -- & 3.4 & weakens \\
\addlinespace[2pt]
\multicolumn{6}{@{}l}{\textit{MATH}} \\
Du et al.\ $-$ SC $k{=}8$, levels 4 to 5 & $-5.6$ {\scriptsize$[-9.4,-1.9]$} & none & 1.9 & 3.4 & not checkable \\
C5, difficulty interaction & $-4.2$ {\scriptsize$[-9.2,+0.7]$} & $+5.0$ {\scriptsize$[-2.9,+12.9]$} & -- & -- & weakens \\%

\bottomrule
\end{tabular*}
\end{table}

\begin{figure}[t]\centering
\includegraphics{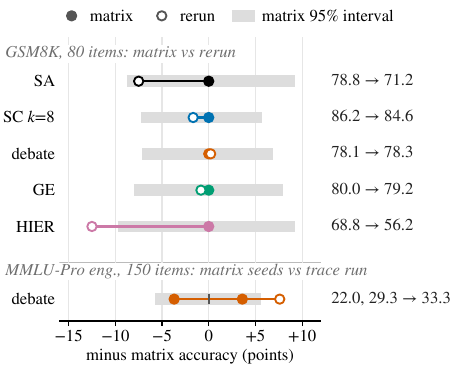}
\caption{Run-to-run drift of identical configurations: accuracy minus the matrix
accuracy (absolute values at right). GSM8K: the July matrix (filled) and the
November RTX~4060 rerun (open) on the same 80 items; MMLU-Pro engineering debate:
the two matrix seeds and the M4 trace run on the same 150 items. Grey bars: the
matrix's 95\% item-bootstrap interval.}
\label{fig:drift}
\end{figure}

Appendix~\ref{supp:robust} gives these probes and checks in full. On the same 50
GSM8K items, SC $k{=}8$ is more accurate and cheaper than debate at 3B and at 7B;
the size by workflow interaction is $-2.0$ points ($[-12,8]$, $p=0.76$). A
single-seed probe of Llama-3.3-70B-Instruct is near ceiling, so no accuracy
difference is claimed. In a cross-family probe on 50 GSM8K items, every
coordination workflow of Llama-3.2-3B-Instruct is less accurate than both the
single call and SC $k{=}8$, and for Gemma-2-2B-it no difference is
distinguishable. A debate whose agents get distinct personas and temperatures and
a debate among three different models are both robustly dominated by SC $k{=}8$.
Moving MATH from the 640 to the 1{,}024 cap changed the SC $k{=}8$ minus
coordination gaps by $-0.8$ (debate), $-0.8$ (GE) and $+1.7$ (HIER). A GSM8K
rerun that kept the raw text of every call (\AuNitems{} items, three seeds) again
found SC $k{=}8$ more accurate than debate (\AuTScDeb) and GE (\AuTScGe), and an
extraction audit of \MaItems{} MATH items changed no record's correctness.
Identical configurations did not always reproduce across runs
(Figure~\ref{fig:drift}): the original HIER on GSM8K and debate on MMLU-Pro
engineering moved by more than the within-run intervals, while SA, SC $k{=}8$,
debate and GE on GSM8K stayed inside them (Appendix~\ref{app:limits}).

\paragraph{Within-run check.} Four rows compare a workflow with sampling
configurations from another run: the repaired HIER on GSM8K, MMLU and MMLU-Pro
engineering, whose rerun held no sampling configuration, and the Du et al.\
debate on MATH levels 4 to 5; C5 also compares two runs. Every other verdict
(debate and GE on every task, HIER on MATH and HumanEval, and the cost-matched
comparisons of Table~\ref{tab:hard}) compares arms of one run.
Table~\ref{tab:withinrun} repeats each cross-run claim within one run and sets its
margin against the drift of identical configurations between runs: at most
\WrDriftSame{} points on the same GPU (\WrDriftSameWhere; at most \WrGsmDriftMax{}
on GSM8K, where the repaired HIER itself, rerun on 100 items, moved by
\WrHierfixDrift), and up to \WrDriftCross{} points across machines
(\WrDriftCrossWhere; \WrDriftSampCross{} for a sampling configuration). The GSM8K
verdict for HIER under \WrGsmKeepUnits{} and C1 survive: the same-run HIER gives the
same verdict, and SC $k{=}4$'s advantage exceeds every same-GPU drift by a wide
margin. Under \WrGsmWeakUnits{} the GSM8K HIER verdict rests on SA and SC $k{=}2$
alone, with a margin of \WrGsmOutMargin{} points, below the largest same-GPU drift,
so part of it may come from the run. On MMLU and MMLU-Pro engineering the verdicts
(C) survive, but the gain bounds do not: within one run the bound against SC
$k{=}8$ is \WrMmluUpWithin{} rather than \WrMmluUp{} on MMLU, so a gain is no longer
excluded, and \WrEngUpWithin{} rather than \WrEngUp{} on MMLU-Pro engineering. The
Du et al.\ debate has no same-run comparator, and its margin (\WrDuMargin{} points)
is below the same-GPU drift. For C5 the within-run contrast has the predicted sign
(\WrCFiveWithinD, \WrCFiveWithinI), opposite to C5's; both intervals include zero,
so what survives is that no difficulty gain for debate was detected, not the sign.

\subsection{Cross-model replication}
\label{sec:xmodel}

\begin{table}[t]\centering\footnotesize
\caption{Cross-model replication on GSM8K (first 500 items) and MATH levels 1 to 3
(238 items), with the harness, prompts and extraction of the main runs.
$^{\dagger}$Thinking on: the think block counts as output tokens and is not
passed to other agents. Qwen2.5-3B fp16: the main runs' model unquantized, served by vLLM, not
their 4-bit Ollama build. Items$\times$seeds: seeds used per item (an item's seed
enters only when all four workflow records exist). Accuracy in \%. V: verdict of
the cost-matched dominance test under total/output tokens (R robustly dominated,
C cheaper sampling with accuracy not distinguishable, N not dominated). TM: token
multiple of debate (total tokens over those of the cheapest SC configuration at
least as accurate; n/a when none is). $r^{*}$: break-even output:input price
ratio of SC $k{=}8$ against debate (SC $k{=}8$ is cheaper only below it). Cap:
largest share of calls that hit the generation cap in any configuration (\%).
Intervals, token counts and truncation per configuration:
Tables~\ref{tab:xmodel-supp} and~\ref{tab:xmodel-supp-math}. Generated by \texttt{scripts/cloud/cross\_model\_analysis.py}.}
\label{tab:xmodel}
\setlength{\tabcolsep}{2.6pt}
\begin{tabular*}{\linewidth}{@{\extracolsep{\fill}}lllrrrrrlllrrr@{}}
\toprule
 & & & \multicolumn{5}{c}{Accuracy} & \multicolumn{3}{c}{V (total/output)} & & & \\
\cmidrule(lr){4-8}\cmidrule(lr){9-11}
Model & Task & Items$\times$seeds & SA & SC $k{=}8$ & debate & GE & HIER & debate & GE & HIER & TM & $r^{*}$ & Cap \\
\midrule
%
Qwen3-4B$^{\dagger}$ & GSM8K & 500$\times$3 & 91.8 & 93.2 & 93.8 & 93.3 & 92.5 & C/C & C/C & C/C & n/a & 0.21 & 2.6 \\
 & MATH L1-3 & 238$\times$3 & 91.2 & 94.0 & 93.8 & 94.1 & 93.3 & C/C & C/C & C/C & 1.4 & 0.29 & 3.4 \\
\addlinespace[3pt]
Qwen3-8B$^{\dagger}$ & GSM8K & 500$\times$2 & 93.0 & 94.5 & 94.3 & 94.5 & 93.4 & C/C & C/C & C/C & 1.5 & 0.18 & 3.6 \\
 & MATH L1-3 & 238$\times$2 & 92.0 & 92.9 & 93.7 & 93.3 & 93.1 & C/C & C/C & C/C & n/a & 0.32 & 4.3 \\
\addlinespace[3pt]
Phi-4-mini & GSM8K & 500$\times$3 & 89.6 & 92.4 & 89.3 & 88.8 & 84.9 & R/R & R/R & R/R & 2.8 & 4.82 & 1.8 \\
 & MATH L1-3 & 238$\times$3 & 83.6 & 88.7 & 84.3 & 83.3 & 78.9 & R/C & R/C & R/R & 2.6 & 2.25 & 1.8 \\
\addlinespace[3pt]
Qwen2.5-3B fp16 & GSM8K & 500$\times$3 & 83.2 & 87.5 & 82.6 & 83.7 & 80.9 & R/R & R/C & R/C & 6.1 & 13.07 & 1.8 \\
 & MATH L1-3 & 238$\times$3 & 82.4 & 87.5 & 84.2 & 81.7 & 81.1 & R/C & R/R & R/C & 3.1 & 5.06 & 4.0 \\%

\bottomrule
\end{tabular*}
\end{table}

Every result above is for one 4-bit model served by Ollama. To test whether the
verdicts transfer, the GSM8K and MATH levels 1 to 3 runs were repeated on
\XmNmodels{} models served by vLLM at 16-bit precision on cloud GPUs, with the same
harness, prompts, extraction, seeds and record schema: two thinking models
(\XmThinkingModels, bf16) and two non-thinking models, Phi-4-mini-instruct from
another family and Qwen2.5-3B-Instruct itself (fp16). The latter is the main
runs' model unquantized on a different serving stack, not their 4-bit build, so
it tests the verdicts against quantization and serving, not against the model
(models, caps and seeds in Appendix~\ref{supp:xmodel}). Each run has the single call (greedy, seed 1), SC
$k{=}8$ (with $k{=}2,4$ as its first samples), debate (three agents, one round),
GE (two rounds) and the repaired HIER. Thinking models keep their think block
private: debate peers, the GE critic and reviser and the HIER executors and
aggregator see only the visible answer text, while every thinking token is
counted as an output token. A seed of an item is used only when all four workflow
records exist for it, so every comparison is paired. Every run is complete:
Qwen3-8B with seeds 1 and 2 on both tasks, the other models with seeds 1 to 3. The tests, intervals and verdict rule are those of
Section~\ref{sec:setup}, with no SC $k{=}12$ on MATH.

Table~\ref{tab:xmodel} gives the result. In this replication, \XmHeadTot;
the same holds under output-token cost (verdicts: \XmVerdictsOut).
\XmBeatsText. The closest case is HIER on Qwen3-8B, MATH, under output tokens: it
was more accurate than the single call (\XmQwEightMathTHierSa) and SC $k{=}2$
(\XmQwEightMathTHierScTwo), the two configurations that generated fewer tokens,
with both intervals including zero. The accuracies of the
thinking models (\XmThinkingModels) lie between \XmThinkAcc\%, near the ceiling,
and no coordination workflow differs from SC $k{=}8$ by more than
\XmThinkMaxGap{} points; their verdicts are C in \XmThinkNCTot{} of the
\XmThinkNWcells{} workflow and task combinations under total tokens. The
non-thinking models (\XmNtModels) are further from the ceiling (\XmNtAcc\%), and
there every coordination workflow was robustly dominated under total tokens (R in
\XmNtNRTot{} of \XmNtNWcells; under output tokens \XmNtNROut{} R and \XmNtNCOut{}
C). At most \XmThinkCap\% (thinking) and \XmNtCap\% (non-thinking) of a
configuration's calls hit the cap; in the thinking runs, dropping cut calls,
keeping only the items and seeds without one, or scoring every cut call as
correct \TcChangedText{}, toward sampling (Appendix~\ref{supp:hardthink}). Unquantized, Qwen2.5-3B scored higher than in
the 4-bit runs (single call \XmQwThreeGsmAccSa\% against \RrGsmSaAcc\% on GSM8K
and \XmQwThreeMathAccSa\% against \MeSaAcc\% on MATH levels 1 to 3), a cross-run
difference that mixes precision and serving stack. Its verdicts are R or C, as
at 4 bits (Table~\ref{tab:costverdict}), though not in every cell the same letter
(GE on MATH, for example, is R under total tokens here and C at 4 bits).

Thinking moves the input:output balance. Output tokens make up
\XmThinkShareSc\% of SC $k{=}8$'s tokens and \XmThinkShareDeb\% of debate's in
the thinking runs, against \XmRefShareSc\% and \XmRefShareDeb\% for the 4-bit
Qwen2.5-3B runs of Table~\ref{tab:crosstask}. Every call now generates a long
think block, so cost grows mainly with the number of calls; debate makes six
calls against SC $k{=}8$'s eight and resends only the short visible answers, so SC
$k{=}8$ became the costliest configuration: debate used \XmThinkDebOverSc{} times
its total tokens, and the break-even price ratio fell from \RrCrossGsm{} (GSM8K)
and \RthCrossMath{} (MATH) to \XmThinkBe. Debate is therefore cheaper than SC
$k{=}8$ at every price ratio above that, which includes every price list in which
an output token costs at least as much as an input token, and its token multiple
is \XmThinkTmDeb{} where defined (in \XmThinkTmDebNA{} of the \XmThinkNcells{}
thinking runs no SC configuration reached debate's point accuracy). SC $k{=}4$
stayed cheaper than debate in both token types, and so at every price ratio, in
\XmThinkScFourCheaper{} of the \XmThinkNcells{} thinking runs, with accuracy not
distinguishable from debate's in \XmThinkScFourMatch{} of them.

Without thinking the cost structure is that of the 4-bit runs. Output tokens make
up \XmNtShareSc\% of SC $k{=}8$'s tokens and \XmNtShareDeb\% of debate's, debate
used \XmNtDebOverSc{} times SC $k{=}8$'s total tokens, and its token multiple was
\XmNtTmDeb. SC $k{=}8$ was detectably more accurate than debate in
\XmNtScBeatsDeb{} of the \XmNtNcells{} non-thinking runs and cheaper below
break-even price ratios of \XmNtBe{} (\XmQwThreeGsmBe{} on GSM8K and
\XmQwThreeMathBe{} on MATH for Qwen2.5-3B at 16 bits, against \RrCrossGsm{} and
\RthCrossMath{} at 4 bits); above those ratios debate costs less but remains less
accurate. SC $k{=}4$ was cheaper than debate in both token types, and so at every
price ratio, in \XmNtScFourCheaper{} of the \XmNtNcells{} non-thinking runs, and
detectably more accurate in \XmNtScFourBeatsDeb{} of them (both GSM8K runs; not
distinguishable on MATH).

\paragraph{Hard problems with thinking (exploratory).} The thinking runs above sit near the
ceiling, where few items separate any two configurations. To test whether debate
stays cheaper than SC $k{=}8$ on hard items, and whether a workflow gains there,
Qwen3-4B with thinking on was run on MATH levels 4 to 5 with the same
configurations, harness and cap (8{,}192), seed 1 only. The run was stopped by its
budget; \HtN{} items have all five configurations and are analysed, paired. They
are not a random sample: items were dispatched in a random order, but an item
enters only once its SC $k{=}8$ record (eight long generations) has finished, so
the \HtN{} lie among the first \HtPosMax{} of that order and lean toward easier
items (\HtLfour{} of level 4 and \HtLfive{} of level 5, against \HtLfourAll{} and
\HtLfiveAll{} among all \HtNall; the single call scored \HtSelSaWhole\% on them
and \HtSelSaOther\% on the \HtSelSaOtherN{} other items it finished). Debate stayed
cheaper than SC $k{=}8$ in both token types (\HtTokDeb{} against \HtTokSc{} total
and \HtOutDeb{} against \HtOutSc{} output tokens per query), so SC $k{=}8$ is
cheaper only below a price ratio of \HtBe{} (95\% interval \HtBeCI), as on the
easier items.
Accuracy was \HtAccSa\% for the single call, \HtAccScFour\% and \HtAccSc\% for
SC $k{=}4$ and 8, and \HtAccDeb\%, \HtAccGe\% and \HtAccHier\% for debate, GE and
HIER. Every verdict is C under total and under output tokens. Against the
cost-matched comparator (SC $k{=}4$ for all three under total tokens), the
differences in points were \HtDTotDeb{} \HtITotDeb{} for debate, \HtDTotGe{}
\HtITotGe{} for GE and \HtDTotHier{} \HtITotHier{} for HIER: no workflow was
detectably better or worse. The
intervals of debate and GE end at zero because the items on which a workflow and
SC $k{=}4$ disagree split \HtDiscTotDeb{} (debate) and \HtDiscTotGe{} (GE) in the
workflow's favour. This
differs from the 4-bit model, whose workflows were \HmRangeLo{} to \HmRangeHi{}
points below cost-matched SC (Section~\ref{sec:hard}); on the same \HtN{} items
its debate was still \HtFbDDeb{} points \HtFbIDeb{} from SC $k{=}8$, and GE and HIER
\HtFbDGe{} and \HtFbDHier{} from SC $k{=}4$, with intervals including zero. With
one partial seed and an item sample biased toward easier items, this
check bounds no effect tightly, and no conclusion of this paper rests on it;
per-level results are in Table~\ref{tab:hardthink}. The 8{,}192-token cap cut
\HtCapMin{} to \HtCapMax\% of each configuration's calls (SC $k{=}8$'s samples
\HtCapSc\%, debate \HtCapDebOne\% in round 1 and \HtCapDebTwo\% in round 2), and no
cut call yielded an answer. On the items where no call of the compared
configurations was cut, workflows and SC differed by at most \HtCleanMaxAbs{}
points; scoring every cut call as correct, the most a higher cap could give,
raised SC $k{=}4$ by \HtImpGainScFourInt{} points against \HtImpWfRange{} for the
workflows, so the cap, if anything, favoured the workflows, and every verdict
stayed C under both analyses. A rerun at a higher cap was not done; it would
raise every accuracy and add more tokens to SC $k{=}8$ (\HtCutSc{} cut calls)
than to debate (\HtCutDeb; Appendix~\ref{supp:hardthink}, Table~\ref{tab:hardtrunc}).

\section{Practical reading}
\label{sec:guidance}

Within the scope of these measurements (Qwen2.5-3B-Instruct at 4 bits on every
task, with GSM8K probes at 2B and 7B; on GSM8K and MATH, four open models from 3B
to 8B at 16 bits, two with thinking on and two without; closed-form tasks and one
code task; homogeneous agents unless stated), the results read as
follows for someone choosing a workflow for a small local model: self-consistency
with $k$ up to about 8 for mathematics with a votable answer; one greedy call for
code checked by unit tests, with an exact-program vote; the cheapest configuration
for knowledge multiple choice, where no difference was detectable; independent
samples run in parallel for a latency-bound service, since debate rounds and GE
revisions are sequential; on GSM8K, SC $k{=}4$ rather than debate at any
output:input price ratio (cheaper in both token types and more accurate), and SC
$k{=}8$ rather than debate only below a break-even price ratio of about \RrCrossRoundGsm{}
(\RthCrossRoundMath{} on MATH, where SC $k{=}4$ is also cheaper at any ratio
with accuracy not distinguishable from debate's); for a thinking model whose
think blocks stay private, SC $k{=}4$ rather than debate, since SC $k{=}8$ then
costs more than debate at any realistic price ratio
(Section~\ref{sec:xmodel});
and a new measurement for another model family, although Phi-4-mini agreed on the
two mathematics tasks (Section~\ref{sec:xmodel}).
Appendix~\ref{supp:guidance} gives the evidence behind each reading.

\section{Limitations}
\label{sec:limits}

The results hold within the following scope.
\begin{itemize}[leftmargin=1.4em,itemsep=0.15em,topsep=0.2em]
\item \emph{One model family and size.} Every headline result is for
  Qwen2.5-3B-Instruct at 4 bits. The 7B, 70B and cross-family probes agree in
  direction or detect no difference (Section~\ref{sec:robust}), and they are
  small; the cross-model replication (Section~\ref{sec:xmodel}) covers two
  Qwen3 thinking models, Phi-4-mini and Qwen2.5-3B unquantized, on the two
  mathematics tasks only, each at one precision on one serving stack, and its
  exploratory hard-MATH check is one partial seed of Qwen3-4B on \HtN{} items that lean
  toward the easier ones.
\item \emph{Tasks.} Four closed-form tasks with votable answers and one code
  benchmark of short Python functions. Open-ended generation, where an evaluator
  may add more value, is out of scope, and problems as hard as AIME were not run.
\item \emph{Critics without tools.} No critic executes code or consults external
  sources; a reviewer that does is a different and stronger setting. On code,
  selection by running model-written tests was not tested.
\item \emph{Reasoning models.} A reasoning-tuned model generates long outputs and
  so shifts each workflow's input:output split. Both decision procedures take that
  split as input: the dominance test needs each configuration's per-query cost in
  the chosen unit, and the break-even price ratio needs per-query input and output
  tokens, so a reader can insert a reasoning model's measured profile
  (\texttt{soc/dominance.py}). The direction follows from the same formulas
  when resent transcripts grow with the generated text.
  Suppose every call generates $\lambda\ge1$ times as many tokens, and resent
  transcripts grow with them; write a configuration's input tokens as $P+T$, with
  $P$ fresh prompt tokens and $T$ resent model output ($T{=}0$ for SA and SC). Its
  price becomes $P+\lambda(T+r\,\mathrm{out})$ and its modeled energy
  $e_{\mathrm{in}}P+\lambda(e_{\mathrm{in}}T+e_{\mathrm{out}}\,\mathrm{out})$, so
  both rise for every sample. For SC $k{=}8$ ($A$) against debate ($B$), with
  $\Delta=\mathrm{out}_A-\mathrm{out}_B>0$, the break-even ratio becomes
  $r^{*}(\lambda)=T_B/\Delta+(P_B-P_A)/(\lambda\Delta)$: as $\lambda$ grows, the
  fresh-prompt term vanishes and $r^{*}$ tends to $T_B/\Delta$, set by how much
  debate resends relative to the extra tokens SC $k{=}8$ generates; it rises with
  $\lambda$ whenever debate reads fewer fresh prompt tokens than SC $k{=}8$ (6 calls
  against 8). SC $k{=}4$, which generates fewer output tokens and reads fewer input
  tokens than debate, keeps both inequalities for every $\lambda$, so it stays
  cheaper at every price ratio. Under modeled energy the debate-to-SC ratio tends to
  $(\mathrm{out}_B+T_B/\RrEnRatioRound)/\mathrm{out}_A$, close to the output-token
  ratio, so energy verdicts move toward the output-token column of
  Table~\ref{tab:costverdict}; under total tokens the resent transcripts keep
  weighing on debate in proportion to $\lambda$. The measured thinking models
  (\XmThinkingModels, Section~\ref{sec:xmodel}) take the other branch: their think
  blocks are not passed on, so $T_B$ stays small while $\Delta$ grows, and $r^{*}$
  fell to \XmThinkBe{}, below parity, so debate is cheaper than SC $k{=}8$ at any
  realistic price ratio, while SC $k{=}4$ stays cheaper than debate in both token
  types. The non-thinking replication models (\XmNtModels) stay on the 4-bit
  model's branch, with $r^{*}$ from \XmNtBe. Accuracy in the replication was
  measured on the two mathematics tasks only, with no coordination workflow
  detectably more accurate than every cheaper sampling configuration under total
  or output tokens.
  Agents that do read each other's thinking were not tested.
\item \emph{Energy.} Energy was measured on one GPU and one serving stack, in
  the first HumanEval run and on \MgN{} GSM8K items with one seed; every other
  energy figure is modeled from the HumanEval fit (per input and per output
  token, $R^2{=}\RrEnRsq$ over \nCallsCode{} calls). On GSM8K that fit overestimated
  the measured energy per query by \MgErrRange\% and gave the same verdicts,
  but the measured output:input ratio was \MgRatio{} there against
  \RrEnRatioRound{} on code, so the ratio depends on the task, and the modeled
  energy of MATH, MMLU and MMLU-Pro engineering is not checked by a measurement. A
  context term, in which an output token costs more after a longer prompt, fits
  the HumanEval calls slightly better and would add to the long-prompt calls of
  the coordination workflows (Appendix~\ref{sec:code-orig}).
\item \emph{Cross-run comparisons.} The repaired HIER on GSM8K, MMLU and MMLU-Pro
  engineering, the Du et al.\ debate on hard MATH and C5 compare runs; the
  within-run check (Table~\ref{tab:withinrun}) keeps their total-token verdicts and
  C1 but not every bound.
\item \emph{Analysis choices.} Some analysis choices, among them SC $k{=}12$, the
  200-item GSM8K run and the 1{,}024-token MATH cap, were made after earlier
  results were seen; Appendix~\ref{app:posthoc} lists them all.
\end{itemize}
Detectable effect sizes, run-to-run drift, baseline implementations and
reproducibility are detailed in Appendix~\ref{app:limits}, and the bounds on how
large a coordination gain the data rule out in Appendix~\ref{supp:equiv}.

\section{Conclusion}
\label{sec:conclusion}

For a small open model, sampling is the better use of a fixed budget. With
Qwen2.5-3B-Instruct on five tasks, no homogeneous coordination workflow was
detectably more accurate than the best sampling configuration of equal or lower
total-token cost, in line with prior work at this and larger scale. A replication on GSM8K and MATH levels 1 to 3 with \XmModels{}
(Section~\ref{sec:xmodel}) found no coordination workflow detectably more
accurate than every cheaper sampling configuration, under total or output
tokens. Without thinking, every workflow was robustly dominated under total
tokens and SC $k{=}8$ was detectably more accurate than debate in every run; with
thinking, the long private outputs made debate cheaper than SC $k{=}8$ above a
price ratio of \XmThinkBe{}. SC $k{=}4$ stayed cheaper than debate at every ratio
in all eight model and task runs. For Qwen2.5-3B-Instruct, one-sided
bounds (unadjusted) exclude any gain over SC $k{=}8$ for every workflow on GSM8K
and MATH levels 1 to 3. On MATH levels 4 to 5 each workflow was \HmRangeLo{} to
\HmRangeHi{} points below self-consistency of no greater cost. Under output-only
cost \RrMathRweaken{} of the
\RrMathRtot{} dominations on the mathematics tasks weaken to matches within noise,
under energy modeled from the measured fit \RrEnNChanges{} of the \RrEnNRtot{}
total-token dominations do, and SC $k{=}8$ is cheaper than debate only below a
break-even price ratio of \RrCrossGsm{} on GSM8K (\RthCrossMath{} on MATH), while
SC $k{=}4$ is cheaper at every ratio. Of the five tests fixed before the reruns,
one has a Holm-adjusted $p$ below 0.05: the repaired HIER stayed
\RrCOneAbs{} points below its cost-fixed comparator on GSM8K (C1); debate's
difficulty interaction at equal token caps (C5, \RrCFiveD{} points, \RrCFiveI)
detected no gain on harder problems, and its sign reverses within the hard run. An accounting identity
explains why a near-chance critic loses at high base accuracy, and reruns of two
identical configurations moved by more than the within-run intervals. A
within-run check of every comparison that crosses runs keeps the total-token
verdicts and C1, but not the planner-executor's gain bounds on MMLU and MMLU-Pro
engineering, its GSM8K verdict under \WrGsmWeakUnits, or the sign of C5. Every
table, figure and test is reproducible from the per-record logs.

\section*{Data and code availability}
All benchmarks are public. The evaluation harness, prompts, analysis scripts and
the per-record logs of every configuration reported here (including the traces,
the reruns, the probes and the per-call GPU energy) are at \CodeURL. Every table,
figure and test in this paper regenerates from those logs without a model call.
The cost-matched dominance test and the break-even price ratio are provided as two
functions (\texttt{soc/dominance.py}, numpy only); a test in the release checks
that they reproduce this paper's GSM8K verdicts and intervals and both break-even
price ratios from the released logs.

\bibliographystyle{plainnat}
\bibliography{references}

\appendix
\let\origtable\table \let\endorigtable\endtable
\renewenvironment{table}[1][]{\origtable[!htbp]}{\endorigtable}
\let\origfigure\figure \let\endorigfigure\endfigure
\renewenvironment{figure}[1][]{\origfigure[!htbp]}{\endorigfigure}
\section{Overview of experiments}
\label{app:overview}

Table~\ref{tab:overview} lists every experiment, its log, sample, seeds and cap,
and where it is reported. The MATH SC $k{=}2,4$ cells and the cross-family set
were run in November 2026, as were the GSM8K reruns of Appendix~\ref{app:audit};
greedy reruns at that time reproduced all 60 July single-call MATH predictions
and all 80 GSM8K ones exactly.

\paragraph{Context window and cache.} Ollama's context window was its default of
\CtxWindow{} tokens on both machines (the M4 server reports it, and the RTX~4060
service uses the same default); only the cap-2{,}048 check of
Appendix~\ref{app:audit}, the runs of Appendix~\ref{app:extra} and the MATH levels
4 to 5 run (Section~\ref{sec:hard}) used a model alias with 8{,}192. Where per-call token
counts were logged, the largest prompt plus output of any call was \CtxMaxGsm{}
tokens on GSM8K, \CtxMaxMath{} on MATH at the 1{,}024 cap, \CtxMaxMmlu{} on MMLU and
\CtxMaxCode{} on HumanEval (first run), all below the window, so no prompt was
cut in those runs. In the \RrNGsm-item GSM8K run and in the reruns of the
repaired HIER and of HumanEval no call reached the window either (largest
\RrCtxMaxAll{} tokens, on MMLU-Pro engineering). In the MMLU-Pro engineering traces of Appendix~\ref{sec:identity},
\CtxEngOver{} of \CtxEngCalls{} calls, all in one debate record, went past the
window (largest \CtxMaxEng{} tokens: a \CtxEngMaxIn-token prompt and
\CtxEngMaxOut{} output tokens), so their generation ran beyond it. The runs that
logged only per-record totals (the GSM8K, MATH, MMLU and MMLU-Pro engineering
matrices and the 200-item run) cannot be checked this way. The M4 server sets no
cache type, so it uses Ollama's default 16-bit key-value cache (checked on the
running server in November 2026; the July settings were not logged). The
200-item, MMLU-Pro engineering and HumanEval runs on the RTX~4060 used an 8-bit
key-value cache and flash attention, which could
affect the long prompts of the coordination workflows more than the short SC
calls. We did not test this; the GSM8K runs on the M4 and on the RTX~4060 give
SC $k{=}8$ minus coordination gaps of the same sign.

\paragraph{Generation caps.} Every number of the original 60-item MATH run is at
the 1{,}024 cap unless it is labeled as coming from an earlier run at the 640 cap
(the cap comparison in Appendices~\ref{supp:robust} and~\ref{app:trunc}, the
routing diagnostic and the throughput table); at 640, 15\% of single-call MATH
outputs had no parseable answer, against 1.7\% at 1{,}024. MATH first ran at 640;
the move to 1{,}024 was chosen after those results were seen, when a review pointed
to truncated answers. MATH SC $k{=}2$ and $k{=}4$ at 1{,}024 were run in November
2026, after the other MATH results were known, and serve as verdict comparators.
SA uses one seed; every stochastic configuration of the matrices uses two, except
SC $k{=}12$ on MATH (one seed).

\begin{table}[!b]\centering\scriptsize
\caption{Every experiment in this paper (Qwen2.5-3B-Instruct, 4-bit, unless
stated). SA is greedy and uses one seed throughout. M4: Apple M4 laptop; 4060:
RTX~4060 desktop. $^{o}$Original exploratory run (Appendix~\ref{app:orig}).
$^{r}$Rerun protocol (\texttt{protocols/REV3\_RERUN\_PROTOCOL.md}); six parallel
request slots. Repaired-HIER reruns are compared with sampling from the earlier run
of the same task ($\dagger$ in Table~\ref{tab:crosstask} and Figure~\ref{fig:overview}).}
\label{tab:overview}
\setlength{\tabcolsep}{3pt}
\begin{tabular}{@{}>{\raggedright\arraybackslash}p{0.13\linewidth}>{\raggedright\arraybackslash}p{0.2\linewidth}rrrl>{\raggedright\arraybackslash}p{0.22\linewidth}>{\raggedright\arraybackslash}p{0.12\linewidth}@{}}
\toprule
Experiment & Log (\texttt{results/}) & $n$ & Seeds & Cap & HW & Configurations & Reported \\
\midrule
GSM8K matrix$^{o}$ & \texttt{gsm8k\_matrix} & 80 & 2 & 640 & M4 & SA, SC $k{=}2,4,8,12$, debate, GE, HIER, sweeps, repairs & Tab.~\ref{tab:orig}, \ref{tab:orig-dom}, \ref{tab:robust}, \ref{tab:cost} \\
MMLU matrix$^{o}$ & \texttt{mmlu\_matrix} & 80 & 2 & 640 & M4 & SA, SC $k{=}2,4,8$, debate, GE, HIER & Tab.~\ref{tab:crosstask} \\
MATH L1-3$^{o}$ & \texttt{math500\_trunc} & 60 & 2 & 1{,}024 & M4 & SA, SC $k{=}8$, SC $k{=}12$ (1 seed), debate, GE, HIER & Tab.~\ref{tab:orig}, \ref{tab:orig-dom}, \ref{tab:cost} \\
MATH L1-3 rerun$^{o}$ & \texttt{math500\_trunc\_sc24} & 60 & 2 & 1{,}024 & M4 & SC $k{=}2,4$ (Nov.\ 2026) & Tab.~\ref{tab:orig}, \ref{tab:cost} \\
MATH at 640 & \texttt{math500\_matrix} & 60 & 2 & 640 & M4 & SA, SC $k{=}2,4,8$, debate, GE, HIER & Tab.~\ref{tab:trunc} \\
GSM8K, 200 items & \texttt{gsm8k\_scale200} & 200 & 2 & 640 & 4060 & SA, SC $k{=}8$, debate & Tab.~\ref{tab:domination} \\
Debate traces & \texttt{mechanistic}, \texttt{*\_traces\_mac*} & 80, 150 & 1 & 640/1{,}024 & M4 & debate and GE, initial and final answers & Tab.~\ref{tab:predictive} \\
MMLU-Pro eng. & \texttt{mmlu\_pro\_eng\_matrix} & 150 & 2 & 1{,}024 & 4060 & SA, SC $k{=}2,4,8$, debate, GE, HIER & Tab.~\ref{tab:extra-acc}, \ref{tab:extra} \\
HumanEval, first run & \texttt{humaneval\_matrix\_pc} & 164 & 2 & 1{,}024 & 4060 & SA, SC $k{=}2,4,8$, debate, GE, HIER, with energy & Tab.~\ref{tab:code-orig}, \ref{tab:orig-dom} \\
HumanEval rerun$^{r}$ & \texttt{rev3/}\allowbreak\texttt{humaneval\_}\allowbreak\texttt{qwen3b\_*} & 164 & 2 & 1{,}024 & 4060 & SA, SC $k{=}8$ (with $k{=}2,4$ votes), debate, GE, HIER, raw texts, both extractors & Tab.~\ref{tab:crosstask}, \ref{tab:extra-acc}, \ref{tab:confirm} \\
Repaired HIER, GSM8K$^{r}$ & \texttt{rev3/}\allowbreak\texttt{gsm8k\_}\allowbreak\texttt{qwen3b\_*} & 500 & 3 & 640 & 4060 & HIERFIX, raw texts & Tab.~\ref{tab:crosstask}, \ref{tab:hierorig} \\
Repaired HIER, MMLU$^{r}$ & \texttt{rev3/}\allowbreak\texttt{mmlu\_}\allowbreak\texttt{qwen3b\_*} & 80 & 2 & 640 & 4060 & HIERFIX, raw texts & Tab.~\ref{tab:crosstask}, \ref{tab:hierorig} \\
Repaired HIER, MMLU-Pro$^{r}$ & \texttt{rev3/}\allowbreak\texttt{mmlu\_pro\_}\allowbreak\texttt{eng\_}\allowbreak\texttt{qwen3b\_*} & 150 & 2 & 1{,}024 & 4060 & HIERFIX, raw texts & Tab.~\ref{tab:crosstask}, \ref{tab:hierorig} \\
Diversity & \texttt{gsm8k\_debate\_div}, \texttt{\_hetero} & 80 & 2 & 640 & M4 & persona debate; 3-model debate & Tab.~\ref{tab:probes} \\
Qwen2.5-7B & \texttt{gsm8k\_7b} & 50 & 2 & 640 & M4 & SA, SC $k{=}8$, debate & Tab.~\ref{tab:probes} \\
Llama-3.3-70B & \texttt{gsm8k\_llama70b} & 80 & 1 & 640 & API & SA, SC $k{=}4,8$, debate & Tab.~\ref{tab:probes} \\
Cross-family & \texttt{gsm8k\_llama3b\_*}, \texttt{gsm8k\_gemma2b\_*} & 50 & 2 & 640 & M4 & SA, SC $k{=}2,4,8$, debate, GE, HIER (Nov.\ 2026) & Tab.~\ref{tab:probes} \\
Agreement probes & \texttt{*\_probe}, \texttt{*\_probe\_fresh} & 60, 80 & 1 & 640 & M4 & SC $k{=}2$ with raw samples & App.~\ref{app:router} \\
GSM8K, 500 items & \texttt{power/}\allowbreak\texttt{gsm8k\_qwen3b\_s*} & 500 & 3 & 640 & 4060 & SA, SC $k{=}8$, debate, GE, HIER, raw texts (Nov.\ 2026); first 100 items: the raw-output rerun & Tab.~\ref{tab:crosstask}, \ref{tab:domination}, \ref{tab:rerun} \\
GSM8K at 2{,}048 & \texttt{power/}\allowbreak\texttt{gsm8k\_cap2{,}048\_}\allowbreak\texttt{qwen3b\_s*} & 100 & 3 & 2{,}048 & 4060 & SC $k{=}8$, debate, raw texts (Nov.\ 2026) & Tab.~\ref{tab:rerun} \\
GSM8K laptop rerun & \texttt{gsm8k\_qwen3b\_}\allowbreak\texttt{coord\_trace} & 80 & 1 & 640 & M4 & debate, GE, HIER, SC $k{=}8$, raw texts (Nov.\ 2026) & Tab.~\ref{tab:rerun} \\
Published debate, HIERFIX & \texttt{power/}\allowbreak\texttt{extra\_gsm8k\_}\allowbreak\texttt{qwen3b\_s*} & 100 & 3 & 640 & 4060 & Du et al.\ debate, HIERFIX, raw texts (Nov.\ 2026) & Tab.~\ref{tab:extrawf} \\
MATH L4-5 & \texttt{power/}\allowbreak\texttt{math500hard\_}\allowbreak\texttt{qwen3b\_s*}, \texttt{extra\_math45\_*} & 262 & 3 & 2{,}048 & 4060 & SA, SC $k{=}2,4,8,12$, debate, GE, HIER, Du et al.\ debate, raw texts (Nov.\ 2026) & Tab.~\ref{tab:hard} \\
MATH L1-3, all & \texttt{power/}\allowbreak\texttt{math500\_}\allowbreak\texttt{qwen3b\_s*} & \MiNEasy & 3 & 1{,}024 & 4060 & SA, SC $k{=}12$, debate, GE, HIER, raw texts (Nov.\ 2026) & Tab.~\ref{tab:crosstask}, \ref{tab:domination}, Sec.~\ref{sec:hard} \\
MATH L1-3 at 2{,}048$^{r}$ & \texttt{rev3/}\allowbreak\texttt{math500\_}\allowbreak\texttt{cap2048\_}\allowbreak\texttt{qwen3b\_*} & \MeN & 3 & 2{,}048 & 4060 & SA, SC $k{=}12$, debate, GE, HIER, raw texts (Nov.\ 2026) & Tab.~\ref{tab:confirm}, \ref{tab:trunc} \\
\bottomrule
\end{tabular}
\end{table}

\section{Original exploratory run (July matrix)}
\label{app:orig}

The GSM8K, MMLU and 60-item MATH matrices of July 2026 (two seeds, Apple M4) were
the original exploratory run, with the original HIER. Table~\ref{tab:orig} gives
the full matrix. In the main text the \RrNGsm-item, three-seed GSM8K run replaces
its GSM8K column, the \MeN-item, three-seed MATH run its MATH column, and the
repaired HIER its HIER rows; its MMLU sampling, debate and GE cells remain the
MMLU cells of Table~\ref{tab:crosstask}. On MMLU every SC $k{=}8$ versus
coordination comparison has unadjusted hierarchical $p\ge\RthPMmluMin$.
Table~\ref{tab:orig-dom} gives this run's verdicts under total tokens and under
each cost model, with the MMLU-Pro engineering matrix, the first HumanEval run and
the 200-item GSM8K run; Table~\ref{tab:cost} its cost models and the lower block of
Table~\ref{tab:equiv} its gain bounds.

\begin{table}[t]\centering\footnotesize
\caption{Original exploratory run (Apple M4, two seeds): accuracy (\%, 95\%
item-bootstrap interval) and total tokens per query. MATH SC $k{=}2,4$: November
2026 rerun; $^{\S}$one seed. \hiernote}
\label{tab:orig}
\setlength{\tabcolsep}{7pt}
\begin{tabular}{l rr rr rr}
\toprule
& \multicolumn{2}{c}{GSM8K ($n{=}80$, 640)} & \multicolumn{2}{c}{MMLU ($n{=}80$, 640)} & \multicolumn{2}{c}{MATH L1-3 ($n{=}60$, 1{,}024)} \\
\cmidrule(lr){2-3}\cmidrule(lr){4-5}\cmidrule(lr){6-7}
Config & Acc. & Tok. & Acc. & Tok. & Acc. & Tok. \\
\midrule
%
SA & 78.8 {\footnotesize[70,88]} & 386 & 65.0 {\footnotesize[54,75]} & 295 & 78.3 {\footnotesize[68,88]} & 540 \\
SC $k{=}2$ & 77.5 {\footnotesize[69,85]} & 805 & 65.6 {\footnotesize[55,75]} & 598 & \MathSctwoAcc{} {\footnotesize\MathSctwoCI} & \MathSctwoTok \\
SC $k{=}4$ & 82.5 {\footnotesize[75,89]} & 1{,}613 & 65.6 {\footnotesize[55,76]} & 1{,}199 & \MathScfourAcc{} {\footnotesize\MathScfourCI} & \MathScfourTok \\
SC $k{=}8$ & 86.2 {\footnotesize[79,92]} & 3{,}224 & 66.2 {\footnotesize[56,76]} & 2{,}394 & 86.7 {\footnotesize[78,94]} & 4{,}418 \\
SC $k{=}12$ & 85.6 {\footnotesize[78,92]} & 4{,}844 & -- & -- & 91.7$^{\S}$ {\footnotesize[83,98]} & 6{,}659 \\
\midrule
debate & 78.1 {\footnotesize[71,85]} & 4{,}873 & 63.7 {\footnotesize[54,72]} & 3{,}189 & 79.2 {\footnotesize[70,88]} & 6{,}889 \\
GE & 80.0 {\footnotesize[72,88]} & 3{,}348 & 60.0 {\footnotesize[50,70]} & 2{,}075 & 77.5 {\footnotesize[69,86]} & 5{,}010 \\
HIER\hiermark{} & 68.8 {\footnotesize[59,78]} & 2{,}238 & 58.1 {\footnotesize[49,68]} & 2{,}718 & 73.3 {\footnotesize[63,82]} & 3{,}837 \\%

\bottomrule
\end{tabular}
\end{table}

\begin{table}[!htbp]\centering\footnotesize
\caption{Verdicts of the original runs: (a) cost-matched dominance test under total
tokens (columns as in Table~\ref{tab:domination}); (b) verdicts under each cost
model (Serial: summed per-call time on the M4, not usable on MATH; Energy: measured,
first HumanEval run). HumanEval: first run, last-block extractor. $^\dagger$The
dominator's cost interval contains zero; $^{\S}$one seed; $^{\P}$not robust to
the unparsed outputs (Table~\ref{tab:code-orig}c). \hiernote}
\label{tab:orig-dom}
\setlength{\tabcolsep}{5pt}
\begin{tabular*}{\linewidth}{@{\extracolsep{\fill}}lllllc@{}}
\multicolumn{6}{@{}l}{(a) Total tokens} \\
\toprule
Task & Coord. & vs & $\Delta$Acc & $\Delta$Tok & V \\
\midrule
%
GSM8K & debate & SC $k{=}8$ & $+8.1$ {\footnotesize$[+1.2,+15.0]$} & $-1{,}648$ {\footnotesize$[-1{,}752,-1{,}546]$} & R \\
 &  & SA & $+0.6$ {\footnotesize$[-7.5,+8.8]$} & $-4{,}487$ {\footnotesize$[-4{,}717,-4{,}266]$} & C \\
 & GE & SC $k{=}8$ & $+6.2$ {\footnotesize$[+0.6,+12.5]$} & $-123$ {\footnotesize$[-260,+9]$} & R$^\dagger$ \\
 &  & SC $k{=}4$ & $+2.5$ {\footnotesize$[-3.8,+8.8]$} & $-1{,}735$ {\footnotesize$[-1{,}916,-1{,}567]$} & C \\
 & HIER\hiermark{} & SA & $+10.0$ {\footnotesize$[+1.9,+18.8]$} & $-1{,}852$ {\footnotesize$[-2{,}001,-1{,}712]$} & R \\
\midrule
GSM8K$_{200}$ & debate & SC $k{=}8$ & $+4.5$ {\footnotesize$[+0.8,+8.5]$} & $-1{,}641$ {\footnotesize$[-1{,}703,-1{,}583]$} & R \\
 &  & SA & $-5.5$ {\footnotesize$[-10.8,-0.5]$} & $-4{,}465$ {\footnotesize$[-4{,}597,-4{,}336]$} & N \\
\midrule
MATH$_{60}$ & debate & SC $k{=}12$$^{\S}$ & $+12.5$ {\footnotesize$[+4.2,+21.7]$} & $-229$ {\footnotesize$[-410,-46]$} & R \\
 &  & SC $k{=}8$ & $+7.5$ {\footnotesize$[-0.8,+15.8]$} & $-2{,}471$ {\footnotesize$[-2{,}638,-2{,}314]$} & C \\
 & GE & SC $k{=}8$ & $+9.2$ {\footnotesize$[+1.7,+17.5]$} & $-592$ {\footnotesize$[-770,-416]$} & R \\
 & HIER\hiermark{} & SA & $+5.0$ {\footnotesize$[-8.3,+17.5]$} & $-3{,}297$ {\footnotesize$[-3{,}672,-2{,}936]$} & C \\%

\midrule
%
MMLU-Pro eng. & debate & SA & $+1.0$ {\footnotesize$[-5.7,+7.7]$} & $-7{,}077$ {\footnotesize$[-7{,}555,-6{,}596]$} & C \\
 &  & SC $k{=}8$ & $+8.7$ {\footnotesize$[+2.0,+15.3]$} & $-1{,}317$ {\footnotesize$[-1{,}531,-1{,}104]$} & R \\
 & GE & SA & $-3.0$ {\footnotesize$[-10.7,+5.0]$} & $-4{,}481$ {\footnotesize$[-4{,}782,-4{,}172]$} & C \\
 & HIER\hiermark{} & SA & $-4.3$ {\footnotesize$[-12.7,+3.7]$} & $-5{,}259$ {\footnotesize$[-5{,}562,-4{,}959]$} & C \\
\midrule
HumanEval & debate & SA & $+20.1$ {\footnotesize$[+13.1,+27.1]$} & $-5{,}440$ {\footnotesize$[-5{,}661,-5{,}225]$} & R \\
 & GE & SA & $+10.7$ {\footnotesize$[+4.0,+17.1]$} & $-2{,}753$ {\footnotesize$[-2{,}904,-2{,}607]$} & R \\
 & HIER\hiermark{} & SA & $+14.9$ {\footnotesize$[+7.3,+22.9]$} & $-3{,}964$ {\footnotesize$[-4{,}157,-3{,}776]$} & R \\%

\bottomrule
\end{tabular*}

\medskip
\begin{tabular*}{\linewidth}{@{\extracolsep{\fill}}lllllll@{}}
\multicolumn{7}{@{}l}{(b) Each cost model} \\
\toprule
Task & Coord. & Total tok. & Output tok. & Price $r{=}2$ to $5$ & Serial & Energy \\
\midrule
%
GSM8K & debate & R {\scriptsize SC $k{=}8$} & C & R {\scriptsize SC $k{=}8$} & C & -- \\
 & GE & R$^\dagger$ {\scriptsize SC $k{=}8$} & C & C & C & -- \\
 & HIER\hiermark{} & R {\scriptsize SA} & R {\scriptsize SA} & R {\scriptsize SA} & R {\scriptsize SA} & -- \\
\midrule
MATH$_{60}$ & debate & R {\scriptsize SC $k{=}12$$^{\S}$} & C & C & -- & -- \\
 & GE & R {\scriptsize SC $k{=}8$} & C & C & -- & -- \\
 & HIER\hiermark{} & C & C & C & -- & -- \\
\midrule
HumanEval & debate & R {\scriptsize SA} & R {\scriptsize SA} & -- & -- & R {\scriptsize SA} \\
 & GE & R$^{\P}$ {\scriptsize SA} & R {\scriptsize SA} & -- & -- & R$^{\P}$ {\scriptsize SA} \\
 & HIER\hiermark{} & R {\scriptsize SA} & R {\scriptsize SA} & -- & -- & R {\scriptsize SA} \\%

\bottomrule
\end{tabular*}
\end{table}

\paragraph{GSM8K, 80 items.} Debate is robustly dominated by SC $k{=}8$, which
costs 1{,}648 fewer tokens per query and is 8.1 points more accurate. The single
call is cheaper still, but its accuracy is not distinguishable from debate's
($+0.6$, $[-7.5,+8.8]$). GE on GSM8K is 6.2 points less accurate than SC $k{=}8$
at a token cost that is not distinguishable ($-123$, $[-260,+9]$), and SC
$k{=}4$ is cheaper with accuracy not distinguishable. HIER is robustly dominated
by the single call on GSM8K. SC $k{=}8$ is 7.5 points above the greedy call
(86.2 vs 78.8\%; hierarchical interval $[\evGsmScSaLo,\evGsmScSaHi]$) and more
accurate than debate, GE and HIER by $+8.1$, $+6.2$ and $+17.5$ points
(unadjusted $p=\RthPGsmDeb$, $\RthPGsmGe$, $\RthPGsmHier$).

\paragraph{Cost models in the original run.} On GSM8K the point-estimate
frontier over all fourteen logged configurations is $\{$SA, SC $k{=}4$, SC
$k{=}8\}$ under total tokens, output tokens only, price-weighted tokens with
output:input price ratios from 1 to 5, and serial wall-clock time (calls issued
one at a time on one device; Table~\ref{tab:cost}). SC $k{=}8$ generates more
output tokens than debate (2{,}196 vs 1{,}959) and takes longer serially (79.0 vs
66.0\,s) but is 8.1 points more accurate; SC $k{=}4$ beats debate on both output
tokens (1{,}098) and serial time (39.1\,s) at higher point accuracy (82.5 vs
78.1\%). On output tokens the verdicts are weaker than on total tokens: SC
$k{=}4$ minus debate is $+4.4$ ($[-2.5,+11.2]$) and SC $k{=}4$ minus GE is $+2.5$
($[-3.8,+8.8]$), both not distinguishable, while the single call, cheaper in
output tokens than HIER (257 vs 743), still robustly dominates it ($+10.0$,
$[+1.9,+18.8]$). \MathOutFrontierSentence{} Under output tokens only,
\RvMathRweaken{} of the \RvMathRtot{} robust dominations on GSM8K and MATH$_{60}$
weaken to C: debate and GE on both tasks are then matched within noise by a
cheaper sampling configuration, and only HIER on GSM8K stays robustly dominated.
Price ratios from 2 to 5 keep debate and HIER robustly dominated on GSM8K and
turn GE on GSM8K and both MATH dominations into C; serial time keeps only HIER
robustly dominated. On HumanEval (first run) the verdicts are the same in tokens
and in joules. For debate on the original 60-item MATH run the bound on the gain
over SC $k{=}8$ is \EqMainMathDebUp{} points (Table~\ref{tab:equiv}), so it
excludes a gain by less than one point.

\paragraph{MATH, 60 items.} SC $k{=}8$ is 8.3 points above the greedy call on
MATH (86.7 vs 78.3\%; $[\evMathScSaLo,\evMathScSaHi]$). The gaps to debate, GE
and HIER are $+7.5$, $+9.2$ and $+13.3$ (unadjusted $p=\RthPMathDeb$,
$\RthPMathGe$, $\RthPMathHier$). The secondary item-level bootstrap, which ignores
seed variance, gives Holm-adjusted $p\le0.042$ for all six comparisons on GSM8K
and MATH. On MATH, GE is robustly dominated by SC $k{=}8$ and debate by SC
$k{=}12$, while HIER is matched within noise by the cheaper single call. The MATH
debate verdict rests on SC $k{=}12$, which ran with one seed; against the
two-seed SC $k{=}8$ it is only C (SC $k{=}8$ minus debate
\EqMathScEightMinusDeb). \MathRerunCompareSentence{} Part of the HIER loss on
GSM8K is an output without an answer: \AuHierJulNoAns{} of its \AuHierJulRecs{}
GSM8K records have none (Appendix~\ref{app:hierorig}).

\paragraph{Multiplicity, as a sensitivity check.} Every family of this run is
exploratory. As a check, Holm adjustment within the three SC $k{=}8$ versus
coordination comparisons of each task (on HumanEval also the three single-call
comparisons) gives $p=0.036$, $0.046$ and ${<}0.001$ on GSM8K and $0.096$, $0.052$
and $0.016$ on MATH. Of the \RvNR{} R verdicts on total tokens in
Table~\ref{tab:orig-dom}a,
\RvNRchangeDeclaredWord{} would not stand under Holm within that family, GE on
MATH ($p=0.052$). The others survive the adjustment or rest on comparisons outside
the family (HIER on GSM8K by the single call, debate on MATH by SC $k{=}12$).
Under a stricter Holm correction over every cheaper-sampling comparison that a
task's verdicts scan (\RvHolmMGsm{} on GSM8K, \RvHolmMMath{} on MATH,
\RvHolmMEng{} on MMLU-Pro engineering), \RvNRstandWide{} of the \RvNR{} stand; the
R verdicts for \RvHolmWideFails{} would not. With Holm correction over the
\EqNrowsWord{} rows of the original runs' gain bounds (Table~\ref{tab:equiv},
lower block, with GSM8K-200), \EqNMainExclHolm{} rows still exclude
any gain over SC $k{=}8$ (\EqMainExclHolmList), and a gain of more than
\EqMargin{} points is excluded in \EqNMainUpperHolm{} rows; it is not excluded for
\EqMainNotUpperHolmList.

\section{The original HIER beside the repaired HIER}
\label{app:hierorig}

Table~\ref{tab:hierorig} gives, for every task, the HIER of the comparator runs
(the original aggregator line) beside the repaired HIER of the main text. The
repair is one rule, fixed in the rerun protocol before any rerun record existed:
where the task's reminder asks for the template line ``The answer is P.'' with a
placeholder letter P, the aggregator's reminder gains ``with P replaced by'' the
definition of P that the task's own first-call prompt gives (``the final
number'' on GSM8K, ``the letter (A, B, C, or D) of the correct choice'' on MMLU,
the item's own letters on MMLU-Pro engineering). On MATH and HumanEval the
reminder has no placeholder, so the two are the same prompt; on MATH the records
are shared, and on HumanEval the original HIER is the first run's.

On GSM8K the repaired HIER is \RrAGsmFixMinusOrig{} points above the original on
the same \RrNGsm{} items and seeds (\RrIGsmFixMinusOrig), and records without an
answer fall from \RrNoAnsGsmOrig\% to \RrNoAnsGsmFix\%. The aggregator still
writes the literal ``The answer is N.'' in \RrTplGsmFix\% of repaired records
(\RrTplGsmOrig\% of original ones), but now usually with the number as well,
which the unchanged extractor reads. On MMLU (\RrDMmluFixMinusOrig,
\RrIMmluFixMinusOrig) and MMLU-Pro engineering (\RrDEngFixMinusOrig,
\RrIEngFixMinusOrig) the two are not detectably different; on MMLU the repaired
HIER still has no answer in \RrNoAnsMmluFix\% of records (original:
\RrNoAnsMmluOrig\%), and the MMLU comparator records were made on the M4 in July,
the repaired ones on the RTX~4060 in November. On the original GSM8K records the
cost-matched dominance verdict is the same as for the repaired HIER (robustly dominated by
the single call), and the original HIER is on the point-estimate frontier in
\RrMemOrigHier\% of resamples.

\begin{table}[!htbp]\centering\footnotesize
\caption{The original HIER (comparator runs) beside the repaired HIER of the main
text: accuracy (\%), total tokens per query, Tpl.\ (\% of records whose aggregator
output contains the unfilled template line; not logged for the July MMLU and the
matrix MMLU-Pro runs) and No ans.\ (\% of records without an answer). Last column:
repaired minus original, points, 95\% hierarchical interval (unadjusted).
HumanEval: first run against the rerun, both with the last-block extractor.}
\label{tab:hierorig}
\setlength{\tabcolsep}{3pt}
\begin{tabular}{l rrrr rrrr l}
\toprule
& \multicolumn{4}{c}{Original HIER} & \multicolumn{4}{c}{Repaired HIER} & \\
\cmidrule(lr){2-5}\cmidrule(lr){6-9}
Task ($n$, seeds) & Acc. & Tok. & Tpl. & No ans. & Acc. & Tok. & Tpl. & No ans. & Repaired $-$ original \\
\midrule
%
GSM8K (500, 3 seeds) & 61.3 & 1{,}850 & 56.5 & 22.6 & 75.3 & 1{,}878 & 41.2 & 0.8 & $+14.0$ {\footnotesize$[+10.7,+17.4]$} \\
MMLU (80, 2 seeds) & 58.1 & 2{,}718 & -- & 10.0 & 56.2 & 2{,}469 & 5.0 & 5.6 & $-1.9$ {\footnotesize$[-11.2,+7.5]$} \\
MMLU-Pro eng. (150, 2 seeds) & 31.0 & 6{,}091 & -- & 1.0 & 30.3 & 6{,}067 & 0.0 & 0.0 & $-0.7$ {\footnotesize$[-8.0,+7.0]$} \\
MATH L1-3 (238, 3 seeds) & 75.8 & 3{,}515 & -- & -- & \multicolumn{4}{c}{same prompt and records} & -- \\
HumanEval (164, 2 seeds) & 54.0 & 4{,}431 & -- & -- & 57.3 & 4{,}393 & -- & -- & $+3.4$ {\footnotesize$[-4.3,+11.0]$} \\%

\bottomrule
\end{tabular}
\end{table}

\section{Where the loss comes from}
\label{sec:mechanism}

\subsection{Flip accounting}
\label{sec:flips}

Relative to the greedy call, SC $k{=}8$ fixes 7 and breaks 1 of 80 GSM8K items in
each seed (24.5 and 4.5 of 200, seed-averaged, in the 200-item run; 6.5 and 1.5
of 60 on MATH). Voting can still discard a correct minority answer: the round-0
three-answer vote of debate was wrong while at least one agent was right on 7, 4
and 6 of 80 items (GSM8K, MATH, MMLU). The debate discussion round, measured
against its own round-0 vote, fixes 5 and breaks 8 of 80 GSM8K items. The 3B
debate rows of Table~\ref{tab:predictive} give this comparison for GSM8K, MATH and
MMLU (seed 1; $a$ is the accuracy of the round-0 three-answer vote and $\Delta$ the
change after one discussion round; the MATH traces cover the 60 matrix items and
20 more from levels 1 to 3). On each
of them the vote after discussion has a lower point estimate than the round-0
vote that debate computes anyway (at 1{,}740 of 7{,}078 tokens on MATH and 912 of 3{,}232 on
MMLU), but no interval excludes zero. On MMLU-Pro engineering, where the single
call is less accurate, the debate traces of Appendix~\ref{sec:identity} go the
other way: the discussion fixed \cpEngDebFix{} and broke \cpEngDebCor{} of
$\nItemsProEng$ items. This is the same split that
\citet{choi2025debate} make between voting and debate, here measured with token
cost at 3B parameters.

\subsection{An accounting identity and its held-out test}
\label{sec:identity}

\begin{figure}[t]\centering
\includegraphics{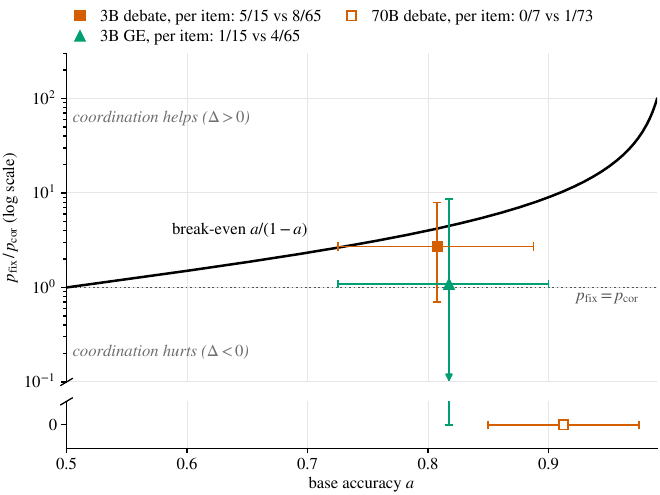}
\caption{Equation~\eqref{eq:cc-odds} as a map: above the curve
$p_{\mathrm{fix}}/p_{\mathrm{cor}} = a/(1-a)$ a step raises expected accuracy,
below it the step lowers it. Points: the GSM8K traces, 3B debate and GE and 70B
debate (Appendix~\ref{app:scale}), counted per item, with 95\% item-bootstrap
intervals; the two 3B points share $a$ and are offset by $0.005$. The strip below
the axis break shows a ratio of 0 (the 70B trace fixed no item; the lower end of
the 3B GE interval). Every point estimate lies below the curve.}
\label{fig:criterion}
\end{figure}

For any step that may flip an item's answer, with base accuracy $a$ and flip
rates $p_{\mathrm{fix}}$ (wrong to right) and $p_{\mathrm{cor}}$ (right to
wrong),
\begin{equation}
\Delta = (1-a)\,p_{\mathrm{fix}} - a\,p_{\mathrm{cor}},
\label{eq:cc}
\end{equation}
so the step helps only if
\begin{equation}
\frac{p_{\mathrm{fix}}}{p_{\mathrm{cor}}} > \frac{a}{1-a}.
\label{eq:cc-odds}
\end{equation}
With the three quantities counted on the same items, \eqref{eq:cc} reproduces the
observed change by construction (GSM8K debate: $a=0.812$,
$\Delta=(5-8)/80=-3.75$ points), so the traces fitting it is not evidence. It
shows why a step whose error signal is near chance ($p_{\mathrm{fix}}\approx
p_{\mathrm{cor}}$) loses accuracy when $a>\tfrac12$, and why a vote over
independent samples, which has no corruption step, does not pay the
$a\,p_{\mathrm{cor}}$ term. It is not a predictor. Figure~\ref{fig:criterion}
draws \eqref{eq:cc-odds} with the GSM8K trace points.

\begin{table}[t]\centering\footnotesize
\caption{(a) Per cell of the held-out test (cells and rule fixed before the trace
runs; the three GSM8K cells were traced earlier, so they are not blind to the
protocol): base accuracy $a$ (debate: the round-0 vote), items fixed and
corrupted, the step's net change $\Delta$ with 95\% item-bootstrap interval and
exact McNemar $p$ (post hoc), and the decision of the screen $a<\tfrac12$. (b) The
GSM8K traces of Figure~\ref{fig:criterion} in other units, with the ratio
$p_{\mathrm{fix}}/p_{\mathrm{cor}}$ and its 95\% item-cluster bootstrap interval.}
\label{tab:predictive}
\begin{tabular}{@{}c@{}}
\multicolumn{1}{@{}l}{(a) Cells of the held-out test} \\
\setlength{\tabcolsep}{3.2pt}%
\begin{tabular}{@{}lrrrrrrll@{}}
\toprule
Cell & $n$ & $a$ (\%) & Fixed & Corrupted & $\Delta$ (pts) & [95\% CI] & $p$ & Screen: right? \\
\midrule
GSM8K 3B debate & 80 & 81.2 & 5/15 & 8/65 & $-3.8$ & [$-12.5$, $+5.0$] & 0.58 & skip: yes \\
GSM8K 3B GE & 80 & 81.2 & 1/15 & 4/65 & $-3.8$ & [$-10.0$, $+1.2$] & 0.38 & skip: yes \\
GSM8K 70B debate & 80 & 91.2 & 0/7 & 1/73 & $-1.2$ & [$-3.8$, $0.0$] & 1.00 & skip: yes \\
MATH 3B debate & 80 & 83.8 & 2/13 & 6/67 & $-5.0$ & [$-12.5$, $+1.2$] & 0.29 & skip: yes \\
MATH 3B GE & 80 & 78.8 & 6/17 & 5/63 & $+1.2$ & [$-7.5$, $+8.8$] & 1.00 & skip: no \\
MMLU 3B debate & 80 & 62.5 & 4/30 & 9/50 & $-6.2$ & [$-15.0$, $+2.5$] & 0.27 & skip: yes \\
MMLU 3B GE & 80 & 65.0 & 4/28 & 9/52 & $-6.2$ & [$-15.0$, $+2.5$] & 0.27 & skip: yes \\
Eng. 3B debate & 150 & 32.0 & 18/102 & 16/48 & $+1.3$ & [$-6.0$, $+8.7$] & 0.86 & adopt: yes \\
Eng. 3B GE & 150 & 30.0 & 17/105 & 13/45 & $+2.7$ & [$-4.0$, $+10.0$] & 0.58 & adopt: yes \\
\midrule
$a>\tfrac12$, pooled (7 cells) & 560 & 77.7 & 22/125 & 42/435 & $-3.6$ & [$-6.6$, $-0.5$] & & skip: 6 of 7 \\
$a<\tfrac12$, pooled (2 cells) & 300 & 31.0 & 35/207 & 29/93 & $+2.0$ & [$-3.7$, $+7.3$] & & adopt: 2 of 2 \\
\midrule
\multicolumn{9}{@{}p{0.97\linewidth}@{}}{Run-to-run reference, engineering task (final accuracy of the same configuration, same items and seed derivation): debate 33.3\% (Apple~M4 trace run) against 22.0\% and 29.3\% (RTX~4060, seeds 1 and 2); GE 32.7\% against 30.0\% and 29.3\%; final answers matching across the two machines: 35\% (GE) and 36\% (debate).} \\
\bottomrule
\end{tabular}%

\end{tabular}

\medskip
\setlength{\tabcolsep}{5pt}
\begin{tabular}{@{}lrrrl@{}}
\multicolumn{5}{@{}l}{(b) GSM8K traces in other units} \\
\toprule
Unit & Fixed / wrong & Corrupted / right & $p_{\mathrm{fix}}/p_{\mathrm{cor}}$ & 95\% interval \\
\midrule
%
3B debate, per item & 5 / 15 & 8 / 65 & 2.7 & [0.7, 7.9] \\
3B GE, per item & 1 / 15 & 4 / 65 & 1.1 & [0.0, 8.7] \\
3B GE, per revision opportunity & 1 / 31 & 4 / 129 & 1.0 & [0.0, 9.4] \\
70B debate, per item & 0 / 7 & 1 / 73 & 0.0 & [0.0, 0.0] \\
70B debate, per agent & 2 / 22 & 4 / 218 & 5.0 & [0.0, $\infty$] \\%

\bottomrule
\end{tabular}
\end{table}

\paragraph{The held-out test.} Equation~\eqref{eq:cc} can be used as a
decision rule: estimate $a$, $p_{\mathrm{fix}}$ and $p_{\mathrm{cor}}$ on a small
labeled pilot of a candidate workflow and adopt the step only if
\eqref{eq:cc-odds} holds. We tested this on held-out items under a protocol
committed to the project repository before the new trace runs (commit \texttt{0e2d5238},
12 Oct 2026, 10:14 UTC); the held-out trace records were first committed in
\texttt{a48c4516} (13 Oct 2026, 03:59 UTC), and the protocol's run log puts the
first model call at 10:17 UTC. Commit times are set by the author's machine; the
protocol was not lodged with an external registry. Debate and GE were
traced on MATH ($80$ items), MMLU ($80$) and MMLU-Pro engineering ($150$) on the
Apple M4 with the matrix prompts, caps and seed derivation; with the GSM8K traces
above and the 70B debate traces this gives $\cpNcells$ task, model and workflow
cells and $\cpNitems$ item traces (Table~\ref{tab:predictive}). Only the six
MATH, MMLU and MMLU-Pro cells were run after the protocol was committed; the
three GSM8K cells (3B debate and GE, 70B debate) had been traced before it, so
they were not blind to it. Over $\cpNsplits$
random splits per cell into a $\cpM$-item pilot and a held-out rest
(Appendix~\ref{app:criterion}), plugging the pilot estimates into \eqref{eq:cc}
chose correctly in $\cpAccRone\%$ of decisions, against $\cpAccNever\%$ for never
adopting the step, and its predicted change missed the held-out change by
$\cpMaeRone$ points on average against $\cpMaeZero$ for predicting no change. A
transfer rule that measures only $a$ on the new task and takes
$p_{\mathrm{fix}}$ and $p_{\mathrm{cor}}$ from the other tasks decided correctly
in $\cpAccRtwo\%$ of splits, and a screen on the pilot's $a<\tfrac12$ alone in
$\cpAccRthree\%$. On the six blind cells alone the plug-in rule chose correctly
in $\cpNewAccRone\%$ of decisions, against $\cpNewAccNever\%$ for never
adopting.

Only the base-accuracy screen was supported, and only in one direction. The
step lost accuracy in $\cpNhighANeg$ of the $\cpNhighA$ cells with $a>\tfrac12$
(all at $a\ge\cpGapHi$; pooled $\cpHighADelta$ points,
$[\cpHighADeltaLo,\cpHighADeltaHi]$, a post hoc estimate that includes the
three cells not blind to the protocol; on the $\cpHighABlindCells$ of those cells
that were blind to it, $\cpHighABlindDelta$,
$[\cpHighABlindDeltaLo,\cpHighABlindDeltaHi]$, and over all
\EqCpBlindAllCells{} blind cells \EqCpBlindAllDelta). The one
miss is GE on MATH ($\cpMathGeDelta$ points, $[\cpMathGeDeltaLo,
\cpMathGeDeltaHi]$). The two engineering cells at $a\le\cpGapLo$ gained
$\cpEngDebDelta$ and $\cpEngGeDelta$ points, within run-to-run noise (the same
debate configuration on the same items ranged over $\cpEngDebRunSpread$ points
across runs). No cell has $a$ between $\cpGapLo$ and $\cpGapHi$, so the data place
a break-even base accuracy only in that range; $\tfrac12$ is the value
\eqref{eq:cc-odds} gives when $p_{\mathrm{fix}}=p_{\mathrm{cor}}$. Pooled over all
$\cpNcells$ cells the step's net change is $\cpPoolAllDelta$ points
$[\cpPoolAllDeltaLo,\cpPoolAllDeltaHi]$, an interval that includes zero
(Table~\ref{tab:S-splits}b). No single cell's interval excludes zero. Every
cell of the three main tasks has $a\ge0.625$ and the MATH sample is levels 1 to
3, so the low-base-accuracy regime in which \eqref{eq:cc} allows coordination to
pay is tested here only by the two engineering cells.

\section{Studies compared with this one}
\label{supp:positioning}

Table~\ref{tab:positioning} compares nine earlier studies with this one, each as it
reports itself (Section~\ref{sec:related}).

\begin{table}[t]\centering\scriptsize
\caption{Studies that compare multi-agent workflows with cheaper baselines at
reported cost, as each reports itself (checked against the cited versions, last on
21 Nov 2026). SC: self-consistency or voting; DEB: debate; CR: critique and
revision; PE: planner-executor. \citet{wang2024tokeneconomies} and
\citet{choi2025debate}, discussed in the text, are not tabulated.}
\label{tab:positioning}
\renewcommand{\arraystretch}{1.1}
\setlength{\tabcolsep}{3pt}
%
\begin{tabular}{@{}>{\raggedright\arraybackslash\hspace{0pt}}p{0.10\linewidth}
>{\raggedright\arraybackslash\hspace{0pt}}p{0.12\linewidth}
>{\raggedright\arraybackslash\hspace{0pt}}p{0.15\linewidth}
>{\raggedright\arraybackslash\hspace{0pt}}p{0.08\linewidth}
>{\raggedright\arraybackslash\hspace{0pt}}p{0.12\linewidth}
>{\raggedright\arraybackslash\hspace{0pt}}p{0.12\linewidth}
>{\raggedright\arraybackslash\hspace{0pt}}p{0.11\linewidth}
>{\raggedright\arraybackslash\hspace{0pt}}p{0.09\linewidth}@{}}
\toprule
Work & Models & Cost measure; matched-cost comparison & Local hardware &
Workflows & Answer-change analysis & Code or engineering task & Released \\
\midrule
\citet{kapoor2024agents} & GPT-3.5, GPT-4, Llama-3 8B/70B, all through APIs &
US dollars from API prices; Pareto frontier in dollars & No (no GPU used) &
CR (Reflexion, LDB, LATS), retry and escalation baselines & None reported & HumanEval
with tests & Code \\
\addlinespace
\citet{smit2024mad} & GPT-3.5 (GPT-4, Mixtral on one task), APIs & Dollars,
API calls, tokens, time; accuracy-cost scatter, not matched & No (APIs) &
DEB (three protocols), SC, ensembling & Counts of agents that change answers,
not split by direction & No (medical and science QA) & Code \\
\addlinespace
\citet{chen2024morecalls} & GPT-3.5, API & Number of calls; no cost & No (API) &
SC (vote, filter-vote), swept over calls & Analysis of voting by query difficulty &
No & Promised \\
\addlinespace
\citet{rethinkingmas2026} & GPT-4o-mini, Claude-3.5-Haiku, Qwen-3 8B & Dollar
token cost, simulated cache; Pareto on one task & Not stated & SC ($k{=}5$),
searched multi-agent workflows & None reported & HumanEval, MBPP & Not stated \\
\addlinespace
\citet{whynotboth2025} & Gemini, GPT, Llama 8B/70B, mostly APIs & Weighted
prefill and decode tokens; no matched-cost frontier & Not stated & DEB, PE
(HyperAgent, TDAG), role pipelines, routing & Per-item win/tie counts between
single and multi-agent & Code benchmarks (HumanEval to SWE-bench) & Not stated \\
\addlinespace
\citet{tran2026single} & Qwen3-30B-A3B, DeepSeek-R1-Distill-Llama-70B, Gemini-2.5
Flash and Pro & Thinking tokens; one global budget matched across architectures &
Not stated & PE (sequential, subtask-parallel), DEB, parallel roles, ensemble with
judge & None reported & No (FRAMES, MuSiQue) & Not stated \\
\addlinespace
\citet{fu2026moreagents} & GPT-4.1 (Qwen3-32B, GLM-5 in checks) & Recorded tokens
per instance; not budget-matched (shared step limits) & Not stated (API) &
BenchAgent single-agent core against PE (Jarvis), DEB (LLM-Debate, ChatEval),
AutoGen, CAMEL, EvoAgent & Correct-to-incorrect and incorrect-to-correct counts
(ChatEval, GSM8K) & HumanEval, MBPP with tests & Code \\
\addlinespace
\citet{mirzaei2026sample} & Qwen2.5-1.5B, 3B, 7B Instruct, 8-bit (llama.cpp) &
Generated tokens; each method against SC at its own measured cost & Yes (CPU
only) & SC, DEB, CR (Self-Refine, Reflexion), best-of-$N$ & None reported & No
(GSM8K, MATH-500) & Code, prompts, generations \\
\addlinespace
\citet{ferreira2026beyond} & 23 open-weight models, 0.6B to 109B & Generation
count matched; tokens and time reported & Yes (two RTX 3090; L40, A100 cluster)
& DEB (homogeneous, persona, mixed-model), SC & Helpful and harmful answer flips
& No & Code, scored outputs \\
\addlinespace
This study & Qwen2.5-3B (7B, Llama-3.2-3B, Gemma-2-2B, Llama-3.3-70B probes) &
Exact per-call total and output tokens, price-weighted tokens (break-even price
ratio), serial time, GPU energy measured on code and modeled; cost-matched
dominance test & Apple M4 laptop, RTX 4060 & SC ($k{=}2$ to $12$), DEB, CR, PE &
Corrections versus corruptions, condition \eqref{eq:cc-odds} tested out of sample
& HumanEval with tests; MMLU-Pro engineering & GitHub (see Data and code) \\
\bottomrule
\end{tabular}%

\end{table}

\section{Cost models, cost tails, latency and throughput}
\label{supp:costtables}

Table~\ref{tab:cost}a gives the cost models of the original run, discussed in
Appendix~\ref{app:orig}, and Table~\ref{tab:cost}b the per-item cost tails and the
idealized critical path on GSM8K. Per-item costs are moderately dispersed
(coefficient of variation 0.23 to 0.33), and at the 95th percentile SC $k{=}8$
(4{,}494 tokens) stays below debate (6{,}745) and GE (5{,}413).
Table~\ref{tab:throughput} gives the throughput each configuration reached on the
hardware it ran on, from the logged per-query latency (queries per hour are
3{,}600 divided by the mean latency; output tokens per second include prompt
processing). On the $\thrMatchedN$ GSM8K items run on both machines, the RTX~4060
served $\thrSpeedLo$ to $\thrSpeedHi$ times as many queries per hour as the Apple
M4 for the same configuration. These are single sequential streams; the MATH block
is at the earlier 640 cap.

\begin{table}[!htbp]\centering\footnotesize
\caption{Cost measurements. (a) Original run on the Apple M4: accuracy (\%), total
and output tokens and serial seconds per query (summed per-call latency, calls one
at a time; not shown for MATH, part of whose seed 2 ran on a shared machine);
$^{\S}$one seed. (b) GSM8K cost tails and latency: Par.\ is the idealized critical
path (workflow depth times mean per-call latency), an estimate, not a measurement.}
\label{tab:cost}
\setlength{\tabcolsep}{6pt}
\begin{tabular}{@{}l rrrr rr@{}}
\multicolumn{7}{@{}l}{(a) Cost models, original run} \\
\toprule
& \multicolumn{4}{c}{GSM8K ($n{=}80$)} & \multicolumn{2}{c}{MATH ($n{=}60$, 1{,}024 cap)} \\
\cmidrule(lr){2-5}\cmidrule(lr){6-7}
Config & Acc. & Total & Out & Serial s & Acc. & Out \\
\midrule
%
SA & 78.8 & 386 & 257 & 9.1 & 78.3 & 441 \\
SC $k{=}2$ & 77.5 & 805 & 548 & 16.2 & \MathSctwoAcc & \MathSctwoOut \\
SC $k{=}4$ & 82.5 & 1{,}613 & 1{,}098 & 39.1 & \MathScfourAcc & \MathScfourOut \\
SC $k{=}8$ & 86.2 & 3{,}224 & 2{,}196 & 79.0 & 86.7 & 3{,}628 \\
SC $k{=}12$ & 85.6 & 4{,}844 & 3{,}301 & 137.0 & 91.7$^{\S}$ & 5{,}475 \\
\midrule
debate & 78.1 & 4{,}873 & 1{,}959 & 66.0 & 79.2 & 3{,}100 \\
GE & 80.0 & 3{,}348 & 1{,}199 & 44.9 & 77.5 & 2{,}001 \\
HIER & 68.8 & 2{,}238 & 743 & 24.6 & 73.3 & 1{,}565 \\%

\bottomrule
\end{tabular}

\medskip
\setlength{\tabcolsep}{4pt}
\begin{tabular}{@{}c@{}}
\multicolumn{1}{@{}l}{(b) Cost tails and latency, GSM8K} \\
%
\begin{tabular}{lrrrrrr}
\toprule
Config & Tokens & Serial\,s & Par.\,s & Depth & p95 tok & CV \\
\midrule
SA           & 386  & 9.1  & 9.1  & 1 & 561  & 0.25 \\
SC $k{=}8$   & 3{,}224 & 79.0 & 9.9  & 1 & 4{,}494 & 0.25 \\
debate       & 4{,}873 & 66.0 & 22.0 & 2 & 6{,}745 & 0.23 \\
GE ($R{=}2$) & 3{,}348 & 44.9 & 44.9 & 5 & 5{,}413 & 0.33 \\
HIER         & 2{,}238 & 24.6 & 14.7 & 3 & 3{,}730 & 0.32 \\
\bottomrule
\end{tabular}%

\end{tabular}

\end{table}

\begin{table}[!htbp]\centering\footnotesize
\caption{Throughput of one sequential request stream per configuration and
hardware, from the logged per-query latency.}
\label{tab:throughput}
\renewcommand{\arraystretch}{0.95}
%
\begin{tabular}{@{}lrrrrr@{}}
\toprule
Configuration & Calls/query & s/query & Queries/h & Output tok/s & Total tok/s \\
\midrule
\multicolumn{6}{@{}l}{\emph{Apple M4}: GSM8K, 640-token cap} \\
\quad SA & 1.0 & 9.1 & 395 & 28.2 & 42.4 \\
\quad SC $k{=}2$ & 2.0 & 16.2 & 222 & 33.8 & 49.7 \\
\quad SC $k{=}4$ & 4.0 & 39.1 & 92 & 28.1 & 41.3 \\
\quad SC $k{=}8$ & 8.0 & 79.0 & 46 & 27.8 & 40.8 \\
\quad debate & 6.0 & 66.0 & 55 & 29.7 & 73.9 \\
\quad GE & 5.0 & 44.9 & 80 & 26.7 & 74.5 \\
\quad HIER & 5.0 & 24.6 & 147 & 30.2 & 91.1 \\
\addlinespace
\multicolumn{6}{@{}l}{\emph{Apple M4}: MATH, 640-token cap} \\
\quad SA & 1.0 & 15.2 & 236 & 27.6 & 34.1 \\
\quad SC $k{=}2$ & 2.0 & 25.2 & 143 & 34.1 & 41.9 \\
\quad SC $k{=}4$ & 4.0 & 55.4 & 65 & 31.2 & 38.4 \\
\quad SC $k{=}8$ & 8.0 & 97.3 & 37 & 35.4 & 43.6 \\
\quad debate & 6.0 & 94.4 & 38 & 30.5 & 68.5 \\
\quad GE & 5.0 & 72.6 & 50 & 26.5 & 66.6 \\
\quad HIER & 5.0 & 50.9 & 71 & 30.2 & 74.5 \\
\addlinespace
\multicolumn{6}{@{}l}{\emph{Apple M4}: MMLU, 640-token cap} \\
\quad SA & 1.0 & 3.4 & 1{,}058 & 32.0 & 86.7 \\
\quad SC $k{=}2$ & 2.0 & 6.3 & 576 & 36.1 & 95.7 \\
\quad SC $k{=}4$ & 4.0 & 12.7 & 284 & 35.8 & 94.5 \\
\quad SC $k{=}8$ & 8.0 & 28.0 & 129 & 32.4 & 85.6 \\
\quad debate & 6.0 & 39.7 & 91 & 24.0 & 80.3 \\
\quad GE & 5.0 & 19.8 & 182 & 26.0 & 105.0 \\
\quad HIER & 5.0 & 28.3 & 127 & 28.7 & 96.0 \\
\addlinespace
\multicolumn{6}{@{}l}{\emph{RTX 4060}: GSM8K ($n{=}200$), 640-token cap} \\
\quad SA & 1.0 & 3.1 & 1{,}144 & 86.5 & 127.3 \\
\quad SC $k{=}8$ & 8.0 & 23.4 & 154 & 93.7 & 137.6 \\
\quad debate & 6.0 & 21.1 & 171 & 93.4 & 230.8 \\
\addlinespace
\multicolumn{6}{@{}l}{\emph{RTX 4060}: MMLU-Pro eng., 1{,}024-token cap} \\
\quad SA & 1.0 & 5.8 & 624 & 79.8 & 144.2 \\
\quad SC $k{=}2$ & 2.0 & 11.5 & 314 & 81.6 & 146.5 \\
\quad SC $k{=}4$ & 4.0 & 22.1 & 163 & 80.7 & 148.1 \\
\quad SC $k{=}8$ & 8.0 & 45.2 & 80 & 80.1 & 145.9 \\
\quad debate & 6.0 & 35.1 & 102 & 77.7 & 225.1 \\
\quad GE & 5.0 & 19.7 & 183 & 78.0 & 270.0 \\
\quad HIER & 5.0 & 24.0 & 150 & 86.2 & 254.0 \\
\addlinespace
\multicolumn{6}{@{}l}{\emph{RTX 4060}: HumanEval, 1{,}024-token cap} \\
\quad SA & 1.0 & 2.8 & 1{,}266 & 95.4 & 164.1 \\
\quad SC $k{=}2$ & 2.0 & 5.8 & 621 & 95.3 & 162.7 \\
\quad SC $k{=}4$ & 4.0 & 11.6 & 310 & 95.3 & 162.6 \\
\quad SC $k{=}8$ & 8.0 & 23.4 & 154 & 95.3 & 162.1 \\
\quad debate & 6.0 & 25.5 & 141 & 91.1 & 232.1 \\
\quad GE & 5.0 & 10.5 & 342 & 91.6 & 305.7 \\
\quad HIER & 5.0 & 19.3 & 187 & 89.7 & 229.7 \\
\bottomrule
\end{tabular}%

\end{table}

\section{Two further tasks: engineering questions and code}
\label{supp:extra}

\begin{table}[t]\centering\small
\caption{Cost-matched dominance test on the two RTX~4060 tasks against every
cheaper sampling configuration (columns and V as in Table~\ref{tab:domination}).
MMLU-Pro engineering: matrix run, repaired HIER; HumanEval: the rerun,
entry-block extractor (first run and original HIER: Table~\ref{tab:orig-dom}).}
\label{tab:extra}
\setlength{\tabcolsep}{5pt}
\begin{tabular}{lllllc}
\toprule
Task & Coord. & vs & $\Delta$Acc & $\Delta$Tok & V \\
\midrule
%
MMLU-Pro eng. & debate & SA & $+1.0$ {\footnotesize$[-5.7,+7.7]$} & $-7{,}077$ {\footnotesize$[-7{,}555,-6{,}596]$} & C \\
 &  & SC $k{=}2$ & $+3.0$ {\footnotesize$[-4.3,+10.0]$} & $-6{,}230$ {\footnotesize$[-6{,}659,-5{,}799]$} & C \\
 &  & SC $k{=}4$ & $+5.0$ {\footnotesize$[-2.0,+12.0]$} & $-4{,}641$ {\footnotesize$[-4{,}972,-4{,}307]$} & C \\
 &  & SC $k{=}8$ & $+8.7$ {\footnotesize$[+2.0,+15.3]$} & $-1{,}317$ {\footnotesize$[-1{,}531,-1{,}104]$} & R \\
 & GE & SA & $-3.0$ {\footnotesize$[-10.7,+4.7]$} & $-4{,}481$ {\footnotesize$[-4{,}782,-4{,}172]$} & C \\
 &  & SC $k{=}2$ & $-1.0$ {\footnotesize$[-8.3,+6.3]$} & $-3{,}635$ {\footnotesize$[-3{,}891,-3{,}371]$} & C \\
 &  & SC $k{=}4$ & $+1.0$ {\footnotesize$[-5.7,+7.7]$} & $-2{,}045$ {\footnotesize$[-2{,}252,-1{,}838]$} & C \\
 & HIER & SA & $-3.7$ {\footnotesize$[-11.3,+4.0]$} & $-5{,}235$ {\footnotesize$[-5{,}532,-4{,}941]$} & C \\
 &  & SC $k{=}2$ & $-1.7$ {\footnotesize$[-9.7,+6.0]$} & $-4{,}388$ {\footnotesize$[-4{,}662,-4{,}126]$} & C \\
 &  & SC $k{=}4$ & $+0.3$ {\footnotesize$[-7.3,+8.0]$} & $-2{,}798$ {\footnotesize$[-3{,}064,-2{,}549]$} & C \\
\midrule
HumanEval & debate & SA & $+7.0$ {\footnotesize$[+0.6,+13.4]$} & $-5{,}547$ {\footnotesize$[-5{,}766,-5{,}327]$} & R \\
 &  & SC $k{=}2$ & $+5.8$ {\footnotesize$[0.0,+11.9]$} & $-5{,}066$ {\footnotesize$[-5{,}267,-4{,}866]$} & C \\
 &  & SC $k{=}4$ & $+6.7$ {\footnotesize$[+0.6,+12.8]$} & $-4{,}105$ {\footnotesize$[-4{,}270,-3{,}941]$} & R \\
 &  & SC $k{=}8$ & $+6.7$ {\footnotesize$[+0.9,+12.8]$} & $-2{,}170$ {\footnotesize$[-2{,}282,-2{,}058]$} & R \\
 & GE & SA & $+0.6$ {\footnotesize$[-5.5,+6.7]$} & $-2{,}727$ {\footnotesize$[-2{,}875,-2{,}585]$} & C \\
 &  & SC $k{=}2$ & $-0.6$ {\footnotesize$[-5.8,+4.9]$} & $-2{,}246$ {\footnotesize$[-2{,}374,-2{,}122]$} & C \\
 &  & SC $k{=}4$ & $+0.3$ {\footnotesize$[-4.9,+5.8]$} & $-1{,}285$ {\footnotesize$[-1{,}379,-1{,}196]$} & C \\
 & HIER & SA & $+4.9$ {\footnotesize$[-3.0,+13.1]$} & $-3{,}917$ {\footnotesize$[-4{,}109,-3{,}720]$} & C \\
 &  & SC $k{=}2$ & $+3.7$ {\footnotesize$[-3.7,+11.0]$} & $-3{,}436$ {\footnotesize$[-3{,}617,-3{,}249]$} & C \\
 &  & SC $k{=}4$ & $+4.6$ {\footnotesize$[-2.7,+11.9]$} & $-2{,}475$ {\footnotesize$[-2{,}639,-2{,}310]$} & C \\
 &  & SC $k{=}8$ & $+4.6$ {\footnotesize$[-2.4,+11.9]$} & $-540$ {\footnotesize$[-698,-379]$} & C \\%

\bottomrule
\end{tabular}
\end{table}

\subsection{MMLU-Pro engineering}
\label{sec:proeng}

\begin{table}[t]\centering\footnotesize
\caption{The two RTX~4060 tasks per configuration. (a) MMLU-Pro engineering
matrix run ($n{=}\nItemsProEng$, up to ten options, chance $\chanceProEng\%$;
original HIER): accuracy (95\% item-bootstrap interval), tokens per query,
unparsed outputs (\% of records) and the share of seed-aware resamples in which
the configuration is Pareto-optimal. (b) HumanEval rerun: pass@1 under the
entry-block (v2, primary) and last-block (v1) extractors on the same outputs,
tokens per query, and \% of final-round outputs without a parseable program.}
\label{tab:extra-acc}
\begin{tabular}{@{}c@{}}
\multicolumn{1}{@{}l}{(a) MMLU-Pro engineering} \\
%
\begin{tabular}{l r r r r}
\toprule
Config & Acc. [95\% CI] & Tok. & Unparsed & Pareto-optimal \\
\midrule
SA & 26.7 {\footnotesize[20,34]} & 832 & 0.7 & 100\% \\
SC $k{=}2$ & 28.7 {\footnotesize[23,34]} & 1{,}679 & 0.0 & 70\% \\
SC $k{=}4$ & 30.7 {\footnotesize[24,37]} & 3{,}269 & 0.0 & 65\% \\
SC $k{=}8$ & 34.3 {\footnotesize[28,41]} & 6{,}592 & 0.0 & 67\% \\
GE & 29.7 {\footnotesize[24,36]} & 5{,}314 & 1.0 & 29\% \\
HIER & 31.0 {\footnotesize[25,37]} & 6{,}091 & 1.0 & 38\% \\
debate & 25.7 {\footnotesize[20,32]} & 7{,}909 & 0.3 & 0\% \\
\bottomrule
\end{tabular}%

\end{tabular}

\medskip
\setlength{\tabcolsep}{4pt}
\begin{tabular}{@{}l rr rr rr@{}}
\multicolumn{7}{@{}l}{(b) HumanEval rerun} \\
\toprule
& \multicolumn{2}{c}{Pass@1 [95\% CI]} & & & \multicolumn{2}{c}{No prog.\ (\%)} \\
\cmidrule(lr){2-3}\cmidrule(lr){6-7}
Config & v2 & v1 & Tok. & Out & v2 & v1 \\
\midrule
%
SA & 67.7 {\footnotesize[60,74]} & 67.7 {\footnotesize[60,74]} & 476 & 281 & 0.0 & 0.0 \\
SC $k{=}2$ & 66.5 {\footnotesize[60,73]} & 64.3 {\footnotesize[58,70]} & 957 & 566 & -- & -- \\
SC $k{=}4$ & 67.4 {\footnotesize[61,74]} & 65.9 {\footnotesize[59,72]} & 1{,}918 & 1{,}137 & -- & -- \\
SC $k{=}8$ & 67.4 {\footnotesize[61,74]} & 65.5 {\footnotesize[59,72]} & 3{,}853 & 2{,}291 & 0.3 & 0.9 \\
debate & 60.7 {\footnotesize[54,67]} & 52.1 {\footnotesize[46,58]} & 6{,}023 & 2{,}387 & 0.2 & 23.8 \\
GE & 67.1 {\footnotesize[61,73]} & 58.5 {\footnotesize[52,65]} & 3{,}203 & 947 & 0.3 & 9.4 \\
HIER & 62.8 {\footnotesize[56,69]} & 57.3 {\footnotesize[51,64]} & 4{,}393 & 1{,}712 & 0.0 & 7.0 \\%

\bottomrule
\end{tabular}
\end{table}

\begin{figure}[ht]\centering
\includegraphics{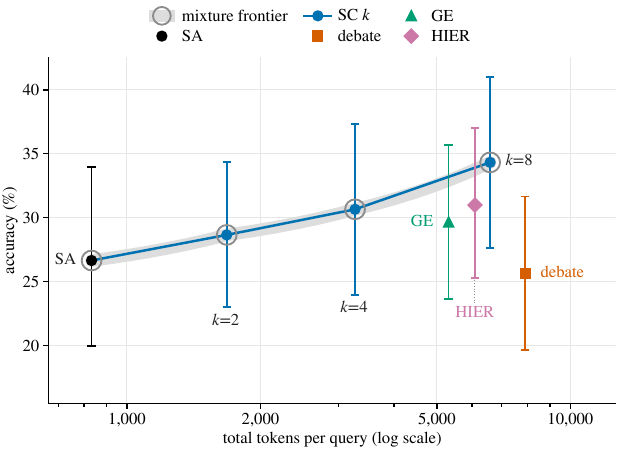}
\caption{MMLU-Pro engineering matrix run ($n{=}\nItemsProEng$,
$\capProEng$-token cap; original HIER): accuracy (95\% item-bootstrap interval)
against tokens per query. Grey band and rings: the mixture frontier
(\mixFrontierProEng). HIER is in the non-dominated set of measured configurations
(\frontierProEng) but lies $\hierMixGapProEng$ points below the mixture frontier.}
\label{fig:proeng}
\end{figure}

Table~\ref{tab:extra-acc}a gives the seven configurations of the matrix run (with
the original HIER) on $\nItemsProEng$ engineering items (1{,}024 cap; at most $\unparsedMaxProEng\%$ unparsed outputs per
configuration). Base accuracy is low: $\accSAProEng\%$ for the single call.
SC $k{=}8$ reaches $\accSCEightProEng\%$ ($\scDeltaProEng$ points over the
single call, $[\ciLoScSaProEng,\ciHiScSaProEng]$, at $\tokRatioSCSAProEng$ times
its tokens). That comparison comes from one run with one greedy seed, was not
repeated. Against the coordination workflows,
SC $k{=}8$ is more accurate than debate ($\deltaDebateProEng$ points,
$[\ciLoDebateProEng,\ciHiDebateProEng]$, unadjusted $p{=}\RthPEngDeb$) and
cheaper ($\tokSCEightProEng$ vs $\tokDebateProEng$ tokens), so debate is
robustly dominated in this run. The gaps to GE ($\deltaGeProEng$,
$p{=}\RthPEngGe$) and to the repaired HIER (\RrDEngSceightMinusHier,
\RrPEngSceightMinusHier; original HIER $\deltaHierProEng$, $p{=}\RthPEngHier$)
are not distinguishable, and both are matched within noise by the cheaper single
call (Table~\ref{tab:extra}). On point estimates the original HIER is not
dominated by any single measured configuration, but it lies $\hierMixGapProEng$
points below the frontier reached by mixing SC budgets (Figure~\ref{fig:proeng});
the repaired HIER (\RrEngHierAcc\% at \RrEngHierTok{} tokens) is dominated on
point estimates by SC $k{=}4$ (\RrEngScfourAcc\% at \RrEngScfourTok).

The debate result is the least stable in the paper. A single-seed rerun of
debate on the Apple M4, made for the held-out test of
Appendix~\ref{sec:identity} on the same items with the same prompts, cap and seed
derivation (but different hardware and runtime), reached
$\cpEngDebTrFinal\%$, against $\cpEngDebMxSone\%$ and $\cpEngDebMxStwo\%$ for the
two matrix seeds, and its final answers matched only $\cpEngDebAgree\%$ of the
matrix's first-seed answers. SC was not rerun, so this is not a paired
comparison, but at the rerun's accuracy debate would be close to SC $k{=}8$. We
therefore do not count the engineering debate gap as an established ordering.

\subsection{Code: the rerun with both extractors}
\label{sec:code}

\begin{figure}[!htbp]\centering
\includegraphics{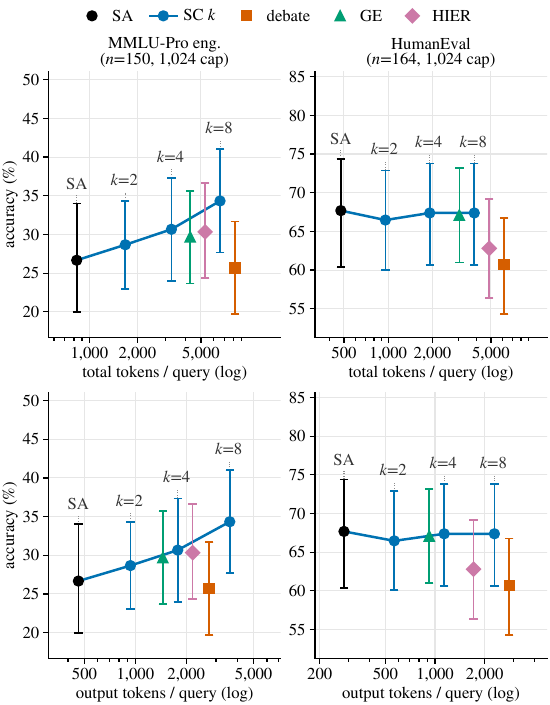}
\caption{MMLU-Pro engineering (matrix run, repaired HIER) and HumanEval (rerun,
entry-block extractor), drawn as Figure~\ref{fig:frontier}: accuracy against
total tokens (top) and output tokens (bottom) per query, 95\% item-bootstrap
intervals.}
\label{fig:frontier-extra}
\end{figure}

The rerun protocol (\texttt{protocols/REV3\_RERUN\_PROTOCOL.md}) reran HumanEval
with the same prompts, workflows, cap and seeds as the first run, with every
call's text logged, and fixed a new program extractor before any rerun output
existed (Table~\ref{tab:extra-acc}b; SC $k{=}2,4$ are the votes over the first
$k$ samples of each SC $k{=}8$ record). The old one takes the last fenced code block (or, if the output has
none, the whole text). The new one takes, among all fenced blocks, the last one
that parses and defines the entry function at top level, and otherwise falls
back to the old choice; program assembly, normalization, votes and scoring are
unchanged, so the two differ only when the last block does not define the entry
function and an earlier one does. Generation does not depend on the extractor,
so one run serves both. The rerun ran on the six-slot server and measured no
energy; programs were scored by the harness sandbox on the Apple M4 (the first
run's container scores replicated on that sandbox). No call reached the 4{,}096
window (largest \RrHeCtxMax{} tokens).

\paragraph{What the extractors read.} Over the \RrHeFinalOutputs{} final-round
outputs, the new extractor finds a program in \RrHeParsedNew{} where the old one
found none and selects a different program in \RrHeProgChanged{} (including
those). Final debate agents lacked a parseable program in \RrHeDebNoProgOne\% of
outputs under the old extractor (\HePsDebPct\% in the first run) and
\RrHeDebNoProgTwo\% under the new one; SC samples in \RrHeSceightNoProgOne\% and
\RrHeSceightNoProgTwo\%. Final calls reached the cap in at most
\RrHeDebCap\% of outputs (debate). The correctness of a record changes between
extractors in \RrHeDebChanges{} debate, \RrHeGeChanges{} GE, \RrHeHierChanges{}
HIER and \RrHeSceightChanges{} SC $k{=}8$ records and in no single-call record;
accuracy under the old extractor minus the new is \RrHeVdiffDeb{} points for
debate, \RrHeVdiffGe{} for GE, \RrHeVdiffHier{} for HIER and \RrHeVdiffSceight{}
for SC $k{=}8$ (each workflow's v1 minus v2 interval excludes zero; SC $k{=}8$'s
does not).

\paragraph{Verdicts.} Under the new extractor (Table~\ref{tab:extra}), debate is
robustly dominated by the single call, SC $k{=}4$ and SC $k{=}8$, and GE and HIER
are matched within noise by cheaper sampling; in the confirmatory tests
(Table~\ref{tab:confirm}) only debate's interval excludes zero (unadjusted), and
none has a Holm-adjusted $p$ below 0.05 (debate: \RrCTwoHolm). Under the old extractor, on the same outputs, every coordination workflow
is robustly dominated by the single call (debate by every sampling
configuration, GE by the single call and SC $k{=}4$, HIER by the single call, SC
$k{=}4$ and SC $k{=}8$), as in the first run. With the old extractor the rerun
reproduces the first run: first run minus rerun is between \RrHeOldMinusNewDeb{}
and \RrHeOldMinusNewSa{} points per configuration, every interval including
zero.

\subsection{Code: the first run, with measured energy}
\label{sec:code-orig}

\begin{table}[t]\centering\footnotesize
\caption{First HumanEval run ($n{=}\nItemsCode$, RTX~4060, last-block extractor,
output text not logged). (a) Pass@1 (95\% item-bootstrap interval), tokens, gross
and idle-subtracted GPU energy per query, joules per token and unparsed outputs
(\%). (b) Inputs of the vote and Pareto shares; (c) unparsed records and the SA
and SC $k{=}8$ minus workflow gaps under three treatments of them, bounds rather
than intervals (both defined in Appendix~\ref{app:code}).}
\label{tab:code-orig}
\begin{tabular}{@{}c@{}}
\multicolumn{1}{@{}l}{(a) Pass@1, cost and energy} \\
\setlength{\tabcolsep}{4pt}%
\begin{tabular}{@{}l r r r r r r@{}}
\toprule
Config & Pass@1 [95\% CI] & Tok. & Gross (J) & Net (J) & J/tok & Unparsed \\
\midrule
SA & 68.9 {\footnotesize[62,76]} & 466 & 300 & 151 & 0.64 & 0.6 \\
SC $k{=}2$ & 63.4 {\footnotesize[57,70]} & 942 & 610 & 306 & 0.65 & 0.0 \\
SC $k{=}4$ & 62.8 {\footnotesize[57,69]} & 1{,}888 & 1{,}222 & 613 & 0.65 & 0.0 \\
SC $k{=}8$ & 64.9 {\footnotesize[58,71]} & 3{,}787 & 2{,}456 & 1{,}230 & 0.65 & 0.0 \\
GE & 58.2 {\footnotesize[52,65]} & 3{,}220 & 1{,}106 & 553 & 0.34 & 9.5 \\
HIER & 54.0 {\footnotesize[48,60]} & 4{,}431 & 2{,}018 & 1{,}006 & 0.46 & 7.3 \\
debate & 48.8 {\footnotesize[43,55]} & 5{,}907 & 2{,}681 & 1{,}345 & 0.45 & 9.5 \\
\bottomrule
\end{tabular}%

\end{tabular}

\medskip
\begin{tabular}{@{}c@{}}
\multicolumn{1}{@{}l}{(b) Vote inputs, Pareto shares and latency} \\
\setlength{\tabcolsep}{3.5pt}%
\begin{tabular}{@{}l r r r r r r r@{}}
\toprule
 & \multicolumn{3}{c}{Vote inputs (\%)} & & \multicolumn{2}{c}{Pareto (\%)} & \\
\cmidrule(lr){2-4}\cmidrule(lr){6-7}
Config & Per-sample & Any & No repeat & Ex.\ vote [95\% CI] & Tokens & Joules & s/query \\
\midrule
SA & n/a & n/a & n/a & n/a & 100 & 100 & 2.8 \\
SC $k{=}2$ & 63.3 & 73.5 & 85 & 63.4 {\footnotesize[57,70]} & 2 & 2 & 5.8 \\
SC $k{=}4$ & 62.2 & 82.0 & 70 & 65.5 {\footnotesize[59,72]} & 1 & 1 & 11.6 \\
SC $k{=}8$ & 63.0 & 89.0 & 47 & 66.5 {\footnotesize[60,73]} & 5 & 5 & 23.4 \\
GE & n/a & n/a & n/a & n/a & 0 & 0 & 10.5 \\
HIER & n/a & n/a & n/a & n/a & 0 & 0 & 19.3 \\
debate & 39.8 & 51.5 & 36 & 49.1 {\footnotesize[43,55]} & 0 & 0 & 25.5 \\
\bottomrule
\end{tabular}%

\end{tabular}

\medskip
\setlength{\tabcolsep}{4pt}
\begin{tabular}{@{}lrrr rrr rrr@{}}
\multicolumn{10}{@{}l}{(c) Records without a parseable program} \\
\toprule
& & & & \multicolumn{3}{c}{SA $-$ config} & \multicolumn{3}{c}{SC $k{=}8$ $-$ config} \\
\cmidrule(lr){5-7}\cmidrule(lr){8-10}
Config & Unp. & Cap & Test & Log & Up & Par & Log & Up & Par \\
\midrule
%
SA & 1/164 & 1 & 0 & -- & -- & -- & -- & -- & -- \\
SC $k{=}8$ & 0/328 & 0 & 8 & -- & -- & -- & -- & -- & -- \\
debate & 31/328 & 0 & 17 & $+20.1$ & $+10.7$ & $+15.5$ & $+16.2$ & $+6.7$ & $+11.1$ \\
GE & 31/328 & 0 & 12 & $+10.7$ & $+1.2$ & $+5.0$ & $+6.7$ & $-2.7$ & $+0.6$ \\
HIER & 24/328 & 2 & 6 & $+14.9$ & $+8.2$ & $+11.1$ & $+11.0$ & $+4.3$ & $+6.7$ \\%

\bottomrule
\end{tabular}
\end{table}

\begin{figure}[t]\centering
\includegraphics{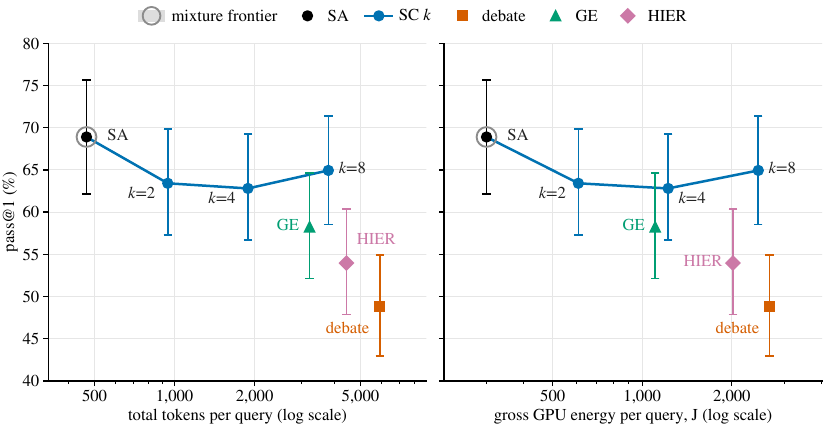}
\caption{First HumanEval run ($n{=}\nItemsCode$, RTX~4060, last-block
extractor, original HIER): pass@1 (95\% item-bootstrap interval) against tokens
per query (left) and gross GPU board energy per query (right). Grey band and ring:
the mixture frontier (upper concave hull), which on both axes is the single greedy
call alone. The last-block extractor lowered the coordination accuracies
(Appendix~\ref{sec:code}).}
\label{fig:code}
\end{figure}

In the first run we ran the seven configurations on all $\nItemsCode$ HumanEval problems on the
RTX~4060, under a design and reporting rule written before any code-task model
call. The prompt asks for the complete function in one Python code block; the
program in the last code block is parsed, docstrings are removed, and it is
re-emitted from its syntax tree, so that formatting and comments do not split
votes. SC and debate vote over these exact programs without executing anything.
A program passes if the hidden tests exit without error in a network-isolated
container (10\,s limit); no workflow sees the hidden tests. The cap is
$\capCode$ tokens ($\callsAtCapPctCode\%$ of the $\nCallsCode$ calls reached it).
Each call logs its GPU energy: the board-power samples buffered by the driver
(about one every 20\,ms, read through NVML, the NVIDIA management library) are
integrated over the call's start and end times; net figures subtract the idle
draw measured for 60\,s before the run ($\idleStartCode$\,W).

\paragraph{One greedy call is cheapest; nothing is detectably more accurate.} The
single call passed $\accSACode\%$ of the problems, the highest point estimate
(Table~\ref{tab:code-orig}a, Figure~\ref{fig:code}). SC $k{=}8$ reached
$\accSCEightCode\%$; its difference from the single call ($\scDeltaCode$ points,
hierarchical $[\ciLoScSaCode,\ciHiScSaCode]$) is not distinguishable, and it costs
about eight times as much. Every coordination workflow is robustly dominated by
the single call in the logged scores, in tokens and in joules
(Table~\ref{tab:orig-dom}): SA minus debate,
GE and HIER is $\saDeltaDebateCode$, $\saDeltaGeCode$ and $\saDeltaHierCode$
points (unadjusted $p\RthPrSaCodeDeb$, $p\RthPrSaCodeGe$, $p\RthPrSaCodeHier$; a
comparison chosen after seeing that SA is the frontier).
These verdicts score an output without a parseable program as wrong:
$\unparsedDebateCode\%$ of debate, $\unparsedGeCode\%$ of GE and
$\unparsedHierCode\%$ of HIER records had none, against at most
$\unparsedSACode\%$ for SA and SC. The run did not log the text of the model
outputs, so these outputs could not be read; the audit of
Appendix~\ref{app:code} covers counts and bounds only, and the rerun
(Section~\ref{sec:code}) read them. Of the \HeUnpCoord{}
unparsed coordination records, \HeCapCoord{} ended at the generation cap.
Programs were missing in \HePsDebUnp{} of \HePsDebN{} final-round debate agent
outputs (\HePsDebPct\%) but in only \HePsScUnp{} of \HePsScN{} SC samples
(\HePsScPct\%), so they come from the coordination prompts and their output
format, or the extractor's handling of it, rather than from first-pass coding.
If every unparsed record not at the cap had passed, the single call would still
be \HeGapSaDebUp{} points above debate and \HeGapSaHierUp{} above HIER, but only
\HeGapSaGeUp{} above GE (Table~\ref{tab:code-orig}c; these are bounds, not
intervals). The debate and HIER verdicts therefore hold under this bound, and the
GE verdict does not.
Against SC $k{=}8$, the
comparison fixed in advance, the gaps are $\deltaDebateCode$ (debate,
$p\RthPrCodeDeb$), $\deltaHierCode$ (HIER, $p\RthPrCodeHier$) and
$\deltaGeCode$ (GE, $p{=}\RthPCodeGe$; unadjusted). Over seed-aware
resamples the single call is non-dominated in $\memberTokSACode\%$ on both axes
and no other configuration exceeds $\memberMaxOtherCode\%$.

SC is not detectably better than the single call here (SC $k{=}8$ minus the
single call $\scDeltaCode$, $[\ciLoScSaCode,\ciHiScSaCode]$), and the vote
limits what it can gain. A program sampled at $T{=}0.7$ passed
$\perSampleSCEightCode\%$ of the time, below the greedy call, and in
$\allDistinctSCEightCode\%$ of the eight-sample queries no program occurred twice,
so the exact-program vote fell back to the first sample. A pre-specified secondary
rule that votes by each candidate's outputs on the examples in the prompt's own
docstring ($\nExamplesCode$ of $\nItemsCode$ problems have them) raised SC
$k{=}8$ to $\accTwoSCEightCode\%$, still below the single call
($\twoDeltaScSaCode$ points, $[\twoCiLoScSaCode,\twoCiHiScSaCode]$). The SC result
on code is therefore a result about these two voting rules, not about selection
by executing model-written tests, which we did not test.

\paragraph{Energy follows output tokens.} The single call used $\enSACode$\,J of
gross GPU energy per problem ($\enNetSACode$\,J net of idle), SC $k{=}8$
$\enSCEightCode$\,J and debate $\enDebateCode$\,J. Board power while generating
was about $\powerGenCode$\,W in every configuration, so energy is close to power
times generation time. Across the $\nCallsCode$ calls an unconstrained
least-squares fit of per-call energy on input and output tokens has an intercept
of $\regIcptCode$\,J per call, which is not physical. With the intercept
constrained to be non-negative (least squares with that one bound) the intercept
is zero and the fit gives $\RrEnOut$\,J per output token and $\RrEnIn$\,J per
input token ($R^2{=}\RrEnRsqNn$, root mean squared residual \RrEnRmseNn\,J per
call, against \RrEnRsqOls{} and \RrEnRmseOls\,J unconstrained): a prompt token
costs about $1/\RrEnRatioRound$ of the energy of a generated one. A model with a
context term, in which the energy of an output token rises with the prompt length
(intercept constrained as before; $\RrEnCtxOut$\,J per output token,
$\RrEnCtxIn$\,J per input token and \RrEnCtxInOut\,J per output token per input
token), fits slightly better ($R^2{=}\RrEnRsqCtx$). In 10-fold cross-validation
with folds of items its held-out root mean squared error is \RrEnCvCtx\,J per
call against \RrEnCvNn\,J for the two-term model (\RrEnCvOls\,J unconstrained),
\RrEnCtxGain\% lower. We use the two-term model for every modeled-energy figure:
the gain is small, and the context term needs per-call token counts, which the
MMLU and MMLU-Pro matrix logs do not have. Joules per total token are $\jptSampLoCode$ to
$\jptSampHiCode$ for SA and SC, whose tokens are mostly generated, and
$\jptCoordLoCode$ to $\jptCoordHiCode$ for the coordination workflows, whose
tokens are mostly prompt transcripts. Token cost and energy rank the seven
configurations almost alike (Kendall $\tau{=}\tauCode$; $\nDiscordantCode$ of 21
pairs swap), and the frontier and every verdict are the same on both axes. Total
tokens therefore overstate the energy of prompt-heavy workflows, but on this task
not enough to change the decision.

\section{Robustness and generality}
\label{supp:robust}

\paragraph{Model size.} On the same 50 GSM8K items, SC $k{=}8$ is more accurate
and cheaper than debate at 3B (88.0\% at 3{,}212 vs 83.0\% at 4{,}840 tokens) and
at 7B (91.0\% at 2{,}705 vs 88.0\% at 3{,}563); the size by workflow interaction
is $-2.0$ points ($[-12,8]$, $p=0.76$; Table~\ref{tab:probes}a). This is a
preliminary probe, not a test of a capability threshold. A single-seed probe of
Llama-3.3-70B-Instruct through a hosted API on the 80 GSM8K matrix items
(Appendix~\ref{app:scale}) is near ceiling: SA, SC $k{=}4$ and SC $k{=}8$ all
reach $\sevAccSa\%$ and debate $\sevAccDeb\%$, with one discordant item, so no
accuracy difference is claimed; debate is the most expensive configuration.

\begin{table}[t]\centering\footnotesize
\caption{GSM8K probes at the 640 cap: accuracy (\%) and total tokens per query,
with 95\% intervals (item bootstrap for accuracies, hierarchical for differences).
(a) Qwen2.5-3B and 7B on the same 50 items (SA one seed, two seeds otherwise). (b)
Llama-3.3-70B-Instruct through an API, 80 matrix items, one seed, Llama-3
tokenizer; last column: share of resamples in which a configuration is
non-dominated. (c) Llama-3.2-3B and Gemma-2-2B, 50 items, November 2026 rerun (SA
one seed, two otherwise). (d) Diversity probes, 80 items, two seeds.}
\label{tab:probes}
\begin{tabular}{@{}c@{}}
\multicolumn{1}{@{}l}{(a) Model size} \\
%
\begin{tabular}{lrrrr}
\toprule
& \multicolumn{2}{c}{Qwen2.5-3B} & \multicolumn{2}{c}{Qwen2.5-7B} \\
\cmidrule(lr){2-3}\cmidrule(lr){4-5}
Config & Acc.\ (\%) & Tok. & Acc.\ (\%) & Tok. \\
\midrule
SA & 84.0 & 391 & 86.0 & 328 \\
SC $k{=}8$ & 88.0 & 3{,}212 & 91.0 & 2{,}705 \\
debate & 83.0 & 4{,}840 & 88.0 & 3{,}563 \\
\midrule
SC $k{=}8$ $-$ Debate & \multicolumn{2}{c}{$+5.0$} & \multicolumn{2}{c}{$+3.0$} \\
\bottomrule
\end{tabular}%

\end{tabular}

\medskip
\setlength{\tabcolsep}{6pt}
\begin{tabular}{@{}lrrr@{}}
\multicolumn{4}{@{}l}{(b) Llama-3.3-70B} \\
\toprule
Config & Acc. & Tok. & Non-dominated (\%) \\
\midrule
SA & \sevAccSa{} {\footnotesize\RthSevCISa} & \sevTokSa & \sevPmSa \\
SC $k{=}4$ & \sevAccScfour{} {\footnotesize\RthSevCIScfour} & \sevTokScfour & \sevPmScfour \\
SC $k{=}8$ & \sevAccSceight{} {\footnotesize\RthSevCISceight} & \sevTokSceight & \sevPmSceight \\
debate & \sevAccDeb{} {\footnotesize\RthSevCIDeb} & \sevTokDeb & \sevPmDeb \\
\midrule
SC $k{=}8$ $-$ debate & \multicolumn{3}{l}{$\sevDeltaEight$ $[\sevCiLoEight,\sevCiHiEight]$, $\sevPEight$} \\
SC $k{=}4$ $-$ debate & \multicolumn{3}{l}{$\sevDeltaFour$ $[\sevCiLoFour,\sevCiHiFour]$, $\sevPFour$} \\
\bottomrule
\end{tabular}

\medskip
\setlength{\tabcolsep}{6pt}
\begin{tabular}{@{}lrrrr@{}}
\multicolumn{5}{@{}l}{(c) Model family} \\
\toprule
& \multicolumn{2}{c}{Llama-3.2-3B} & \multicolumn{2}{c}{Gemma-2-2B} \\
\cmidrule(lr){2-3}\cmidrule(lr){4-5}
Config & Acc. & Tok. & Acc. & Tok. \\
\midrule
SA & \XfLlamaSaAcc{} {\footnotesize\XfLlamaSaCI} & \XfLlamaSaTok & \XfGemmaSaAcc{} {\footnotesize\XfGemmaSaCI} & \XfGemmaSaTok \\
SC $k{=}2$ & \XfLlamaSctwoAcc{} {\footnotesize\XfLlamaSctwoCI} & \XfLlamaSctwoTok & \XfGemmaSctwoAcc{} {\footnotesize\XfGemmaSctwoCI} & \XfGemmaSctwoTok \\
SC $k{=}4$ & \XfLlamaScfourAcc{} {\footnotesize\XfLlamaScfourCI} & \XfLlamaScfourTok & \XfGemmaScfourAcc{} {\footnotesize\XfGemmaScfourCI} & \XfGemmaScfourTok \\
SC $k{=}8$ & \XfLlamaSceightAcc{} {\footnotesize\XfLlamaSceightCI} & \XfLlamaSceightTok & \XfGemmaSceightAcc{} {\footnotesize\XfGemmaSceightCI} & \XfGemmaSceightTok \\
\midrule
debate & \XfLlamaDebAcc{} {\footnotesize\XfLlamaDebCI} & \XfLlamaDebTok & \XfGemmaDebAcc{} {\footnotesize\XfGemmaDebCI} & \XfGemmaDebTok \\
GE & \XfLlamaGeAcc{} {\footnotesize\XfLlamaGeCI} & \XfLlamaGeTok & \XfGemmaGeAcc{} {\footnotesize\XfGemmaGeCI} & \XfGemmaGeTok \\
HIER & \XfLlamaHierAcc{} {\footnotesize\XfLlamaHierCI} & \XfLlamaHierTok & \XfGemmaHierAcc{} {\footnotesize\XfGemmaHierCI} & \XfGemmaHierTok \\
\bottomrule
\end{tabular}

\medskip
\begin{tabular}{@{}c@{}}
\multicolumn{1}{@{}l}{(d) Diversity} \\
%
\begin{tabular}{lrrl}
\toprule
Configuration & Acc.\ (\%) & Tokens & SC $k{=}8$ minus \\
\midrule
Single call (SA) & 78.8 & 386 & $\evGsmScSa$ $[\evGsmScSaLo,\evGsmScSaHi]$ \\
SC $k{=}8$ & 86.2 & 3{,}224 & \\
debate, homogeneous ($N{=}3,R{=}1$) & 78.1 & 4{,}873 & $\evGsmScDeb$ $[\evGsmScDebLo,\evGsmScDebHi]$ \\
debate, persona and temperature & 76.9 & 5{,}398 & $\evDivScDiv$ $[\evDivScDivLo,\evDivScDivHi]$ \\
debate, mixed models & 73.1 & 3{,}855 & $\evDivScHet$ $[\evDivScHetLo,\evDivScHetHi]$ \\
\bottomrule
\end{tabular}%

\end{tabular}
\end{table}

\paragraph{Model family.} Table~\ref{tab:probes}c repeats the GSM8K
configurations with Llama-3.2-3B-Instruct and Gemma-2-2B-it on 50 items. Parse
failures (no number in the output) are \XfLlamaPfMax\% (Llama) and
\XfGemmaPfMax\% (Gemma) in every configuration. It is a
November 2026 rerun in one runtime session. It replaces a July single-seed probe,
because a greedy call no longer reproduced that probe: predictions matched on
\XfDriftLlamaMatch{} of 50 items for Llama (\XfDriftLlamaNovCorrect{} correct now,
\XfDriftLlamaJulCorrect{} in July) and \XfDriftGemmaMatch{} of 50 for Gemma
(\XfDriftGemmaNovCorrect{} correct both times), under the same Ollama version
(0.30.10) and model files. We did not identify the cause. Qwen reproduced
exactly: greedy reruns at the same time matched all 80 July GSM8K predictions and
all 60 July MATH predictions. The July values for SA, SC $k{=}8$, debate, GE and
HIER were \XfJulLlamaSaAcc, \XfJulLlamaSceightAcc, \XfJulLlamaDebAcc,
\XfJulLlamaGeAcc{} and \XfJulLlamaHierAcc\% (Llama) and \XfJulGemmaSaAcc,
\XfJulGemmaSceightAcc, \XfJulGemmaDebAcc, \XfJulGemmaGeAcc{} and
\XfJulGemmaHierAcc\% (Gemma).

For Llama, every coordination workflow is less accurate than both the single
call and SC $k{=}8$ (unadjusted hierarchical intervals; SC $k{=}8$ minus
\XfLlamaBestCoord, the best of the three: \XfLlamaScVsBest; single call minus
\XfLlamaBestCoord: \XfLlamaSaVsBest). Sampling does not beat the single call
there: SC $k{=}8$ minus the single call is \XfLlamaScVsSa, and SC $k{=}2$ and
$k{=}4$ are below it on point estimates. For Gemma no difference is
distinguishable (SC $k{=}8$ minus \XfGemmaBestCoord, the best coordination
workflow: \XfGemmaScVsBest). For Llama the probe shows coordination detectably
below sampling; for Gemma it shows nothing.

\paragraph{Llama GE and answer format.} A rerun of Llama GE (seed 1) with raw
outputs saved reproduced the logged run on all 50 items. Drafts are correct on 35
of 50 items and final answers on 19: the two critique-and-revise rounds turned 17
correct drafts wrong and repaired one. Reading the 31 wrong final texts, one is an
extraction error (the text concludes the right answer); the others conclude a
wrong answer or none. Llama and Gemma usually end with the literal line ``The
answer is N.'' (43 and 41 of 50 greedy outputs) without stating the value, so in
this probe the extractor's last-number fallback reads most answers in every
configuration. Qwen writes the placeholder in 47 of 80 greedy GSM8K outputs but
then states the value, and the extracted answer equals the stated one in all 80.
The Qwen matrix runs did not log raw texts; extraction for Qwen's sampling and
coordination workflows on GSM8K was audited on a rerun that did (below and
Appendix~\ref{app:audit}).

\paragraph{Diversity.} Majority vote over independent samples is a strong
aggregator of independent draws, so agent diversity is the natural candidate to
make debate pay. A debate on one model whose agents get distinct personas and
temperatures ($0.3$, $0.7$, $1.0$) scores 76.9\% at 5{,}398 tokens, not
distinguishable from homogeneous debate ($\evDivDivDeb$ points, $[\evDivDivDebLo,\evDivDivDebHi]$) or the single call
(single call minus persona debate $+1.9$, $[-5.0,+8.8]$). A debate among Qwen2.5-3B, Llama-3.2-3B and Gemma-2-2B scores
73.1\% at 3{,}855 tokens, $\evDivScHet$ ($[\evDivScHetLo,\evDivScHetHi]$) points below SC $k{=}8$, which is cheaper; both
diversified debates are robustly dominated by SC $k{=}8$
(Table~\ref{tab:probes}d). Our probes cover persona, temperature and
model diversity among 2B to 3B models on closed-form tasks. \citet{zhang2025stopmad}
report that heterogeneous debate helps with larger models; our probes do not test
that setting.

\paragraph{Parse failures and the MATH cap.} Unparseable outputs are scored
wrong. On GSM8K in the matrix run they are 0\% for SA, SC and debate, 0.6\% for
GE and 5.0\% for HIER, whose accuracy among parsed outputs (72.4\%) is still
below the single call; on MMLU HIER has \AuHierMmluNoAns{} of \AuHierMmluRecs{}
records without a parseable answer; on MATH at 1{,}024 they are at most 1.7\%.
Moving MATH from the 640 to the 1{,}024 cap, a change made after the 640 results
were seen, raised every configuration (Table~\ref{tab:trunc}) and narrowed the
SC $k{=}8$ minus SA gap from $+15.0$ to $+8.3$ points; the SC $k{=}8$ minus
coordination gaps changed by $-0.8$ (debate), $-0.8$ (GE) and $+1.7$ (HIER).

\paragraph{Raw-output rerun and extraction audit.} The matrix runs logged
extracted answers only. A November rerun on the RTX~4060 kept the raw text of
every call, on the first \AuNitems{} GSM8K items (the 80 matrix items and 20
more) with three seeds at the 640 cap (Appendix~\ref{app:audit}); the item
count, the seed count, a cap-2{,}048 check and the 5-point margin were chosen after
seeing earlier data. SC $k{=}8$ was again more accurate than debate
(\AuTScDeb) and GE (\AuTScGe), close to the matrix gaps (\AuDriftGapMatDeb{} and \AuDriftGapMatGe), and
the one-sided upper bounds on their gain over SC $k{=}8$ are \AuUpDeb{} and
\AuUpGe{} points. The HIER gap (\AuTScHier) does not replicate the matrix value
(\AuDriftGapMatHier): HIER's aggregator returned only the line ``The answer is N.'', with
no number, in \AuHierPcNoAns{} of \AuHierPcRecs{} rerun records
(\AuHierPcNoAnsPct\%) against \AuHierJulNoAns{} of \AuHierJulRecs{}
(\AuHierJulNoAnsPct\%) in the July matrix; among records with an answer HIER
scored \AuHierPcAccAns\%, and the single call \AuHierPcSaSameAns\% on the same
records. On the 80 matrix items alone, HIER fell from \AuDriftMatHier\% to
\AuDriftReHier\% while SC $k{=}8$ moved from \AuDriftMatSc\% to \AuDriftReSc\%
(Table~\ref{tab:rerun}b): run-to-run change, not the added items. At a 2{,}048 cap SC
$k{=}8$ minus debate was \AuTTwoScDeb. Rescored after the \AuNflagged{} flagged
answer-bearing calls were read one by one, SC $k{=}8$ minus debate is
\AuTHandScDeb{} (GSM8K, 100 items, with a laptop rerun). A second audit on
\MaItems{} MATH items found \MaMisSc{} of
\MaCallsSc{} SC samples and \MaMisCoord{} of \MaCallsCoord{}
coordination outputs misread and no record whose correctness changes
(Appendix~\ref{app:audit}). Extraction on MMLU and MMLU-Pro was not audited; on
MATH levels 4 to 5 a reading of \HmFlagged{} flagged calls changed no record
(Section~\ref{sec:hard}).

\section{Within-run check of the cross-run comparisons}
\label{supp:withinrun}

\texttt{scripts/within\_run\_check.py} finds the cross-run comparisons from the
logs (a coordination log that holds no sampling record: the repaired-HIER reruns
on GSM8K, MMLU and MMLU-Pro engineering, and the Du et al.\ debate runs on GSM8K
and MATH levels 4 to 5), adds C5, whose two strata come from different runs, and
repeats each claim within one run. For HIER the within-run counterpart is the
original HIER, which ran in the same run as the sampling configurations, on the
same items and seeds and the same machine; its planner and executor prompts are
those of the repaired HIER, and only the aggregator's answer line differs, so it
is a same-run proxy for the repaired workflow, not the workflow itself. For C5 it
is the level 5 minus level 4 contrast of debate minus SC $k{=}8$ inside the MATH
levels 4 to 5 run (the protocol's secondary interaction,
Section~\ref{sec:hard}). The Du et al.\ debate never ran beside sampling
configurations, so its comparisons cannot be checked within one run.

Verdicts are recomputed under total and output tokens, price-weighted tokens at
$r{=}2$ to $5$ and modeled energy, from the logged costs and the hierarchical
intervals of the published analysis (the total- and output-token verdicts are
asserted to equal it). A claim survives when the within-run counterpart gives the
same verdict or a bound at least as tight and, for a robust domination or an
excluded gain, the margin of the deciding interval bound exceeds the largest
drift of identical configurations between runs (Table~\ref{tab:wrdrift}): on the
same GPU for GSM8K, MMLU-Pro engineering and MATH, and across machines for MMLU,
whose repaired HIER ran on the RTX~4060 and whose sampling configurations ran on
the M4. Drift point estimates include the sampling noise of both runs, so this
bound is conservative.

\begin{table}[!htbp]\centering\scriptsize
\caption{Every cross-run claim and its within-run check. HW: whether the
cross-run arms share a GPU. Note: dominators whose interval clears the drift
bound. Outcome as in Table~\ref{tab:withinrun}.}
\label{tab:wrsupp}
\setlength{\tabcolsep}{2pt}
\begin{tabular*}{\linewidth}{@{\extracolsep{\fill}}lP{0.2}P{0.085}P{0.13}P{0.13}P{0.12}l@{}}
\toprule
Task & Claim & HW & Cross-run & Within-run & Note & Outcome \\
\midrule
%
GSM8K & HIER verdict, total tokens & same GPU & R {\scriptsize SA} & R {\scriptsize SA} & robust beyond drift: SC $k{=}4$ & survives \\
GSM8K & HIER verdict, output tokens & same GPU & R {\scriptsize SA} & R {\scriptsize SA} & robust beyond drift: none & weakens \\
GSM8K & HIER verdict, price $r{=}2$ & same GPU & R {\scriptsize SA} & R {\scriptsize SA} & robust beyond drift: SC $k{=}4$ & survives \\
GSM8K & HIER verdict, price $r{=}3$ & same GPU & R {\scriptsize SA} & R {\scriptsize SA} & robust beyond drift: none & weakens \\
GSM8K & HIER verdict, price $r{=}4$ & same GPU & R {\scriptsize SA} & R {\scriptsize SA} & robust beyond drift: none & weakens \\
GSM8K & HIER verdict, price $r{=}5$ & same GPU & R {\scriptsize SA} & R {\scriptsize SA} & robust beyond drift: none & weakens \\
GSM8K & HIER verdict, modeled energy & same GPU & R {\scriptsize SA} & R {\scriptsize SA} & robust beyond drift: none & weakens \\
MMLU & HIER verdict, total tokens & across machines & C & C &  & survives \\
MMLU & HIER verdict, output tokens & across machines & C & C &  & survives \\
MMLU & HIER verdict, price $r{=}2$ & across machines & C & C &  & survives \\
MMLU & HIER verdict, price $r{=}3$ & across machines & C & C &  & survives \\
MMLU & HIER verdict, price $r{=}4$ & across machines & C & C &  & survives \\
MMLU & HIER verdict, price $r{=}5$ & across machines & C & C &  & survives \\
MMLU & HIER verdict, modeled energy & across machines & C & C &  & survives \\
MMLU-Pro eng. & HIER verdict, total tokens & same GPU & C & C &  & survives \\
MMLU-Pro eng. & HIER verdict, output tokens & same GPU & C & C &  & survives \\
MMLU-Pro eng. & HIER verdict, price $r{=}2$ & same GPU & C & C &  & survives \\
MMLU-Pro eng. & HIER verdict, price $r{=}3$ & same GPU & C & C &  & survives \\
MMLU-Pro eng. & HIER verdict, price $r{=}4$ & same GPU & C & C &  & survives \\
MMLU-Pro eng. & HIER verdict, price $r{=}5$ & same GPU & C & C &  & survives \\
MMLU-Pro eng. & HIER verdict, modeled energy & same GPU & C & C &  & survives \\
GSM8K & C1: HIER minus SC $k{=}4$ & same GPU & $-9.9$ $[-12.5,-7.3]$ & $-23.9$ $[-27.3,-20.5]$ &  & survives \\
GSM8K & HIER: any gain over SC $k{=}8$ excluded & same GPU & $\le$$-9.3$ & $\le$$-22.6$ &  & survives \\
MMLU & HIER: any gain over SC $k{=}8$ excluded & across machines & $\le$$-1.9$ & $\le$$+0.6$ &  & weakens \\
MMLU-Pro eng. & HIER: gain over SC $k{=}8$ at most +2.3 & same GPU & $\le$$+2.3$ & $\le$$+3.7$ &  & weakens \\
MATH L4-5 & Du et al.\ debate minus SC $k{=}8$ & same GPU & $-5.6$ $[-9.4,-1.9]$ & none &  & not checkable \\
GSM8K & HIER (published-debate run) minus SC $k{=}8$ & same GPU & $-14.3$ $[-21.3,-7.3]$ & $-27.3$ $[-35.3,-19.7]$ &  & survives \\
GSM8K & Du et al.\ debate minus SC $k{=}8$ & same GPU & $-0.7$ $[-5.0,+3.7]$ & none &  & not checkable \\
MATH & C5: debate's difficulty interaction & same GPU & $-4.2$ $[-9.2,+0.7]$ & $+5.0$ $[-2.9,+12.9]$ &  & weakens \\%

\bottomrule
\end{tabular*}
\end{table}

\begin{table}[!htbp]\centering\scriptsize
\caption{Run-to-run drift of identical configurations: later run minus earlier
run, accuracy points, on the shared items (hierarchical 95\% interval where both
runs have per-record logs; the across-machine rows are the values of
Figure~\ref{fig:drift}). HumanEval: both runs scored with the first run's
extractor.}
\label{tab:wrdrift}
\setlength{\tabcolsep}{3pt}
\begin{tabular*}{\linewidth}{@{\extracolsep{\fill}}lllllrl@{}}
\toprule
Task & Config. & Runs & HW & $n$ & $\Delta$ & 95\% interval \\
\midrule
%
GSM8K & HIER & R1 vs published-debate run & same GPU & 100 & $+1.0$ & $[-5.0,+7.0]$ \\
GSM8K & SA & 500-item run vs 200-item run & same GPU & 200 & $-0.5$ & $[-5.5,+4.5]$ \\
GSM8K & SC $k{=}8$ & 500-item run vs 200-item run & same GPU & 200 & $-0.5$ & $[-3.7,+2.6]$ \\
GSM8K & debate & 500-item run vs 200-item run & same GPU & 200 & $-1.5$ & $[-5.5,+2.6]$ \\
HumanEval & SA & rerun vs first run & same GPU & 164 & $-1.2$ & $[-6.1,+3.7]$ \\
HumanEval & SC $k{=}2$ & rerun vs first run & same GPU & 164 & $+0.9$ & $[-5.2,+7.0]$ \\
HumanEval & SC $k{=}4$ & rerun vs first run & same GPU & 164 & $+3.0$ & $[-3.0,+9.2]$ \\
HumanEval & SC $k{=}8$ & rerun vs first run & same GPU & 164 & $+0.6$ & $[-4.6,+5.8]$ \\
HumanEval & debate & rerun vs first run & same GPU & 164 & $+3.4$ & $[-4.9,+11.3]$ \\
HumanEval & GE & rerun vs first run & same GPU & 164 & $+0.3$ & $[-7.3,+7.6]$ \\
GSM8K & SA & 4060 rerun vs M4 matrix & across machines & 80 & $-7.5$ & -- \\
GSM8K & SC $k{=}8$ & 4060 rerun vs M4 matrix & across machines & 80 & $-1.7$ & -- \\
GSM8K & debate & 4060 rerun vs M4 matrix & across machines & 80 & $+0.2$ & -- \\
GSM8K & GE & 4060 rerun vs M4 matrix & across machines & 80 & $-0.8$ & -- \\
GSM8K & HIER (original) & 4060 rerun vs M4 matrix & across machines & 80 & $-12.5$ & -- \\%

\bottomrule
\end{tabular*}
\end{table}

\section{Practical reading}
\label{supp:guidance}

Within the scope of these measurements (Qwen2.5-3B-Instruct at 4 bits on every
task, with GSM8K probes at 2B and 7B; on GSM8K and MATH, four open models from 3B
to 8B at 16 bits, two with thinking on and two without; closed-form tasks and one
code task; homogeneous agents unless stated), the results read as
follows for someone choosing a workflow for a small local model.
\begin{itemize}[leftmargin=1.4em,itemsep=0.15em,topsep=0.2em]
\item \emph{Mathematics with a votable answer:} self-consistency with $k$ up to
  about 8. Under total tokens debate was robustly dominated by a sampling
  configuration on GSM8K and on MATH levels 1 to 3; GE was robustly dominated on
  GSM8K and matched within noise by cheaper sampling on MATH; the repaired HIER
  was robustly dominated on both, by the single call on GSM8K. HIER verdicts are
  not evidence about planner-executor designs in general. If only generated
  tokens are paid for, sampling stayed detectably more accurate than debate on
  GSM8K (and than HIER, but only across runs, by a margin below the run-to-run
  drift; Appendix~\ref{supp:withinrun}), and no coordination workflow was detectably more accurate than
  any sampling configuration that generated fewer tokens, except debate against
  the single call in the 200-item GSM8K run. On MATH levels 4 to 5 every
  workflow was also below sampling of no greater total-token cost
  (Section~\ref{sec:hard}); in an exploratory check with Qwen3-4B thinking, on \HtN{} of
  those items and one seed, none was detectably different from it (Section~\ref{supp:hardthink}).
  Problems as hard as AIME were not run.
\item \emph{Code checked by unit tests, with an exact-program vote:} one greedy
  call. Eight-sample self-consistency was not distinguishable from it at about
  eight times the cost. With an extractor that finds the block defining the
  entry function, debate was below the single call and its cost-fixed SC
  comparator (unadjusted), and GE and HIER were not detectably different from
  cheaper sampling; with the last-block extractor every coordination workflow
  was robustly dominated by the single call. The code verdicts depend on how the
  program is extracted from the output.
\item \emph{Knowledge multiple choice:} no difference was detectable on 80 MMLU
  items, so the cheapest configuration is the default.
\item \emph{A critique, debate or revision step at high base accuracy:} it lost
  accuracy in $\cpNhighANeg$ of $\cpNhighA$ cells with $a\ge\cpGapHi$ (point
  estimates), but three of those cells were not blind to the protocol; pooled
  over the $\cpHighABlindCells$ blind ones the change is $\cpHighABlindDelta$,
  $[\cpHighABlindDeltaLo,\cpHighABlindDeltaHi]$, and over all \EqCpBlindAllCells{}
  blind cells \EqCpBlindAllDelta, both intervals including zero. A
  30-item pilot of \eqref{eq:cc-odds} is too noisy to decide, and gains at low base
  accuracy are not established.
\item \emph{Latency-bound service:} run independent samples in parallel; debate
  rounds and GE revisions are sequential.
\item \emph{Price of output against input tokens:} on GSM8K SC $k{=}4$ generates
  fewer output tokens and reads fewer input tokens than debate and is more
  accurate, so it is preferable at any output:input price ratio; SC $k{=}8$ is
  cheaper than debate only below a break-even price ratio of \RrCrossGsm{} (95\% interval
  \RrCrossCIGsm; \RthCrossGsm{} on the original 80-item run). On MATH levels 1 to
  3 the SC $k{=}8$ break-even price ratio is \RthCrossMath{} (\RrCrossCIMath), and SC $k{=}4$
  is cheaper than debate at any ratio, with accuracy not distinguishable.
\item \emph{Another model family:} re-measure. The Llama probe agreed in
  direction for coordination, the Gemma probe detected nothing, and greedy
  outputs of both drifted between July and November. In the cross-model
  replication (Section~\ref{sec:xmodel}), Phi-4-mini on GSM8K and MATH levels 1 to 3
  agreed: every workflow robustly dominated under total tokens, SC $k{=}8$
  detectably more accurate than debate.
\end{itemize}

\section{How large a gain the data rule out}
\label{supp:equiv}

An interval that contains zero
does not show that two workflows are equally accurate. Table~\ref{tab:equiv}
therefore bounds the gain of each coordination workflow over SC $k{=}8$, a
comparator fixed for every row without reference to accuracy, by the upper limit
of a 90\% hierarchical interval, a one-sided 95\% bound (unadjusted), on the runs
of Table~\ref{tab:crosstask} and the 200-item GSM8K run. The bound excludes any
gain in \RrEqNExcl{} of the \RrEqNrows{} rows: every workflow on GSM8K and MATH
levels 1 to 3, debate in the 200-item run, HIER on MMLU, and debate on MMLU-Pro
engineering and on HumanEval. The bound is \RrEqMaxUpMmlu{} points on MMLU,
\RrEqMaxUpEng{} on MMLU-Pro engineering and \RrEqMaxUpCode{} on HumanEval, so
gains up to about that size remain possible there. The HIER rows of MMLU and
MMLU-Pro engineering compare runs; within one run the HIER bounds are
\WrMmluUpWithin{} and \WrEngUpWithin{} points, so on MMLU a HIER gain is not
excluded (Section~\ref{supp:withinrun}). A gain of more than
\EqMargin{} points (a margin chosen after seeing the data) is excluded in
\RrEqNUpper{} rows. Equivalence within $\pm\EqMargin$ points holds in
\RrEqNEquiv{} row (\RrEqEquivList); in every other row the lower limit is below
$-\EqMargin$, so the data do not rule out that coordination is much worse, and
for \RrEqBelowMarginList{} the whole interval lies below $-\EqMargin$. Against the
most accurate sampling configuration of no higher total-token cost, a comparator
picked after seeing accuracy and kept for reference only, the largest upper limit
is \RrEqBestMaxUp{} points, on \RrEqBestMaxUpWhere. In Table~\ref{tab:equiv}, $p$
is the one-sided bootstrap $p$ for a gain of 0 or more (below 0.05 exactly when the
upper limit is below 0) and $p_{5}$ the same for a gain of \EqMargin{} points or
more, both unadjusted (Holm values: Appendix~\ref{app:orig}); V on the right is
``upper'' when a gain above \EqMargin{} points is ruled out and ``neither'' when it
is not. The lower block gives the original runs' bounds.

\begin{table}[t]\centering\small
\caption{How large a coordination gain the data rule out. Left: coordination
minus SC $k{=}8$ (points, 90\% hierarchical interval, whose upper limit is a
one-sided 95\% bound; $p$, $p_{5}$: see text). Right, for reference only: the same
against the most accurate sampling configuration of no higher total-token cost,
picked after seeing accuracy (``same'': SC $k{=}8$). Upper block: runs of
Table~\ref{tab:crosstask} and GSM8K-200; lower block: the original runs (GSM8K: 80
items), $^\ddagger$one seed. \hiernote}
\label{tab:equiv}
\footnotesize
\setlength{\tabcolsep}{2pt}
\begin{tabular}{ll rlrr lrll}
\toprule
& & \multicolumn{4}{c}{SC $k{=}8$ (fixed comparator)} & \multicolumn{4}{c}{Post hoc: most accurate, no costlier} \\
\cmidrule(lr){3-6}\cmidrule(lr){7-10}
Task & Coord. & $\Delta$ & 90\% interval & $p$ & $p_{5}$ & vs & $\Delta$ & 90\% interval & V \\
\midrule
%
GSM8K$_{500}$ & debate & $-5.8$ & $[-7.5,-4.1]$ & ${<}0.001$ & ${<}0.001$ & same &  &  &  \\
 & GE & $-5.8$ & $[-7.6,-4.1]$ & ${<}0.001$ & ${<}0.001$ & SC $k{=}4$ & $-4.2$ & $[-5.9,-2.5]$ & upper \\
 & HIER & $-11.5$ & $[-13.7,-9.3]$ & ${<}0.001$ & ${<}0.001$ & SC $k{=}4$ & $-9.9$ & $[-12.1,-7.7]$ & upper \\
\midrule
MATH$_{238}$ & debate & $-4.1$ & $[-6.7,-1.4]$ & $0.005$ & ${<}0.001$ & SC $k{=}12$ & $-5.3$ & $[-8.0,-2.7]$ & upper \\
 & GE & $-3.9$ & $[-6.6,-1.3]$ & $0.007$ & ${<}0.001$ & SC $k{=}4$ & $-2.5$ & $[-5.3,+0.1]$ & upper \\
 & HIER & $-9.0$ & $[-12.0,-6.0]$ & ${<}0.001$ & ${<}0.001$ & SC $k{=}4$ & $-7.6$ & $[-10.6,-4.6]$ & upper \\
\midrule
MMLU & debate & $-2.5$ & $[-10.0,+5.0]$ & $0.30$ & $0.056$ & same &  &  &  \\
 & GE & $-6.2$ & $[-13.1,+0.6]$ & $0.087$ & $0.007$ & SC $k{=}4$ & $-5.6$ & $[-12.5,+1.2]$ & upper \\
 & HIER & $-10.0$ & $[-18.1,-1.9]$ & $0.027$ & $0.001$ & same &  &  &  \\
\midrule
MMLU-Pro eng. & debate & $-8.7$ & $[-14.3,-3.0]$ & $0.007$ & ${<}0.001$ & same &  &  &  \\
 & GE & $-4.7$ & $[-10.7,+1.0]$ & $0.097$ & $0.003$ & SC $k{=}4$ & $-1.0$ & $[-6.7,+4.7]$ & upper \\
 & HIER & $-4.0$ & $[-10.3,+2.3]$ & $0.16$ & $0.010$ & SC $k{=}4$ & $-0.3$ & $[-6.7,+6.0]$ & neither \\
\midrule
HumanEval & debate & $-6.7$ & $[-11.6,-1.8]$ & $0.013$ & ${<}0.001$ & SA & $-7.0$ & $[-12.5,-1.5]$ & upper \\
 & GE & $-0.3$ & $[-4.9,+4.0]$ & $0.47$ & $0.024$ & SA & $-0.6$ & $[-5.8,+4.3]$ & upper \\
 & HIER & $-4.6$ & $[-10.7,+1.5]$ & $0.11$ & $0.004$ & SA & $-4.9$ & $[-11.9,+1.8]$ & upper \\
\midrule
GSM8K-200 & debate & $-4.5$ & $[-7.8,-1.2]$ & $0.012$ & ${<}0.001$ & same &  &  &  \\%

\midrule[\heavyrulewidth]
\multicolumn{10}{@{}l}{\emph{Original runs}} \\
\midrule
%
GSM8K & debate & $-8.1$ & $[-13.8,-2.5]$ & $0.009$ & ${<}0.001$ & same &  &  &  \\
 & GE & $-6.2$ & $[-11.2,-1.2]$ & $0.023$ & ${<}0.001$ & same &  &  &  \\
 & HIER\hiermark{} & $-17.5$ & $[-24.4,-11.2]$ & ${<}0.001$ & ${<}0.001$ & SC $k{=}4$ & $-13.8$ & $[-20.6,-7.5]$ & upper \\
\midrule
MATH$_{60}$ & debate & $-7.5$ & $[-15.0,-0.8]$ & $0.048$ & $0.003$ & SC $k{=}12$$^\ddagger$ & $-12.5$ & $[-20.0,-5.0]$ & upper \\
 & GE & $-9.2$ & $[-15.8,-2.5]$ & $0.013$ & ${<}0.001$ & same &  &  &  \\
 & HIER\hiermark{} & $-13.3$ & $[-21.7,-5.0]$ & $0.003$ & ${<}0.001$ & SC $k{=}4$ & $-9.2$ & $[-17.5,-0.8]$ & upper \\
\midrule
MMLU & debate & $-2.5$ & $[-10.0,+5.0]$ & $0.31$ & $0.053$ & same &  &  &  \\
 & GE & $-6.2$ & $[-13.8,+1.2]$ & $0.089$ & $0.006$ & SC $k{=}2$ & $-5.6$ & $[-12.5,+1.2]$ & upper \\
 & HIER\hiermark{} & $-8.1$ & $[-16.9,+0.6]$ & $0.072$ & $0.008$ & same &  &  &  \\
\midrule
MMLU-Pro eng. & debate & $-8.7$ & $[-14.3,-3.0]$ & $0.007$ & ${<}0.001$ & same &  &  &  \\
 & GE & $-4.7$ & $[-10.7,+1.0]$ & $0.10$ & $0.003$ & SC $k{=}4$ & $-1.0$ & $[-6.7,+4.7]$ & upper \\
 & HIER\hiermark{} & $-3.3$ & $[-10.3,+3.7]$ & $0.23$ & $0.028$ & SC $k{=}4$ & $+0.3$ & $[-6.3,+7.3]$ & neither \\
\midrule
HumanEval & debate & $-16.2$ & $[-22.0,-10.4]$ & ${<}0.001$ & ${<}0.001$ & SA & $-20.1$ & $[-25.9,-14.0]$ & upper \\
 & GE & $-6.7$ & $[-12.2,-1.2]$ & $0.027$ & ${<}0.001$ & SA & $-10.7$ & $[-16.2,-5.2]$ & upper \\
 & HIER\hiermark{} & $-11.0$ & $[-17.1,-4.9]$ & ${<}0.001$ & ${<}0.001$ & SA & $-14.9$ & $[-21.3,-8.5]$ & upper \\%

\bottomrule
\end{tabular}
\end{table}

\section{Additional limitations and robustness details}
\label{app:limits}

This appendix collects the scope and robustness details behind the short
limitations list of Section~\ref{sec:limits}.

\paragraph{Model.} Qwen2.5 is a late-2024 model. Quantization to 4 bits may hurt
critique more than sampling, which would work against coordination. The
cross-family greedy drift is unexplained (Appendix~\ref{supp:robust}).

\paragraph{What this design can detect.} The 95\% hierarchical intervals for
sampling minus coordination have median half-widths of \RrHwGsm{} points on
GSM8K (\RrNGsm{} items), \RrHwMath{} on MATH levels 1 to 3 (\MeN{} items),
\RrHwMmlu{} on MMLU, \RvHwGsmtwo{} in the 200-item GSM8K run, \RrHwEng{} on
MMLU-Pro engineering and \RrHwCode{} on HumanEval. A difference about that large
is needed for an interval to exclude zero; taking the half-width as 1.96 standard
errors, a difference of about \RrMdeGsm{}, \RrMdeMath{}, \RrMdeMmlu{},
\RvMdeGsmtwo{}, \RrMdeEng{} and \RrMdeCode{} points is detected with 80\% power. Smaller differences, which may
be real, are reported as C. Coordination would have counted as paying if a
workflow had come out N, that is, more accurate than every cheaper sampling
configuration with each interval excluding zero. On GSM8K that meant beating
\RrStrongGsmDeb{} (debate), \RrStrongGsmGe{} (GE) or \RrStrongGsmHier{} (HIER),
the most accurate cheaper configuration of each, by more than about
\RrHwGsmStrongDeb{}, \RrHwGsmStrongGe{} and \RrHwGsmStrongHier{} points. The
design could return such an outcome, and did once against a single comparator:
in the 200-item run debate beat the cheaper single call with an interval above
zero (Section~\ref{sec:results}).

\paragraph{Run-to-run drift.} ``Robustly dominated'' refers only to the
within-run interval (two seeds in the matrices, unadjusted); it does not mean
that a verdict holds across reruns. Reruns of two identical configurations, the
original HIER on GSM8K and debate on MMLU-Pro engineering, moved by more than those intervals;
SA, SC $k{=}8$, debate and GE on GSM8K stayed inside them
(Figure~\ref{fig:drift}). On the 80 GSM8K matrix items,
the original HIER scored \AuDriftMatHier\% in the matrix and \AuDriftReHier\% in the RTX~4060
rerun (\AuAccHier\% on its 100 items), and the single call \AuDriftMatSa\% and
\AuDriftReSa\% (Table~\ref{tab:rerun}b). The engineering debate configuration
scored $\cpEngDebMxSone\%$ and $\cpEngDebMxStwo\%$ in the two matrix seeds and
$\cpEngDebTrFinal\%$ in the M4 trace run on the same items. A laptop rerun of
GSM8K debate, GE and HIER reproduced \AuReproDeb, \AuReproGe{} and \AuReproHier{}
of 80 July predictions. Part of the 80-item debate gap did not reappear on the
same items in the 200-item run. A three-seed rerun on 100 GSM8K items gave SC
$k{=}8$ minus debate and minus GE gaps close to the matrix values, with intervals
above zero; its gap for the original HIER (\AuTScHier) does not replicate the matrix value
(\AuDriftGapMatHier), because HIER's no-answer rate was \AuHierPcNoAnsPct\% in
the rerun against \AuHierJulNoAnsPct\% in the matrix (Appendix~\ref{app:audit}).
HumanEval was rerun with identical configurations as well: scored with the
first run's extractor, no configuration moved detectably (first run minus rerun
between \RrHeOldMinusNewDeb{} and \RrHeOldMinusNewSa{} points, every interval
including zero). MMLU and MMLU-Pro engineering (except debate) were not rerun with
identical configurations. The R verdicts are conditional on these
runs. A verdict whose interval lies close to zero may therefore not hold in a
rerun. Such drift is not specific to this harness: the same LLM agent given the
same input can take different actions across runs~\citep{yagubyan2026consistency}.

\paragraph{Post hoc choices.}\label{app:posthoc} Several choices were made after earlier results
were seen: SC $k{=}12$ (and it ran with one seed on the original MATH run), the
200-item GSM8K run, the move of the original MATH run from the 640 to the 1{,}024
cap (made when a review pointed to truncated answers; at 640, 15\% of
single-call MATH outputs had no parseable answer, against 1.7\% at 1{,}024), the
November MATH SC $k{=}2$ and $k{=}4$ cells, and the item count, seeds, cap-2{,}048
check and 5-point margin of the GSM8K rerun. The rerun protocol was committed
before any rerun record existed, but after the earlier results were known: its
equal-cap difficulty test (C5) and the cap-2{,}048 run of levels 1 to 3 were
fixed after the unequal-cap interaction (\MiDDeb) was known, and its choice of
the five tests as the single primary family, which places the levels 4 to 5
protocol's two primary analyses outside that family, was also made after those
results. We therefore call these tests fixed before the reruns rather than
pre-registered without qualification.
The \MeN-item, three-seed MATH
levels 1 to 3 run was made after the 60-item results were known, as the
comparison stratum of the levels 4 to 5 protocol, and its use as the main MATH
levels 1 to 3 result in this version was also chosen after those results. The
HIERFIX wording was written after seeing the aggregator echo the template line;
its rule for the other tasks, the \RrNGsm-item GSM8K run as the GSM8K headline and
the HumanEval extractor were fixed in the rerun protocol before any rerun record
existed, but after the earlier results were known. HIERFIX had already been run on
the first 100 of the \RrNGsm{} GSM8K items; on items 101 to \RrNGsm{} alone C1 is
\RrCOneSensD{} (\RrCOneSensI).

\paragraph{Tasks and workflows.} The code result is a result about the
exact-program and docstring-example votes. The sampling temperature was fixed at
$T{=}0.7$ and not tuned; on code, where no program repeated in
$\allDistinctSCEightCode\%$ of eight-sample queries, a lower temperature may give
the vote more duplicates to work with. HumanEval was published in 2021 and is
likely in the training data.

\paragraph{Baselines.} The workflows are our implementations with untuned
prompts (Section~\ref{sec:setup}), and each choice there could handicap
coordination; with Qwen2.5-3B the repaired HIER scores below a single call on
every task except MMLU-Pro engineering (in the Gemma probe of
Appendix~\ref{supp:robust} the original HIER is \XfGemmaHierAcc\% against
\XfGemmaSaAcc\%). The original HIER's losses included a no-answer output of its
aggregator; the repaired HIER still returns no answer in \RrNoAnsMmluFix\% of
MMLU records. HIER verdicts are not evidence about planner-executor designs in
general. The one published implementation run, the
GSM8K debate of \citet{du2023debate} with the authors' released prompts, parser
and vote, was not detectably different from SC $k{=}8$ (\XwDDuSc, \XwIDuSc) at
\XwRatio{} times its tokens, on 100 items (Appendix~\ref{app:extra}), and with a
marked adaptation was \HmDDuSc{} points below SC $k{=}8$ on MATH levels 4 to 5
(Section~\ref{sec:hard}; a comparison across runs whose margin is below the
run-to-run drift, Appendix~\ref{supp:withinrun}); other implementations or tasks may favor coordination
more. HIER represents functional decomposition only on single-answer problems.

\paragraph{Cost and reproducibility.} Prefix caching was not tested; output-only
cost is its limiting case, and structured or compressed protocols that also
shorten what agents generate were not tested (Section~\ref{sec:cost}). Energy was
measured in the first HumanEval run and on \MgN{} GSM8K items, as GPU board power
on one GPU; the modeled energy of the other runs reuses the HumanEval fit, which
the GSM8K measurement checks (Section~\ref{supp:gsmenergy});
and the per-token
figures are specific to this GPU, runtime and model; the prefill and decode
asymmetry itself is known~\citep{krupp2026context}. Hardware and runtime version
change together between the two machines, so their effects cannot be separated.
The 8-bit key-value cache and flash attention of the RTX~4060 runs could affect
the long prompts of the coordination workflows more than the short SC calls; we
did not compare them with a 16-bit cache, but the GSM8K runs on the M4 and on the
RTX~4060 give SC $k{=}8$ minus coordination gaps of the same sign. Generations are
not bit-reproducible: same-seed reruns matched $\cpMathGeAgree$ to
$\cpMathDebAgree\%$ of final MATH and MMLU trace answers on the same laptop and
$\cpEngGeAgree$ to $\cpEngDebAgree\%$ of engineering answers across the two
machines; on the RTX~4060 even greedy decoding varied. What
reproduces exactly is the analysis: every table, figure and test is recomputed
from the logs without a model call.

\paragraph{MATH levels 4 to 5 run.} The run was interrupted and resumed: records
made before 10:26 UTC on 16 November came from a one-slot server, later ones from
a six-slot server. Of the \HmDuCalls{} calls of Du et al.\ debate, \HmDuGeCtx{}
reached the 8{,}192-token context (largest \HmDuMaxCtx).

\section{MATH generation cap}
\label{app:trunc}

At the original 640-token cap, 15\% of single-call MATH outputs had no parseable
answer, and 7.5 to 11.7\% of coordination outputs, against at most 1.7\% for any
configuration at 1{,}024. Every configuration improved at 1{,}024
(Table~\ref{tab:trunc}a); the single call improved most, so the SC $k{=}8$ minus SA
gap narrowed from $+15.0$ to $+8.3$ points. The SC $k{=}8$ minus coordination
gaps changed little: debate from $+8.3$ to $+7.5$, GE from $+10.0$ to $+9.2$, and
HIER from $+11.7$ to $+13.3$. All other numbers of the original 60-item MATH run are at 1{,}024.

\paragraph{Levels 1 to 3 at the 2{,}048 cap.} The rerun protocol reran all
\MeN{} items of levels 1 to 3 with seeds 1 to 3 at the 2{,}048 cap with the
8{,}192-context alias (the cap and alias of the levels 4 to 5 run), for its
equal-cap difficulty test (C5, Section~\ref{sec:hard}); HIER here is the repaired
HIER, the same prompt as the HIER of the 1{,}024 run. No call reached the
8{,}192-token context (largest \RrFvCtxMax{} of \RrFvCalls{} calls).
Table~\ref{tab:trunc}b compares each configuration with the 1{,}024-cap run on
the same items and seeds (exploratory, unadjusted); no difference excludes zero.
Table~\ref{tab:crosstask} keeps the 1{,}024-cap run, as the protocol specifies.

\begin{table}[!htbp]\centering\footnotesize
\caption{MATH levels 1 to 3 at different token caps. (a) The original 60-item run
(two seeds): accuracy (\%) at the earlier 640 cap and at the 1{,}024 cap used for
every other number of that run. (b) All \MeN{} items, seeds 1 to 3 (SA one greedy
seed): the 1{,}024-cap run of Table~\ref{tab:crosstask} and the 2{,}048-cap rerun,
accuracy (95\% item-bootstrap interval at 2{,}048) and total tokens; last column:
2{,}048 minus 1{,}024, points, 95\% hierarchical interval (unadjusted).}
\label{tab:trunc}
\begin{tabular}{@{}c@{}}
\multicolumn{1}{@{}l}{(a) 60 items} \\
%
\begin{tabular}{lrrr}
\toprule
Config & 640 cap & 1{,}024 cap & Change \\
\midrule
SA & 68.3 & 78.3 & +10.0 \\
SC $k{=}8$ & 83.3 & 86.7 & +3.3 \\
debate & 75.0 & 79.2 & +4.2 \\
GE & 73.3 & 77.5 & +4.2 \\
HIER & 71.7 & 73.3 & +1.7 \\
\bottomrule
\end{tabular}%

\end{tabular}\hfill
\setlength{\tabcolsep}{4pt}
\begin{tabular}{@{}l rr rr l@{}}
\multicolumn{6}{@{}l}{(b) \MeN{} items} \\
\toprule
& \multicolumn{2}{c}{Cap 1{,}024} & \multicolumn{2}{c}{Cap 2{,}048} & \\
\cmidrule(lr){2-3}\cmidrule(lr){4-5}
Config & Acc. & Tok. & Acc. & Tok. & 2{,}048 $-$ 1{,}024 \\
\midrule
SA & \MeSaAcc & \MeSaTok & \RrFvSaAcc{} {\footnotesize\RrFvSaCI} & \RrFvSaTok & \RrFvCapSaD{} {\footnotesize\RrFvCapSaI} \\
SC $k{=}8$ & \MeSceightAcc & \MeSceightTok & \RrFvSceightAcc{} {\footnotesize\RrFvSceightCI} & \RrFvSceightTok & \RrFvCapSceightD{} {\footnotesize\RrFvCapSceightI} \\
SC $k{=}12$ & \MeSctwelveAcc & \MeSctwelveTok & \RrFvSctwelveAcc{} {\footnotesize\RrFvSctwelveCI} & \RrFvSctwelveTok & \RrFvCapSctwelveD{} {\footnotesize\RrFvCapSctwelveI} \\
debate & \MeDebAcc & \MeDebTok & \RrFvDebAcc{} {\footnotesize\RrFvDebCI} & \RrFvDebTok & \RrFvCapDebD{} {\footnotesize\RrFvCapDebI} \\
GE & \MeGeAcc & \MeGeTok & \RrFvGeAcc{} {\footnotesize\RrFvGeCI} & \RrFvGeTok & \RrFvCapGeD{} {\footnotesize\RrFvCapGeI} \\
HIER & \MeHierAcc & \MeHierTok & \RrFvHierAcc{} {\footnotesize\RrFvHierCI} & \RrFvHierTok & \RrFvCapHierD{} {\footnotesize\RrFvCapHierI} \\
\bottomrule
\end{tabular}
\end{table}

\paragraph{The difficulty interaction with unequal caps.} The levels 4 to 5
protocol named as primary the interaction (debate minus SC $k{=}8$ on levels 4 to
5, cap 2{,}048) minus (the same on all \MiNEasy{} items of levels 1 to 3 at the
1{,}024 cap, run afterwards on the same machine and harness). It is \MiDDeb{}
points (\MiIDeb, \MiPDeb), opposite in sign to that protocol's prediction of a
positive value, with an interval that includes zero (its strata also come from
different runs; Section~\ref{supp:withinrun}); for GE and HIER (no
prediction) it is \MiDGe{} (\MiIGe, \MiPGe) and \MiDHier{} (\MiIHier, \MiPHier).
On levels 1 to 3 at 1{,}024, debate, GE and HIER minus SC $k{=}8$ were
\MiDEasyDeb{} \MiIEasyDeb, \MiDEasyGe{} \MiIEasyGe{} and \MiDEasyHier{}
\MiIEasyHier{} points. The strata differ in token cap (\MiCapHard{} against
\MiCapEasy), a confound that protocol names; the rerun protocol's C5 removes it
and replaces this interaction as the primary difficulty test
(Section~\ref{sec:hard}).

\section{GSM8K rerun with raw outputs and extraction audit}
\label{app:audit}

\paragraph{Design.} The matrix runs logged each call's extracted answer but not
its text. In November 2026 GSM8K was rerun with the raw text of every call kept,
on the RTX~4060 (Ollama 0.40.1, the model digest of the matrix runs), on the
first \AuNitems{} items of the loader order (ids in
\texttt{data/gsm8k\_rerun\_items.json}), which are the 80 matrix items and 20 more,
with seeds 1 to 3 at the 640-token cap; SA is greedy and has one seed.
These are the first \AuNitems{} items of the \RrNGsm-item GSM8K run of the main
text, whose other items ran later on a six-slot server. The
item count, the three seeds and the cap-2{,}048 check below were chosen after seeing
the matrix results, and so was the 5-point margin of Table~\ref{tab:equiv} used
here. The cap-2{,}048 check served the same weights under a model alias with an
8{,}192-token context. Debate, GE and HIER were also rerun on the Apple M4 on the
80 matrix items with seed~1, for comparison with the July predictions; SC
$k{=}8$ was added to that run later. Table~\ref{tab:rerun}a gives accuracy and
cost, Table~\ref{tab:rerun}b the run-to-run change and Table~\ref{tab:rerun}c the
extraction audit.

\begin{table}[!htbp]\centering\footnotesize
\caption{GSM8K rerun with the raw text of every call kept (RTX~4060; first
\AuNitems{} items, including the 80 matrix items; seeds 1 to 3, SA one greedy
seed). (a) Accuracy as
scored by the harness (Acc.) and with the audit reading of the flagged calls
(Read), tokens per query and differences in points (95\% hierarchical intervals,
unadjusted); lower block: 2{,}048-token cap, not read. (b) Run-to-run change
against the July matrix. (c) Extraction audit of the answer-bearing calls of both
reruns; flagged calls were read by an LLM reader that saw the gold answer
(categories in the text; $^{*}$the first \AuMacScRecs{} records). \hiernote}
\label{tab:rerun}
\setlength{\tabcolsep}{4pt}
\begin{tabular}{@{}lrrrrrll@{}}
\multicolumn{8}{@{}l}{(a) Accuracy and cost} \\
\toprule
Config & Cap & Acc. & Read & Tok. & Out & SC $k{=}8$ $-$ config & Config $-$ SA \\
\midrule
%
SA & 640 & 73.0 & 73.0 & 355 & 225 & $+11.7$ {\footnotesize $[+5.0,+19.0]$} & -- \\
SC $k{=}8$ & 640 & 84.7 & 84.7 & 2{,}935 & 1{,}898 & -- & -- \\
debate & 640 & 78.7 & 79.7 & 4{,}493 & 1{,}785 & $+6.0$ {\footnotesize $[+1.3,+10.7]$} & $+5.7$ {\footnotesize $[-1.3,+13.0]$} \\
GE & 640 & 79.0 & 79.3 & 2{,}559 & 829 & $+5.7$ {\footnotesize $[+1.3,+10.3]$} & $+6.0$ {\footnotesize $[-0.3,+12.3]$} \\
HIER & 640 & 57.3 & 57.7 & 1{,}869 & 574 & $+27.3$ {\footnotesize $[+19.7,+35.3]$} & $-15.7$ {\footnotesize $[-24.0,-7.3]$} \\
\midrule
SC $k{=}8$ & 2{,}048 & 85.0 & -- & 2{,}956 & 1{,}919 & -- & -- \\
debate & 2{,}048 & 79.7 & -- & 4{,}583 & 1{,}828 & $+5.3$ {\footnotesize $[+0.3,+10.3]$} & -- \\%

\bottomrule
\end{tabular}

\medskip
\setlength{\tabcolsep}{4.5pt}
\begin{tabular}{@{}lrrrrll@{}}
\multicolumn{7}{@{}l}{(b) Run-to-run change and item mix (harness scoring)} \\
\toprule
& \multicolumn{4}{c}{Accuracy (\%)} & \multicolumn{2}{c}{SC $k{=}8$ $-$ config, 80 items} \\
\cmidrule(lr){2-5}\cmidrule(lr){6-7}
Config & Matrix, 80 & Rerun, 80 & Rerun, 20 & Rerun, \AuNitems & Matrix & Rerun \\
\midrule
%
SA & 78.8 & 71.2 & 80.0 & 73.0 & $+7.5$ & $+13.3$ {\footnotesize $[+5.8,+21.2]$} \\
SC $k{=}8$ & 86.2 & 84.6 & 85.0 & 84.7 & -- & -- \\
debate & 78.1 & 78.3 & 80.0 & 78.7 & $+8.1$ & $+6.2$ {\footnotesize $[+0.8,+12.1]$} \\
GE & 80.0 & 79.2 & 78.3 & 79.0 & $+6.2$ & $+5.4$ {\footnotesize $[+0.8,+10.4]$} \\
HIER\hiermark{} & 68.8 & 56.2 & 61.7 & 57.3 & $+17.5$ & $+28.3$ {\footnotesize $[+19.2,+37.5]$} \\%

\bottomrule
\end{tabular}

\medskip
\setlength{\tabcolsep}{4.5pt}
\begin{tabular}{@{}llrrrrrrrrr@{}}
\multicolumn{11}{@{}l}{(c) Extraction audit} \\
\toprule
Run & Config & Calls & Template & Flagged & A & B & B$_{-}$ & C & C$_{\mathrm{cap}}$ & C$_{+}$ \\
\midrule
%
RTX~4060 & SA & 100 & 0 & 0 & 0 & 0 & 0 & 0 & 0 & 0 \\
 & SC $k{=}8$ & 2{,}400 & 0 & 23 & 8 & 4 & 1 & 11 & 11 & 0 \\
 & debate & 900 & 0 & 90 & 47 & 13 & 10 & 30 & 30 & 7 \\
 & GE & 300 & 1 & 14 & 12 & 1 & 1 & 1 & 1 & 0 \\
 & HIER & 300 & 71 & 19 & 18 & 1 & 1 & 0 & 0 & 0 \\
\midrule
Apple M4 & SC $k{=}8$$^{*}$ & 96 & 0 & 11 & 9 & 0 & 0 & 2 & 1 & 0 \\
 & debate & 240 & 0 & 54 & 44 & 0 & 0 & 10 & 8 & 1 \\
 & GE & 80 & 1 & 13 & 10 & 2 & 1 & 1 & 0 & 0 \\
 & HIER & 80 & 15 & 15 & 15 & 0 & 0 & 0 & 0 & 0 \\
\midrule
Total &  & 4{,}496 & 88 & 239 & 163 & 21 & 14 & 55 & 51 & 8 \\%

\bottomrule
\end{tabular}
\end{table}

\paragraph{Accuracy.} SC $k{=}8$ is more accurate than debate by \AuTScDeb{}
($\AuTScDebP$), than GE by \AuTScGe{} and than HIER by \AuTScHier{} points,
the same direction as the matrix gaps of Table~\ref{tab:orig} ($+8.1$,
$+6.2$ and $+17.5$). The upper limits of the 90\% intervals for each workflow
minus SC $k{=}8$, one-sided 95\% bounds on the gain, are \AuUpDeb, \AuUpGe{} and
\AuUpHier{} points. Debate and GE are above the single call on point estimates
(\AuTDebSa{} and \AuTGeSa), with intervals that contain zero; HIER is below it
(\AuTHierSa). In the matrix, single-call accuracy on the 80 items was \EqAccSaGsm\%;
here it is \AuAccSa\% on 100 items.
Table~\ref{tab:rerun}b separates run-to-run change from item mix: the July matrix
on the 80 matrix items (two seeds, Apple M4) against the rerun on the same 80 items
(three seeds), on its 20 other items and on all \AuNitems, and SC $k{=}8$ minus each
configuration on the 80 items, in the matrix (point estimate; its intervals are in
Tables~\ref{tab:orig} and~\ref{tab:orig-dom}) and in the rerun. On the 80
matrix items, SC $k{=}8$, debate and GE in the rerun are within
\AuDriftMaxAbsSamePts{} points of their matrix accuracy, while the single call
fell from \AuDriftMatSa\% to \AuDriftReSa\% and HIER from \AuDriftMatHier\% to
\AuDriftReHier\%. The 20 added items do not account for the larger HIER gap: on
the 80 matrix items alone SC $k{=}8$ minus HIER is \AuTEightyScHier{} in the
rerun against \AuDriftGapMatHier{} in the matrix.

\paragraph{Truncation check.} At the 640 cap, \AuCapLoDebFinalHit{} of the
\AuCapLoDebFinalCalls{} final-round debate calls reached the cap (in
\AuCapLoDebFinalRecs{} of 300 records), and \AuCapLoScHit{} of
\AuCapLoScCalls{} SC $k{=}8$ calls. At 2{,}048 the counts are
\AuCapHiDebFinalHit{} and \AuCapHiScHit. Debate at 2{,}048 minus debate at 640 is
\AuTCapDeb{} points (SC $k{=}8$: \AuTCapSc), and SC $k{=}8$ minus debate at 2{,}048
is \AuTTwoScDeb{} ($\AuTTwoScDebP$). At 2{,}048, SC $k{=}8$ uses \AuTwoTokSc{}
total and \AuTwoOutSc{} output tokens per query, debate \AuTwoTokDeb{} and
\AuTwoOutDeb: SC $k{=}8$ is cheaper in total tokens and slightly more expensive
in output tokens.
\paragraph{Extraction audit.} The GSM8K extractor takes the first ``answer is''
followed by a number, and otherwise the last number in the text. The audit covers
every SA and SC call, the three final-round debate calls and the last call of GE
and HIER. A call is flagged if the harness read no number, no explicitly stated
answer was found, the stated answer differed from the harness reading, or the call
reached the cap; Template counts outputs that are only ``The answer is N.'' with a
literal N (scored wrong, nothing to read). Of the \AuCalls{} answer-bearing calls
of both reruns (\AuCallsGpu{} on the RTX~4060, \AuCallsMac{} on the M4),
\AuNflagged{} were flagged (Table~\ref{tab:rerun}c). Each flagged call was read
one by one by an automated LLM reader that saw the workflow label, the harness
reading and the gold answer, and sorted into categories A (the reading equals the
harness reading), B (the harness misread a stated answer; B$_{-}$: misreads that
turned a correct answer wrong) and C (no final answer stated; C$_{\mathrm{cap}}$:
cut off at the cap; C$_{+}$: scored correct anyway). For the M4 SC $k{=}8$ rows
the audit covers the first \AuMacScRecs{} records, those present when it ran. In \AuNA{} the harness reading was the stated answer. In
\AuNB{} the harness misread a stated answer: \AuNBagainst{} of these turned a
correct answer wrong, \AuNBfor{} turned a wrong answer correct, and \AuNBeither{}
were wrong either way. Typical misreads were a number from ``Agent 1'' or from a
step label, taken by the last-number fallback when the model wrote the template
line and stated the value elsewhere; a fraction read as its denominator; and a
clock time read as its minutes. The first-match rule misread \AuFirstMatch{} of
\AuFirstMatchCalls{} final-round debate calls on the RTX~4060, all in one record,
where the first match quoted another agent's answer. In \AuNC{} calls the text
states no final answer; \AuNCtrunc{} of them were cut off at the cap, and
\AuNCluck{} were scored correct because the fallback's last number happened to
equal the gold answer, all in debate. Rescoring with the audit reading leaves SA
and SC $k{=}8$ unchanged and moves debate from \AuAccDeb{} to \AuHandDeb\%, GE
from \AuAccGe{} to \AuHandGe\% and HIER from \AuAccHier{} to \AuHandHier\%
(Table~\ref{tab:rerun}a); SC $k{=}8$ minus debate becomes \AuTHandScDeb{}
($\AuTHandScDebP$), minus GE \AuTHandScGe{} and minus HIER \AuTHandScHier. On
the M4 the audit reading moves debate from \AuMacDeb{} to \AuMacHandDeb\%, GE from
\AuMacGe{} to \AuMacHandGe\% and HIER from \AuMacHier{} to \AuMacHandHier\%. This
audit covers GSM8K only, with one model and 100 items. Extraction on MMLU,
MMLU-Pro and HumanEval was not audited by reading (the first HumanEval run did
not log output text; Appendix~\ref{app:code} bounds its unparsed outputs, and the
rerun's extractor comparison is in Appendix~\ref{sec:code}). The MATH
levels 4 to 5 run has its own audit (next paragraphs and Section~\ref{sec:hard}).

\paragraph{MATH audit, read blind.} On the M4 we reran SC $k{=}8$, debate, GE
and HIER on the first \MaItems{} MATH items with seed 1 and output text logged;
all \MaRecords{} predictions equal the matrix run's. The \MaCalls{} outputs
that decide an answer (every SC sample, debate's final round, the last call of
GE and HIER) were read as shuffled text only, with the workflow, the item, the
gold answer and the harness reading hidden. A text-only rule resolved \MaAuto{}
outputs with a single boxed answer (\MaSpotAgree{} of \MaSpot{} sampled agree on
rereading) and an automated LLM reader read the other \MaManual. The harness
reading differs from the audit reading for \MaMisSc{} of \MaCallsSc{} SC samples and \MaMisCoord{} of
\MaCallsCoord{} coordination outputs, and no record changes correctness
(\MaFlips{} flips), so the accuracies stay at \MaAccSc\% for SC $k{=}8$,
\MaAccDeb\% for debate, \MaAccGe\% for GE and \MaAccHier\% for HIER.
Separately, the scorer marks a bare letter wrong on two multiple-choice items
whose gold answer is written with parentheses; this costs every workflow the
same \MaScorerRecords{} records. One seed, \MaItems{} items, levels 1 to 3.

\paragraph{MATH levels 4 to 5 audit.} The \HmFlagged{} flagged calls of
Section~\ref{sec:hard} were read by an automated LLM reader (eight parallel
instances) shown only the call text, blind to workflow, item, gold answer and
harness reading; the readings were frozen before the key was opened. LLM
judgments can change when the same item is judged again~\citep{yagubyan2026coinflip};
here no reading changed a record's correctness (Section~\ref{sec:hard}), so the
accuracies do not depend on the reader.

\paragraph{HIER without an answer.} HIER's last call is a greedy aggregator. In
\AuHierPcNoAns{} of \AuHierPcRecs{} RTX~4060 records (\AuHierPcNoAnsPct\%) and
\AuHierMacNoAns{} of \AuHierMacRecs{} M4 records (\AuHierMacNoAnsPct\%) it
returned only the line ``The answer is N.'', with a literal N and no number,
which is scored wrong. In the July matrix records (Table~\ref{tab:orig}),
\AuHierJulNoAns{} of \AuHierJulRecs{} GSM8K HIER records
(\AuHierJulNoAnsPct\%) and \AuHierMmluNoAns{} of \AuHierMmluRecs{} MMLU records
had no parseable answer; their texts were not logged, so we cannot say whether
they were the same output. HIER accuracy is \AuAccHier\% (RTX~4060) and
\AuHierMacAcc\% (M4) in the reruns, against \accHier\% in the matrix. Among
records with an answer, HIER scored \AuHierPcAccAns\% on the RTX~4060, and the
single call scored \AuHierPcSaSameAns\% on the same records. Of the
\AuTHierSa{} points between HIER and the single call in this rerun,
\AuHierPcLossNoAns{} come from the records without an answer and
\AuHierPcLossAns{} from the others. On the M4, HIER scored \AuHierMacAccAns\%
among answered records, against \AuHierMacJulSaSameAns\% for the July single
call on the same items; in the July matrix the figure was \AuHierJulAccAns\%
against a single call at \EqAccSaGsm\%. We did not identify why the no-answer rate
differs between July and November. Same-seed reruns do not reproduce the July
generations: on the M4, debate, GE and HIER matched \AuReproDeb, \AuReproGe{}
and \AuReproHier{} of 80 July seed-1 predictions, and SC $k{=}8$ matched
\AuReproSc{} of 80. The RTX~4060 runs Ollama 0.40.1; the M4 reports 0.30.10, the
version recorded for the July runs; the model digest is the same on both.

\section{Published debate and repaired planner-executor (GSM8K)}
\label{app:extra}

\paragraph{Design.} Workflows, scoring, tests and test families were fixed in a
protocol committed before either run
(\texttt{protocols/EXTRA\_WORKFLOWS\_PROTOCOL.md}). \emph{Du et al.\ debate} is
the debate of \citet{du2023debate} with the authors' released GSM8K prompts,
answer parser and vote (three agents, one debate round,
six calls), compiled from their released files, not retyped; $T{=}0.7$ and the
640 cap are ours (theirs sets neither). Its primary score is their parser
and vote (a missing vote is wrong); the harness extractor and majority are
reported beside it. \emph{HIERFIX} is HIER
$M{=}3$ with one change: the aggregator's last line, ``End with exactly one line:
`The answer is N.'\,'', gains ``with N replaced by the final number.'' The wording
was written after seeing the aggregator echo the template line and was not tuned
on accuracy. Both ran on the RTX~4060 on the \AuNitems{} rerun items of
Appendix~\ref{app:audit}, seeds 1 to 3, cap 640, and the comparators are that
rerun's records, made with the 4{,}096-context model alias on a one-slot server
(the new workflows: the 8{,}192 alias of the same weights, six slots). Tests: the hierarchical paired bootstrap of
Section~\ref{sec:setup} against SC $k{=}8$, fixed in advance. That protocol named a
Holm family of three (these two comparisons and Du et al.\ debate on MATH levels 4
to 5, Section~\ref{sec:hard}). In this paper the single primary family is the
five tests of the rerun protocol (Section~\ref{sec:setup}), so these
comparisons are exploratory; the Du et al.\ comparator on MATH levels 4 to 5 is not
cost-matched by that protocol's rule. The $p$
values in Table~\ref{tab:extrawf} and below are unadjusted.

\begin{table}[!ht]\centering\footnotesize
\caption{The published debate of Du et al.\ and HIERFIX on GSM8K (\AuNitems{}
items, seeds 1 to 3, cap 640) beside the configurations of the rerun of
Table~\ref{tab:rerun} on the same items (single call: greedy, one seed). Tokens:
mean total per item; minus SC $k{=}8$: points, 95\% hierarchical interval,
unadjusted $p$; No ans.: \% of records without an answer (Du et al.\ scoring: no
vote).}
\label{tab:extrawf}
\setlength{\tabcolsep}{4pt}
\begin{tabular}{lrrrlrr}
\toprule
Workflow & Calls & Acc.\ (\%) & Tokens & Minus SC $k{=}8$ & $p$ & No ans.\ (\%) \\
\midrule
%
Single call (greedy, 1 seed) & 1 & 73.0 & 355 & $-11.7$ $[-19.0,-5.0]$ & ${<}0.001$ & 0.0 \\
SC $k{=}8$ & 8 & 84.7 & 2{,}935 & -- & -- & 0.0 \\
debate, ours ($N{=}3$, $R{=}1$) & 6 & 78.7 & 4{,}493 & $-6.0$ $[-10.7,-1.3]$ & $0.006$ & 0.0 \\
Du et al.\ debate, their scoring & 6 & 84.0 & 5{,}094 & $-0.7$ $[-5.0,+3.7]$ & $0.75$ & 0.0 \\
\quad same runs, our scoring & 6 & 81.3 & 5{,}094 & $-3.3$ $[-9.0,+2.0]$ & $0.21$ & 0.0 \\
HIER, original & 5 & 57.3 & 1{,}869 & $-27.3$ $[-35.3,-19.7]$ & ${<}0.001$ & 23.7 \\
HIERFIX (aggregator line repaired) & 5 & 70.3 & 1{,}891 & $-14.3$ $[-21.3,-7.3]$ & ${<}0.001$ & 1.3 \\%

\bottomrule
\end{tabular}
\end{table}

\paragraph{Results.} Du et al.\ debate scored \XwAccDu\% (\XwAccDuH\% under the
harness extractor) against \XwAccSc\% for SC $k{=}8$ (\XwDDuSc, \XwIDuSc, \XwPDuSc) at \XwRatio{} times its total tokens; the
90\% upper limit is \XwUpDuSc, so a gain of 5 points is excluded (unadjusted) and
a gain of any size is not. Minus our debate it was \XwDDuDeb{} (\XwIDuDeb,
\XwPDuDeb) and minus the single call \XwDDuSa{} (\XwIDuSa, \XwPDuSa), unadjusted. No vote was missing, \XwDuCapPct\% of
calls hit the cap, the largest call (prompt plus output) was \XwDuMaxCtx{} tokens, and the scorings disagree
on \XwDuDisagree{} of 300 records. For HIERFIX the extractor found no answer in
\XwNoAnsFix\% of records (HIER: \XwNoAnsHier\%) and accuracy rose \XwFixHierAbs{}
points (\XwIFixHier, \XwPFixHier) to \XwAccFix\%: not detectably different from the
single call (\XwDFixSa, \XwIFixSa, \XwPFixSa), below SC $k{=}8$ (\XwDFixSc,
\XwIFixSc) at \XwTokFix{} against \XwTokSc{} tokens, and below the first
\XwKmatch{} samples of each SC $k{=}8$ record (\XwTokPref{} tokens, \XwAccPref\%;
\XwDFixPref, \XwIFixPref, post hoc). The aggregator still writes ``The answer is
N.'' in \XwLitFix\% of HIERFIX records (\XwLitHier\% for HIER) but now usually adds
the number (most often ``N = 4''), which the unchanged extractor reads. On MATH levels 4 to 5, Du et al.\ debate minus
SC $k{=}8$ is \HmDDuSc{} (\HmPDuSc) and minus our debate \HmDDuDeb{} (\HmPDuDeb),
unadjusted (Section~\ref{sec:hard}); both compare runs, and the first margin is
below the run-to-run drift (Appendix~\ref{supp:withinrun}). One model, 100 GSM8K items. The repaired
HIER of the main text uses this HIERFIX wording on GSM8K and was rerun on all
\RrNGsm{} items (Appendix~\ref{app:hierorig}).

\section{Model size and the 70B probe}
\label{app:scale}

The 70B probe used Llama-3.3-70B-Instruct through an OpenAI-compatible API
($\sevCalls$ calls, routed by price to $\sevNProviders$ providers), on the same
$\sevN$ GSM8K items as the main matrix, with the prompts, parser, 640-token cap,
temperatures, seed derivation and workflow code unchanged, one seed, and the
design fixed before the first call (Table~\ref{tab:probes}b); it cost
USD~$\sevSpendUsd$. SA, SC $k{=}4$ and SC $k{=}8$ all reach $\sevAccSa\%$ and
debate $\sevAccDeb\%$; the items are concordant except one, which the three
sampling configurations answer correctly and debate does not, so SC $k{=}8$ minus
debate is $\sevDeltaEight$ points ($[\sevCiLoEight,\sevCiHiEight]$, exploratory).
Debate ($\sevTokDeb$ tokens per query) costs more than SC $k{=}8$
($\sevTokSceight$). The debate traces sit in the losing region of
\eqref{eq:cc-odds}: with round-0 accuracy $a{=}\sevCritAfrac$, debate repaired
$\sevCritFix$ of $\sevCritInitWrong$ initially wrong items and corrupted
$\sevCritCor$ of $\sevCritInitRight$ correct ones. The counts are small, so this
is consistent with the identity's direction rather than a test of it. Hosted
sampling is not reproducible even with a fixed seed, the provider varied across
calls, and token counts use the Llama-3 tokenizer, so they are comparable only
across its own rows. Table~\ref{tab:predictive}b counts the 3B and 70B GSM8K traces in other
units.
\section{Diversity probes}
\label{app:diversity}

Table~\ref{tab:probes}d gives the two diversity probes of
Appendix~\ref{supp:robust}: persona debate gives each of three agents on one model
a distinct persona and temperature ($0.3$, $0.7$, $1.0$), and mixed-model debate
uses Qwen2.5-3B, Llama-3.2-3B and Gemma-2-2B. Both diversified debates are more expensive than SC
$k{=}8$ and less accurate, with intervals above zero, so both are robustly
dominated; neither is distinguishable from homogeneous debate (persona debate
$\evDivDivDeb$, $[\evDivDivDebLo,\evDivDivDebHi]$; mixed-model debate
$\evDivHetDeb$, $[\evDivHetDebLo,\evDivHetDebHi]$, each minus homogeneous
debate). The secondary item-level bootstrap gives narrower intervals:
persona debate minus homogeneous debate $-1.2$, $[-7.5,+5.0]$; persona debate
minus the single call $-1.9$, $[-7.5,+3.8]$; SC $k{=}8$ minus mixed-model debate
$+13.1$, $[+6.2,+20.0]$. These are the intervals quoted in the short workshop version of this
paper; every other number the two versions share is identical, and the conclusions
are the same under both tests. The mixed-model run did not log
per-agent answers, so we cannot say which agents' errors drove its lower point
estimate.

\section{Agreement-gated routing diagnostic}
\label{app:router}

The agreement gate draws two samples (SC $k{=}2$) and answers if they agree;
otherwise it escalates to a higher-budget configuration chosen on a training
split (a fixed 60/40 split by item hash; \texttt{harness/router.py}). It is an
instance of adaptive self-consistency~\citep{aggarwal2023adaptive} and cascade
routing~\citep{chen2023frugalgpt}. The fit selected SC $k{=}2$ on every task, so
the policy reduces to sampling twice everywhere and the gate changes the outcome
only on the few disagreeing items. The probes and the fixed-configuration
baselines use the 640-token cap on all three tasks, including MATH. On held-out
splits of $\routerNTest$, 31 and 21 items (GSM8K, MMLU, MATH), 2, 6 and 7 queries
escalated. The router reached $\routerAccGsm\%$ at $\routerTokGsm$ tokens per query
on GSM8K, equal to the best fixed sampling accuracy on that split (SC $k{=}4$,
86.5\% at 1{,}478 tokens); $\routerAccMath\%$ at $\routerTokMath$ tokens on MATH,
equal to SC $k{=}4$ (83.3\% at 1{,}909 tokens), while debate reached 85.7\% at
5{,}971; and $\routerAccMmlu\%$ at $\routerTokMmlu$ tokens on MMLU, where debate and
HIER reached 54.8\%. On splits of 21 to 31 items one item moves accuracy by 3 to 5
points, so these numbers are directional. The original probe reused the
generation seeds of the matrix SC $k{=}2$ configuration; a probe with a fresh
seed moved the two-sample agreement rate over all 80 GSM8K items from 79 to
76\%.

\section{Held-out test of the accounting identity: details}
\label{app:criterion}

Table~\ref{tab:S-splits}a gives the protocol's pre-specified pilot-split analysis:
per cell, the share of the $\cpNsplits$ random splits on which each rule's adopt
decision matched the sign of the held-out net change (not adopting is correct
when $\Delta\le0$), and the mean absolute error of the predicted change. Each split
takes a $\cpM$-item pilot; R1 plugs the pilot's $a$, $p_{\mathrm{fix}}$ and
$p_{\mathrm{cor}}$ into \eqref{eq:cc}, R2 uses the pilot's $a$ with
$p_{\mathrm{fix}}$ and $p_{\mathrm{cor}}$ pooled from the same workflow on the
other tasks, and R3 adopts if and only if the pilot's $a<\tfrac12$. The splits of one cell share most of their items,
so they are not independent tests, and the per-cell
Table~\ref{tab:predictive} is the primary presentation. Table~\ref{tab:S-splits}b
gives pooled correction and corruption rates (Wilson interval for $a$, transformed
to the odds; Wilson-based MOVER and item-cluster bootstrap intervals for the
ratio; a cell-stratified item bootstrap for $\Delta$), and Table~\ref{tab:S-pilot}
the rules at pilot sizes of 10 to 40 items. The plug-in rule improves only slowly with pilot size (decision
accuracy $\cpSensAccRoneTen\%$ at $m{=}10$ and $\cpSensAccRoneForty\%$ at
$m{=}40$, against $\cpAccNever\%$ for never adopting), and its error stays above
that of predicting no change at every size. Across cells its predictions were
uncorrelated with the held-out effects (median $r = \cpCorrRone$ over splits).

\begin{table}[!htbp]\centering\footnotesize
\caption{The accounting identity as a decision rule on held-out items. (a)
Pre-specified pilot-split analysis per cell: decision accuracy (\%) of rules R1 to
R3 and mean absolute error (MAE, points) of the predicted change, over
\cpNsplits{} overlapping splits per cell. (b) Pooled estimates from summed item
counts. The rules by pilot size: Table~\ref{tab:S-pilot}.}
\label{tab:S-splits}
\begin{tabular}{@{}c@{}}
\multicolumn{1}{@{}l}{(a) Pilot splits ($m{=}\cpM$)} \\
\setlength{\tabcolsep}{6pt}%
\begin{tabular}{@{}lrrrrrr@{}}
\toprule
Cell & $\Delta$ (pts) & \multicolumn{3}{c}{Accuracy (\%)} & \multicolumn{2}{c}{MAE (pts)} \\
\cmidrule(lr){3-5}\cmidrule(l){6-7}
& & R1 & R2 & R3 & R1 & R2 \\
\midrule
GSM8K 3B debate & $-3.8$ & 78 & 92 & 92 & 6.7 & 9.0 \\
GSM8K 3B GE & $-3.8$ & 93 & 100 & 100 & 4.5 & 6.8 \\
GSM8K 70B debate & $-1.2$ & 100 & 100 & 100 & 2.4 & 14.4 \\
MATH 3B debate & $-5.0$ & 88 & 99 & 99 & 6.3 & 4.7 \\
MATH 3B GE & $+1.2$ & 3 & 45 & 45 & 7.6 & 10.6 \\
MMLU 3B debate & $-6.2$ & 82 & 70 & 96 & 7.1 & 6.1 \\
MMLU 3B GE & $-6.2$ & 81 & 80 & 96 & 7.5 & 5.1 \\
Eng. 3B debate & $+1.3$ & 22 & 71 & 71 & 7.3 & 7.5 \\
Eng. 3B GE & $+2.7$ & 50 & 89 & 88 & 7.0 & 7.3 \\
\midrule
\multicolumn{2}{@{}l}{Mean over the 9 cells} & 66.4 & 82.8 & 87.7 & 6.3 & 7.9 \\
\multicolumn{2}{@{}l}{Always / never adopt (accuracy)} & \multicolumn{5}{l}{25.1 / 74.9} \\
\multicolumn{2}{@{}l}{Predict $\Delta{=}0$ / other tasks' pooled $\Delta$ (MAE)} & \multicolumn{5}{l}{3.9 / 4.2} \\
\bottomrule
\end{tabular}%

\end{tabular}

\medskip
\begin{tabular}{@{}c@{}}
\multicolumn{1}{@{}l}{(b) Pooled estimates} \\
\setlength{\tabcolsep}{2.4pt}%
\begin{tabular}{@{}lrrrrrrrr@{}}
\toprule
Pool & Items & $a$ & $p_{\mathrm{fix}}$ & $p_{\mathrm{cor}}$ & Ratio [MOVER] & [Bootstrap] & $a/(1-a)$ [CI] & $\Delta$ (pts) [CI] \\
\midrule
debate cells & 470 & 0.64 & 0.17 & 0.13 & 1.32 [0.85, 2.03] & [0.84, 2.02] & 1.81 [1.50, 2.19] & $-2.3$ [$-5.7$, $+1.1$] \\
GE cells & 390 & 0.58 & 0.17 & 0.14 & 1.23 [0.77, 1.96] & [0.75, 1.99] & 1.36 [1.12, 1.67] & $-0.8$ [$-4.6$, $+3.1$] \\
All cells & 860 & 0.61 & 0.17 & 0.13 & 1.28 [0.93, 1.75] & [0.92, 1.75] & 1.59 [1.39, 1.82] & $-1.6$ [$-4.2$, $+0.9$] \\
Blind cells & 620 & 0.52 & 0.17 & 0.18 & 0.97 [0.69, 1.36] & [0.69, 1.36] & 1.10 [0.94, 1.29] & $-1.1$ [$-4.4$, $+2.1$] \\
\bottomrule
\end{tabular}%

\end{tabular}
\end{table}

\begin{table}[htbp]\centering\footnotesize
\caption{The decision rules of Table~\ref{tab:S-splits}a by pilot size $m$:
decision accuracy (\%) of R1 and R2 and mean absolute error (MAE, points) of R1,
R2 and of predicting no change (zero).}
\label{tab:S-pilot}
\setlength{\tabcolsep}{6pt}%
\begin{tabular}{@{}rrrrrr@{}}
\toprule
& \multicolumn{2}{c}{Accuracy (\%)} & \multicolumn{3}{c}{MAE (pts)} \\
\cmidrule(lr){2-3}\cmidrule(l){4-6}
Pilot $m$ & R1 & R2 & R1 & R2 & zero \\
\midrule
10 & 63.3 & 84.4 & 9.6 & 8.3 & 3.6 \\
20 & 65.2 & 83.6 & 7.1 & 8.1 & 3.7 \\
30 & 66.4 & 82.8 & 6.3 & 7.9 & 3.9 \\
40 & 67.2 & 82.2 & 5.9 & 8.0 & 4.0 \\
\bottomrule
\end{tabular}%

\end{table}

\section{Engineering task: run details}
\label{app:proeng}

The single-call pilot at the 640-token cap reached the cap on
$\truncPilotNProEng$ of $\nItemsProEng$ calls ($\truncPilotProEng\%$). The rule
fixed before the run (rerun everything at 1{,}024 tokens if at least 5\% of single
calls reach 640) used only the truncation count. At 1{,}024, $\truncSAProEng\%$ of
single calls still reach the cap. Ollama stops a generation whose recent tokens
are all identical and returns an error; this never occurred on GSM8K, MMLU or
MATH, and here it occurred for $\nAbortsProEng$ of the $\nCallsProEng$ calls. Each
such call is recorded as what the runtime produced (the text streamed before the
stop, its streamed token count, and the prompt's token count), and the answer is
parsed as for any other call. On this server greedy outputs were not
bit-reproducible across repeated calls with the same seed.

\section{Code task: details of the first run}
\label{app:code}

In the first run all $\nItemsCode$ HumanEval problems were used in the harness's fixed order with
the seven configurations ($\nRecordsCode$ records, $\nCallsCode$ model calls).
Each program ran in a Docker container with no network, 512\,MB of memory, one
CPU, a read-only file system and an unprivileged user, with a 10\,s limit for
the whole hidden test; execution time is outside the timed model calls and the
energy integral. Table~\ref{tab:code-orig}b separates the vote from its inputs:
the pass rate of the individual programs the vote is taken over (Per-sample; for
debate, the final-round agents), the share of queries with at least one passing
program (Any) and the share in which no program occurs twice (No repeat), so that
the exact-program vote falls to the first sample; Ex.\ vote is pass@1 under the
secondary rule, Pareto the share of seed-aware resamples in which a configuration
is non-dominated in tokens and in joules, and s/query the mean latency of one
sequential stream. At
least one of eight sampled programs passed the hidden tests in
$\anySampleSCEightCode\%$ of queries; this share is descriptive only, since the
hidden tests cannot be used to choose. The secondary vote changed the selected
program in $\changedSCFourCode$ ($k{=}4$), $\changedSCEightCode$ ($k{=}8$) and
$\changedDebateCode$ (debate) of the 328 records of each configuration; it was
computed after the run from the logged candidates, and its newly selected
programs were scored on the Apple M4 under the macOS sandbox. As a check of that
scorer, all $\rescoreNCode$ distinct logged final programs were re-scored there,
and all $\rescoreAgreeCode$ results matched the RTX~4060 container.

The design read \texttt{nvidia-smi} power every 200\,ms. Under the installed
driver that field and the instantaneous-power and cumulative-energy queries
returned no value, while the driver's buffer of board-power samples was
available. Before any record with energy was written, the sampler was changed to
read that buffer through NVML (about one sample every 20\,ms with host
timestamps); the integration over each call's interval was unchanged. A first
launch that wrote 17 single-call records without energy was set aside unused and
the matrix restarted. The idle draw with the model loaded was $\idleStartCode$\,W
before the run and $\idleEndCode$\,W after it. The per-call energy fit has an
intercept of $\regIcptCode$\,J when the intercept is left free (Section~\ref{sec:code-orig}
uses the fit with the intercept constrained to be non-negative). Calls shorter than 0.3\,s are covered by only a
few power samples, and the per-token energy figures are specific to this GPU,
runtime and model.

\paragraph{Programs that could not be parsed.} The run logged the extracted
programs (per sample for SC and debate), token counts and timings, but not the
text of any model output. The unparsed records therefore could not be read or rescored, and
this audit covers counts and bounds only. Table~\ref{tab:code-orig}c gives the
unparsed records per configuration (Unp.), how many ended at the 1{,}024-token cap
(Cap), the wrong parsed records whose extracted block is test or usage code (Test,
from the extractor's code), and three versions of the single call minus workflow
and SC $k{=}8$ minus workflow gaps, pooled over seeds: as logged (Log); if every
unparsed record not at the cap had passed (Up, an upper bound for the workflow);
and over parsed records only (Par). Of the \HeUnpTot{} unparsed records in all configurations,
\HeUnpNotCap{} did not end at the cap. Per call, \HePsScUnp{} of \HePsScN{} SC
samples (\HePsScPct\%) and \HePsDebUnp{} of \HePsDebN{} final-round debate agent
outputs (\HePsDebPct\%) had no parseable program. Under the upper bound, SC $k{=}8$ minus GE
would be \HeGapScGeUp{} points, so GE would be above SC $k{=}8$, while debate
and HIER would stay below it. By the extractor's code (no output was read), it takes the last fenced code block, and among wrong records with a parsed
program the extracted block is test or usage code, with the entry function left
as a stub, in \HeStubDeb{} debate, \HeStubGe{} GE and \HeStubHier{} HIER records,
\HeStubScRange{} per SC configuration and \HeStubSa{} single-call records,
scored wrong and not rescorable, since the presented function was not saved. Rescoring \HeRescored{} logged programs on the Apple
M4 reproduced all \HeRescored{} logged scores.

\section{Cross-model replication: details}
\label{supp:xmodel}

Section~\ref{sec:xmodel} summarizes this replication. Each model was served by
vLLM 0.9.2 through its OpenAI-compatible endpoint, with the main runs' prompts,
temperatures (0 for the single call and the HIER aggregator, 0.7 otherwise) and
per-request seeds; the other sampling parameters are each model's own generation
defaults. Thinking models ran with thinking on; the client splits each completion
at the first \texttt{</think>}, the extractor reads only the visible part, a call
that hits the cap inside its think block has no answer, and other agents receive
only the visible part. Generation caps are higher for thinking models (4{,}096 on
GSM8K, 8{,}192 on MATH) so that the think block fits. The single call is greedy
with thinking on, which the model's authors advise against; it accounts for part
of its truncation. The thinking models (Qwen/Qwen3-4B and Qwen/Qwen3-8B) ran at
bf16 on one NVIDIA H100 each with prefix caching on. The non-thinking models
(microsoft/Phi-4-mini-instruct and Qwen/Qwen2.5-3B-Instruct) ran at fp16 on one
NVIDIA T4 each (vLLM's V0 engine, prefix caching off, since its prefix-caching kernel fails in fp16 on
this GPU), with the main runs' caps (640 on GSM8K, 1{,}024 on MATH), seeds 1 to 3
complete and no failed request. Qwen2.5-3B-Instruct is here the unquantized
checkpoint served by vLLM, not the 4-bit Ollama build of the main runs, so its
differences from those runs mix precision, serving stack and sampling
implementation. Every run is complete: Qwen3-8B with seeds 1 and 2 on both tasks
(a third seed was not run), the other models with seeds 1 to 3, so every item of a
run has the same seeds.
Tables~\ref{tab:xmodel-supp} and~\ref{tab:xmodel-supp-math} give every configuration. The analysis script reuses
the main analysis functions (\texttt{scripts/analyze\_rev3\_reruns.py},
\texttt{scripts/analyze\_rev3\_costs.py}) and checks that its per-item cells equal
theirs.

\begin{table}[!htb]\centering\footnotesize
\caption{Cross-model replication per configuration, GSM8K (first 500 items): accuracy (\%) with 95\% item
bootstrap interval (10{,}000 resamples, seed 0), mean total and output tokens per
query, share of calls that hit the generation cap (Cap, \%; SC $k{=}2,4$ reuse SC
$k{=}8$'s first calls) and share of records with no extracted answer (None, \%).
HIER is the repaired HIER. Generated by
\texttt{scripts/cloud/cross\_model\_analysis.py}.}
\label{tab:xmodel-supp}
\setlength{\tabcolsep}{5pt}
\begin{tabular}{@{}lrrrrr@{}}
\toprule
Configuration & Acc. & Total tok. & Output tok. & Cap & None \\
\midrule
%
\multicolumn{6}{@{}l}{\textit{Qwen/Qwen3-4B, thinking on, cap 4{,}096, 500 items, seeds 1 to 3}} \\
\quad SA & 91.8 {\footnotesize[89.4,94.0]} & 1{,}004 & 897 & 2.6 & 2.6 \\
\quad SC $k{=}2$ & 92.7 {\footnotesize[90.4,94.7]} & 1{,}992 & 1{,}777 & -- & 1.4 \\
\quad SC $k{=}4$ & 92.9 {\footnotesize[90.7,95.0]} & 4{,}019 & 3{,}591 & -- & 0.9 \\
\quad SC $k{=}8$ & 93.2 {\footnotesize[91.0,95.3]} & 8{,}071 & 7{,}214 & 2.5 & 0.5 \\
\quad debate & 93.8 {\footnotesize[91.7,95.7]} & 5{,}956 & 4{,}534 & 1.7 & 0.6 \\
\quad GE & 93.3 {\footnotesize[91.1,95.2]} & 4{,}543 & 3{,}376 & 1.3 & 0.5 \\
\quad HIER & 92.5 {\footnotesize[90.3,94.5]} & 4{,}870 & 3{,}856 & 1.6 & 1.5 \\
\addlinespace[2pt]
\multicolumn{6}{@{}l}{\textit{Qwen/Qwen3-8B, thinking on, cap 4{,}096, 500 items, seeds 1 and 2}} \\
\quad SA & 93.0 {\footnotesize[90.6,95.2]} & 951 & 844 & 3.6 & 3.2 \\
\quad SC $k{=}2$ & 94.2 {\footnotesize[92.1,96.1]} & 1{,}912 & 1{,}698 & -- & 1.1 \\
\quad SC $k{=}4$ & 94.3 {\footnotesize[92.2,96.2]} & 3{,}853 & 3{,}425 & -- & 0.8 \\
\quad SC $k{=}8$ & 94.5 {\footnotesize[92.4,96.4]} & 7{,}764 & 6{,}907 & 2.5 & 0.7 \\
\quad debate & 94.3 {\footnotesize[92.2,96.2]} & 5{,}739 & 4{,}425 & 1.9 & 0.6 \\
\quad GE & 94.5 {\footnotesize[92.5,96.3]} & 5{,}154 & 3{,}919 & 1.8 & 1.0 \\
\quad HIER & 93.4 {\footnotesize[91.3,95.4]} & 5{,}877 & 4{,}717 & 2.5 & 1.7 \\
\addlinespace[2pt]
\multicolumn{6}{@{}l}{\textit{microsoft/Phi-4-mini-instruct, cap 640, 500 items, seeds 1 to 3}} \\
\quad SA & 89.6 {\footnotesize[86.8,92.2]} & 298 & 199 & 0.4 & 0.0 \\
\quad SC $k{=}2$ & 89.0 {\footnotesize[86.6,91.3]} & 596 & 400 & -- & 0.0 \\
\quad SC $k{=}4$ & 91.4 {\footnotesize[89.1,93.5]} & 1{,}190 & 797 & -- & 0.0 \\
\quad SC $k{=}8$ & 92.4 {\footnotesize[90.1,94.5]} & 2{,}389 & 1{,}603 & 0.1 & 0.0 \\
\quad debate & 89.3 {\footnotesize[86.7,91.5]} & 3{,}359 & 1{,}349 & 1.8 & 0.0 \\
\quad GE & 88.8 {\footnotesize[86.4,91.1]} & 2{,}353 & 817 & 0.2 & 0.1 \\
\quad HIER & 84.9 {\footnotesize[82.2,87.4]} & 1{,}550 & 482 & 0.1 & 1.1 \\
\addlinespace[2pt]
\multicolumn{6}{@{}l}{\textit{Qwen/Qwen2.5-3B-Instruct, cap 640, 500 items, seeds 1 to 3}} \\
\quad SA & 83.2 {\footnotesize[79.8,86.4]} & 386 & 258 & 0.4 & 0.0 \\
\quad SC $k{=}2$ & 83.5 {\footnotesize[80.7,86.3]} & 789 & 532 & -- & 0.0 \\
\quad SC $k{=}4$ & 86.3 {\footnotesize[83.5,89.0]} & 1{,}556 & 1{,}043 & -- & 0.0 \\
\quad SC $k{=}8$ & 87.5 {\footnotesize[84.8,90.1]} & 3{,}114 & 2{,}089 & 0.4 & 0.0 \\
\quad debate & 82.6 {\footnotesize[79.7,85.4]} & 4{,}783 & 1{,}951 & 1.8 & 0.0 \\
\quad GE & 83.7 {\footnotesize[80.8,86.4]} & 2{,}847 & 957 & 0.3 & 0.0 \\
\quad HIER & 80.9 {\footnotesize[77.9,83.8]} & 2{,}019 & 626 & 0.3 & 0.1 \\%

\bottomrule
\end{tabular}
\end{table}

\begin{table}[!htb]\centering\footnotesize
\caption{Cross-model replication per configuration, MATH levels 1 to 3 (238 items): accuracy (\%) with 95\% item
bootstrap interval (10{,}000 resamples, seed 0), mean total and output tokens per
query, share of calls that hit the generation cap (Cap, \%; SC $k{=}2,4$ reuse SC
$k{=}8$'s first calls) and share of records with no extracted answer (None, \%).
HIER is the repaired HIER. Generated by
\texttt{scripts/cloud/cross\_model\_analysis.py}.}
\label{tab:xmodel-supp-math}
\setlength{\tabcolsep}{5pt}
\begin{tabular}{@{}lrrrrr@{}}
\toprule
Configuration & Acc. & Total tok. & Output tok. & Cap & None \\
\midrule
%
\multicolumn{6}{@{}l}{\textit{Qwen/Qwen3-4B, thinking on, cap 8{,}192, 238 items, seeds 1 to 3}} \\
\quad SA & 91.2 {\footnotesize[87.4,94.5]} & 2{,}550 & 2{,}464 & 3.4 & 3.4 \\
\quad SC $k{=}2$ & 93.1 {\footnotesize[89.9,96.1]} & 5{,}249 & 5{,}079 & -- & 1.1 \\
\quad SC $k{=}4$ & 93.8 {\footnotesize[90.6,96.6]} & 10{,}525 & 10{,}184 & -- & 0.6 \\
\quad SC $k{=}8$ & 94.0 {\footnotesize[90.8,96.8]} & 20{,}955 & 20{,}274 & 2.6 & 0.4 \\
\quad debate & 93.8 {\footnotesize[90.6,96.6]} & 14{,}793 & 11{,}637 & 1.8 & 0.7 \\
\quad GE & 94.1 {\footnotesize[91.0,96.8]} & 10{,}741 & 7{,}912 & 1.2 & 0.7 \\
\quad HIER & 93.3 {\footnotesize[89.9,96.2]} & 11{,}168 & 9{,}205 & 1.1 & 0.7 \\
\addlinespace[2pt]
\multicolumn{6}{@{}l}{\textit{Qwen/Qwen3-8B, thinking on, cap 8{,}192, 238 items, seeds 1 and 2}} \\
\quad SA & 92.0 {\footnotesize[88.2,95.4]} & 2{,}665 & 2{,}580 & 2.9 & 2.9 \\
\quad SC $k{=}2$ & 91.8 {\footnotesize[88.2,95.2]} & 5{,}393 & 5{,}223 & -- & 2.7 \\
\quad SC $k{=}4$ & 92.9 {\footnotesize[89.5,96.0]} & 10{,}833 & 10{,}492 & -- & 1.7 \\
\quad SC $k{=}8$ & 92.9 {\footnotesize[89.5,96.0]} & 21{,}749 & 21{,}068 & 4.3 & 1.7 \\
\quad debate & 93.7 {\footnotesize[90.3,96.6]} & 15{,}987 & 12{,}619 & 2.8 & 1.1 \\
\quad GE & 93.3 {\footnotesize[89.9,96.2]} & 12{,}662 & 9{,}393 & 2.7 & 1.3 \\
\quad HIER & 93.1 {\footnotesize[89.9,96.0]} & 12{,}688 & 10{,}349 & 2.5 & 1.7 \\
\addlinespace[2pt]
\multicolumn{6}{@{}l}{\textit{microsoft/Phi-4-mini-instruct, cap 1{,}024, 238 items, seeds 1 to 3}} \\
\quad SA & 83.6 {\footnotesize[79.0,88.2]} & 415 & 338 & 1.3 & 1.3 \\
\quad SC $k{=}2$ & 80.7 {\footnotesize[76.5,84.7]} & 825 & 670 & -- & 0.0 \\
\quad SC $k{=}4$ & 86.1 {\footnotesize[82.2,89.9]} & 1{,}672 & 1{,}363 & -- & 0.0 \\
\quad SC $k{=}8$ & 88.7 {\footnotesize[84.9,92.2]} & 3{,}353 & 2{,}735 & 1.1 & 0.0 \\
\quad debate & 84.3 {\footnotesize[80.1,88.2]} & 4{,}382 & 1{,}913 & 1.1 & 0.0 \\
\quad GE & 83.3 {\footnotesize[79.4,87.1]} & 3{,}649 & 1{,}444 & 0.7 & 0.8 \\
\quad HIER & 78.9 {\footnotesize[74.5,83.2]} & 2{,}545 & 1{,}009 & 1.8 & 0.3 \\
\addlinespace[2pt]
\multicolumn{6}{@{}l}{\textit{Qwen/Qwen2.5-3B-Instruct, cap 1{,}024, 238 items, seeds 1 to 3}} \\
\quad SA & 82.4 {\footnotesize[77.3,87.4]} & 548 & 442 & 3.8 & 3.8 \\
\quad SC $k{=}2$ & 81.0 {\footnotesize[76.7,85.2]} & 1{,}093 & 881 & -- & 0.6 \\
\quad SC $k{=}4$ & 86.3 {\footnotesize[82.2,90.2]} & 2{,}194 & 1{,}769 & -- & 0.4 \\
\quad SC $k{=}8$ & 87.5 {\footnotesize[83.5,91.5]} & 4{,}380 & 3{,}531 & 3.1 & 0.4 \\
\quad debate & 84.2 {\footnotesize[79.8,88.2]} & 6{,}695 & 2{,}962 & 4.0 & 1.5 \\
\quad GE & 81.7 {\footnotesize[77.5,85.9]} & 4{,}680 & 1{,}841 & 2.2 & 3.1 \\
\quad HIER & 81.1 {\footnotesize[76.9,85.3]} & 3{,}550 & 1{,}363 & 2.6 & 1.8 \\%

\bottomrule
\end{tabular}
\end{table}

\section{Measured energy on GSM8K: details}
\label{supp:gsmenergy}

Section~\ref{sec:cost} summarises this check. The run (\texttt{scripts/run\_gsm8k\_energy.py})
used the first \MgN{} items of the main GSM8K study, seed 1, the cap of 640 and every
configuration (SC $k{=}2,4$ are the first calls of SC $k{=}8$), on the RTX~4060 with
Ollama 0.40.1 and the main runs' model digest, one request at a time, items in chunks
with every workflow per chunk. Board power came from NVML (about one sample per
20\,ms); a call's energy is the trapezoid integral over its wall-clock interval and a
query's the sum over its calls (\texttt{harness/energy.py}, as in the HumanEval
run). Gross energy includes idle power (\MgIdleStart\,W in the 60\,s before and
\MgIdleEnd\,W after the run); net energy subtracts the start idle power times each
call's duration. Every record lists the GPU compute processes other than the server
and any game running at its end; all \MgN{} items $\times$ five records are clean.
The per-call fit is that of the HumanEval run (least squares on gross joules per call
with a non-negative intercept; the unconstrained intercept is \MgOlsIcpt\,J): gross
\MgOut\,J per output token and \MgIn\,J per input token, ratio \MgRatio{}
(\MgRatioCI, 10{,}000 item bootstrap replicates, all calls of an item together),
$R^2{=}\MgRsq$; net \MgNetOut{} and \MgNetIn\,J, ratio \MgNetRatio{}
(\MgNetRatioCI). Verdicts on these items under measured gross energy: debate
\MgVMeasDeb, GE \MgVMeasGe, HIER \MgVMeasHier; under net energy \MgVNetDeb,
\MgVNetGe, \MgVNetHier; under energy modeled from the HumanEval fit \MgVModDeb,
\MgVModGe, \MgVModHier; under total tokens \MgVTokDeb, \MgVTokGe, \MgVTokHier.
With one seed and \MgN{} items these intervals are wider than in the 500-item run,
where modeled energy also finds HIER robustly dominated by the single call.

\begin{table}[!htb]\centering\footnotesize
\caption{Measured GPU energy on GSM8K: the first \MgN{} items of the main study,
seed 1, RTX~4060, one request at a time. Accuracy (\%), mean input and output tokens,
GPU-busy seconds and joules per query: measured gross, measured net of idle power,
and modeled from the HumanEval fit; Err.: modeled minus measured gross (\%).
Generated by \texttt{scripts/analyze\_gsm8k\_energy.py}.}
\label{tab:gsmenergy}
\setlength{\tabcolsep}{5pt}
\begin{tabular}{@{}lrrrrrrrr@{}}
\toprule
Configuration & Acc. & In tok. & Out tok. & s & J & Net J & Model J & Err. \\
\midrule
%
SA & 76.9 & 129 & 231 & 2.3 & 247 & 132 & 257 & +4 \\
SC $k{=}2$ & 81.5 & 259 & 472 & 4.7 & 502 & 268 & 525 & +5 \\
SC $k{=}4$ & 88.5 & 517 & 944 & 9.3 & 1{,}005 & 537 & 1{,}051 & +5 \\
SC $k{=}8$ & 88.5 & 1{,}035 & 1{,}906 & 18.9 & 2{,}028 & 1{,}085 & 2{,}121 & +5 \\
debate & 82.3 & 2{,}729 & 1{,}803 & 18.3 & 1{,}990 & 1{,}073 & 2{,}073 & +4 \\
GE & 81.5 & 1{,}782 & 878 & 9.0 & 969 & 519 & 1{,}027 & +6 \\
HIER & 75.4 & 1{,}316 & 606 & 6.2 & 665 & 353 & 712 & +7 \\%

\bottomrule
\end{tabular}
\end{table}

\section{Hard MATH with a thinking model: details}
\label{supp:hardthink}

Section~\ref{sec:xmodel} summarises this check. Qwen/Qwen3-4B with thinking on ran
on MATH-500 levels 4 and 5 (\HtNall{} items) with the configurations, prompts,
extraction and serving of the thinking runs above (vLLM, bf16, one H100, cap
8{,}192, seed 1; the single call greedy). The run was stopped by its budget guard
after \HtRecords{} records (\HtCalls{} calls) on \HtNany{} items; the \HtN{} items
with all five configurations are analysed, every comparison paired on them.

\paragraph{Which items.} The runner dispatched items in the order of the 4-bit
run of Section~\ref{sec:hard} (a seed-0 random shuffle of the \HtNall{} items, not
sorted by level), with many units in flight, and wrote each record when its unit
finished. SC $k{=}8$ units, eight generations of up to 8{,}192 tokens, finished
last, so an item enters only if its SC $k{=}8$ unit finished, and slow items,
which tend to be hard, are missing: the \HtN{} items are \HtFirstHundredWhole{}
of the first 100 in the order and \HtWholeBeyond{} of the next \HtNextN. Level 4 makes up \HtLfour{} of them, against
\HtLfourFirstHundred{} of the first 100 and \HtLfourAll{} of all \HtNall. Every
configuration scored higher on them than on the other items it finished: the
single call \HtSelSaWhole\% against \HtSelSaOther\% (\HtSelSaOtherN{} items, with
\HtSelSaOutWhole{} against \HtSelSaOutOther{} output tokens), debate
\HtSelDebWhole\% against \HtSelDebOther\% (\HtSelDebOtherN), GE \HtSelGeWhole\%
against \HtSelGeOther\% (\HtSelGeOtherN) and HIER \HtSelHierWhole\% against
\HtSelHierOther\% (\HtSelHierOtherN). The 4-bit run also found them easier (single
call \HtFbSa\% on them, \HmAccSa\% on all \HtNall). The result describes these
items, not levels 4 and 5 as a whole.

\paragraph{Tests.} Those of Section~\ref{sec:xmodel}, by the same script
functions, with one seed per item. Each workflow minus each sampling configuration
(points, 95\% hierarchical interval): debate against the single call
\HtTDebSa, SC $k{=}2$ \HtTDebScTwo, SC $k{=}4$ \HtTDebScFour, SC $k{=}8$ \HtTDebSc;
GE \HtTGeSa, \HtTGeScTwo, \HtTGeScFour, \HtTGeSc; HIER \HtTHierSa,
\HtTHierScTwo, \HtTHierScFour, \HtTHierSc. Debate and GE were detectably more
accurate than the single call, and no workflow was detectably different from any
SC configuration. Under output tokens the cost-matched comparators are SC $k{=}4$
for debate (\HtDOutDeb, \HtIOutDeb) and SC $k{=}2$ for GE (\HtDOutGe, \HtIOutGe;
discordant items \HtDiscOutGe) and HIER (\HtDOutHier, \HtIOutHier); every verdict
is C in both units. Token multiples are \HtTmDeb{} (debate) and \HtTmGe{} (GE),
against SC $k{=}8$, the only SC configuration at least as accurate, and
\HtTmHier{} (HIER, against SC $k{=}4$). SC $k{=}4$ used fewer input and fewer output
tokens than debate, so it is cheaper at every price ratio, with accuracy not
distinguishable. On the same items the 4-bit run's workflows minus their
cost-matched comparators were \HtFbDDeb{} (debate, \HtFbCmpDeb, \HtFbIDeb),
\HtFbDGe{} (GE, \HtFbCmpGe, \HtFbIGe) and \HtFbDHier{} (HIER, \HtFbCmpHier,
\HtFbIHier), three seeds.

\paragraph{Truncation.} Between \HtCapMin\% and \HtCapMax\% of a configuration's
calls hit the cap, against at most \XmThinkCap\% on MATH levels 1 to 3
(Table~\ref{tab:hardtrunc}). By position, debate's calls were cut in
\HtCapDebOne\% of round-1 and \HtCapDebTwo\% of round-2 (voted) calls, GE's in
\HtCapGeDraft\% of drafts, \HtCapGeCrit\% of critiques and \HtCapGeFinal\% of final
revisions, and HIER's in \HtCapHierPlan\% of plans, \HtCapHierExec\% of executor
calls and \HtCapHierAgg\% of aggregator calls; SC $k{=}8$'s samples in
\HtCapSc\%. At least one call was cut on \HtItemsCutSc\% of items for SC $k{=}8$
(\HtItemsCutScFour\% for SC $k{=}4$), \HtItemsCutDeb\% for debate, \HtItemsCutGe\%
for GE, \HtItemsCutHier\% for HIER and \HtItemsCutSa\% for the single call. None of
the \HtCutCalls{} cut answer-bearing calls (single call, SC samples, debate calls,
GE drafts and revisions, HIER aggregator) had an extracted answer: a cut call
is an abstention. In SC and debate it drops out of the vote; in the single call,
GE and HIER a cut final call leaves the record without an answer (\HtNoAnsSa\% of
single-call records; its think block was still open in \HtThinkOpenSa\%). Dropping
cut calls wherever the protocol allows it (SC samples, debate's round-2 answers,
GE falling back to its latest uncut revision) therefore changes no record.

Two sensitivity analyses bound the effect on the comparisons. First, on the items
where no call of either compared configuration was cut (\HtCleanRange{} items for
the cost-matched comparisons, \HtCleanScN{} against SC $k{=}8$), the workflows
minus SC $k{=}4$ were \HtCleanDDeb{} \HtCleanIDeb{} (debate), \HtCleanDGe{}
\HtCleanIGe{} (GE) and \HtCleanDHier{} \HtCleanIHier{} (HIER), and minus SC $k{=}8$
\HtCleanScDeb, \HtCleanScGe{} and \HtCleanScHier: on uncut items the
configurations rarely disagree, so most discordant items of the main comparison
had a cut call; \HtCleanVerdicts{} under total and output tokens. These
items are the easier ones and say nothing about the rest. Second, scoring every
cut answer-bearing call as if it had answered correctly, the most a higher cap
could give each configuration with its other calls unchanged (a cut round-1
debate call or HIER executor would also change later prompts, which this cannot
model), raises accuracy by \HtImpGainSa{} points for the single call,
\HtImpGainScFour{} and \HtImpGainSc{} for SC $k{=}4$ and 8, and \HtImpGainDeb,
\HtImpGainGe{} and \HtImpGainHier{} for debate, GE and HIER; the workflows minus SC
$k{=}4$ become \HtImpDDeb{} \HtImpIDeb, \HtImpDGe{} \HtImpIGe{} and \HtImpDHier{}
\HtImpIHier, with \HtImpVerdicts. SC $k{=}4$, the cost-matched comparator, had more
wrong items with a cut call to recover (\HtWrongCutScFour\%) than debate, GE and
HIER (\HtWrongCutDeb, \HtWrongCutGe{} and \HtWrongCutHier\%; SC $k{=}8$
\HtWrongCutSc\%), so the cap, if anything, biased the cost-matched comparisons
toward the workflows; under either analysis no verdict changes. A higher cap also adds tokens to every cut call, and SC $k{=}8$
had \HtCutSc{} cut calls against \HtCutDeb{} for debate, so debate would stay the
cheaper of the two. A rerun at a higher cap was not done: it would raise every
configuration's accuracy, the single call's most, and the bounds above show no
verdict change even under the most favourable completion of every cut call.

\paragraph{Truncation in the levels 1 to 3 and GSM8K thinking runs.} The same
check on the \TcRuns{} thinking runs of main-text Section~\ref{sec:xmodel}, on their
items and seeds: \TcCutAnswer{} of the \TcCutCalls{} cut answer-bearing calls had
an extracted answer, \TcCutCorrect{} of them correct. Dropping cut calls, keeping
only the items and seeds with no cut call, and scoring every cut call as correct
\TcChangedText{} (total and output tokens): in each change a cheaper sampling
configuration became detectably more accurate, so no analysis favours
coordination. The first two analyses moved no cost-matched difference by more
than \TcMaxShift{} points. No higher-cap rerun was done for these runs either. Scoring every cut call
as correct raised no configuration's accuracy by more than \TcImpGainMax{} points
(SC $k{=}8$ at most \TcImpGainSc, debate at most \TcImpGainDeb).

\begin{table}[!htb]\centering\footnotesize
\caption{Truncation in the hard-MATH thinking run (Qwen3-4B, the \HtN{} items,
cap 8{,}192). Cut: share of calls that hit the cap (\%); by position: debate
round 1 and round 2 (R1, R2), GE draft (D), critiques (C) and final revision, HIER
plan (P), executors (E) and aggregator (A). Items: share of items with at least
one cut call (for SC $k{=}2,4$ among their first calls). Wrong+cut: share of
items scored wrong with at least one cut call, the most a higher cap could turn
correct. Accuracy as run and with every cut answer-bearing call scored as
correct (Imputed). Generated by \texttt{scripts/cloud/hardmath\_thinking\_analysis.py}.}
\label{tab:hardtrunc}
\setlength{\tabcolsep}{5pt}
\begin{tabular}{@{}lrlrrrr@{}}
\toprule
Configuration & Cut & By position & Items & Wrong+cut & Acc. & Imputed \\
\midrule
%
SA & 16.0 & -- & 16.0 & 16.0 & 80.0 & 96.0 \\
SC $k{=}2$ & -- & -- & 19.0 & 12.0 & 85.0 & 97.0 \\
SC $k{=}4$ & -- & -- & 23.0 & 11.0 & 86.0 & 96.0 \\
SC $k{=}8$ & 14.6 & -- & 26.0 & 8.0 & 89.0 & 97.0 \\
debate & 10.8 & R1 13.7, R2 8.0 & 19.0 & 10.0 & 87.0 & 95.0 \\
GE & 11.0 & D 16.0, C 11.0, final 7.0 & 17.0 & 9.0 & 88.0 & 95.0 \\
HIER & 11.0 & P 12.0, E 11.7, A 8.0 & 18.0 & 10.0 & 86.0 & 94.0 \\%

\bottomrule
\end{tabular}
\end{table}

\begin{table}[!htb]\centering\footnotesize
\caption{Hard MATH with a thinking model: Qwen/Qwen3-4B, thinking on, MATH-500
levels 4 and 5, the \HtN{} items with all five configurations (seed 1; \HtLfour{}
of level 4, \HtLfive{} of level 5), cap 8{,}192. Accuracy (\%) with 95\% item
bootstrap interval (10{,}000 resamples, seed 0), accuracy on level 4 (L4) and level
5 (L5), mean total and output tokens per query, share of calls that hit the cap
(Cap, \%; SC $k{=}2,4$ reuse SC $k{=}8$'s first calls), and accuracy of the 4-bit
Qwen2.5-3B run of Section~\ref{sec:hard} on the same items (4-bit; cap 2{,}048, seeds
1 to 3). HIER is the repaired HIER. Generated by
\texttt{scripts/cloud/hardmath\_thinking\_analysis.py}.}
\label{tab:hardthink}
\setlength{\tabcolsep}{5pt}
\begin{tabular}{@{}lrrrrrrr@{}}
\toprule
Configuration & Acc. & L4 & L5 & Total tok. & Output tok. & Cap & 4-bit \\
\midrule
%
SA & 80.0 {\footnotesize[72.0,87.0]} & 82.8 & 76.2 & 4{,}410 & 4{,}301 & 16.0 & 52.0 \\
SC $k{=}2$ & 85.0 {\footnotesize[78.0,92.0]} & 87.9 & 81.0 & 8{,}559 & 8{,}341 & -- & 51.3 \\
SC $k{=}4$ & 86.0 {\footnotesize[79.0,92.0]} & 87.9 & 83.3 & 17{,}115 & 16{,}681 & -- & 54.0 \\
SC $k{=}8$ & 89.0 {\footnotesize[83.0,95.0]} & 89.7 & 88.1 & 34{,}072 & 33{,}202 & 14.6 & 58.7 \\
debate & 87.0 {\footnotesize[80.0,93.0]} & 87.9 & 85.7 & 23{,}458 & 19{,}394 & 10.8 & 50.3 \\
GE & 88.0 {\footnotesize[81.0,94.0]} & 89.7 & 85.7 & 17{,}337 & 13{,}696 & 11.0 & 51.7 \\
HIER & 86.0 {\footnotesize[79.0,92.0]} & 87.9 & 83.3 & 18{,}170 & 15{,}589 & 11.0 & 47.3 \\%

\bottomrule
\end{tabular}
\end{table}

\FloatBarrier

\end{document}